\documentclass[11pt]{article}
\usepackage{amsmath,amssymb}
\usepackage{amsthm}
\usepackage[title]{appendix}
\usepackage{bbm}
\usepackage{bm}
\usepackage{centernot}
\usepackage{changepage}
\usepackage{color}
\usepackage{comment}
\usepackage{enumitem}
\usepackage{framed}
\usepackage{graphicx}
\usepackage{interval}
\usepackage{mathtools}
\usepackage{multibib}
\usepackage{multirow}
\usepackage[round]{natbib}
\usepackage{rotating}
\usepackage{setspace}
\usepackage{subcaption}
\usepackage{threeparttable}
\usepackage{tikz}
\usepackage{titlesec}
\usepackage{titling}
\usepackage{authblk}
\usepackage{url}

\allowdisplaybreaks

\DeclareMathOperator*{\argmax}{\arg\!\max}
\DeclareMathOperator*{\argmin}{\arg\!\min}

\DeclareMathOperator*{\plim}{\mathrm{p}\!\lim}
\mathtoolsset{showonlyrefs}
\newtheorem{thm}{Theorem}
\newtheorem{prop}{Proposition}
\newtheorem{cor}{Corollary}
\newtheorem{lem}{Lemma}
\newtheorem{asm}{Assumption}

\newtheorem{rem}{Remark}
\theoremstyle{definition}
\newtheorem{definition}{Definition}
\newtheorem{exm}{Example}
\newtheorem{algo}{Algorithm}

\renewenvironment{proof}[1][\proofname]{{\bfseries #1. }}{\qed}

\definecolor{gold(metallic)}{rgb}{0.83, 0.69, 0.22}
\newcites{app}{References to Appendices}
\DeclareRobustCommand\full  {\tikz[baseline=-0.6ex]\draw[thick] (0,0)--(0.5,0);}

\DeclareRobustCommand\dashed{\tikz[baseline=-0.6ex]\draw[thick,dashed] (0,0)--(0.54,0);}

\def\cP{\mathcal{P}}
\def\btheta{\boldsymbol{\theta}}

\title{Post-Clustering Heterogeneity Pursuit in Panel Data: A Projection Approach}

\author[]{Mikihito Nishi\footnote{A previous version of the paper was presented under the title ``Post-Clustering Heterogeneity Pursuit in Panel Data with Approximate Group Structure." The author thanks Hiroyuki Kasahara, Masayuki Sawada, and the participants at Econometrics Forum 2026, SETA 2026, IPDC 2026, SWET 2026, and LMU-Todai Econometrics Workshop for their helpful comments and discussion. This work is supported by JSPS KAKENHI Grant number 25KJ0041. All errors are mine. Address correspondence to: Graduate School of Economics, University of Tokyo, 7-3-1 Hongo, Bunkyou-ku, Tokyo, 113-0033, Japan; e-mail: mnishi@g.ecc.u-tokyo.ac.jp}}

\affil[]{Graduate School of Economics, University of Tokyo}

\date{\today}

\begin{document}
\onehalfspacing

    \maketitle
    \begin{abstract}
	In panel data with slope heterogeneity, clustering is useful to summarize common features among cross-sections but does not necessarily fully capture individual heterogeneity. We model this situation by assuming some units share common baseline slopes while others deviate from them. We establish conditions under which K-means recovers these baselines. We also approximate individual slopes via projection onto the convex hull of the baselines. This approximation can be motivated by finite-mixture, regime-switching, and threshold models. We establish consistency for the projected slopes and show that sufficiently accurate baseline estimates allow weighted-average estimation to improve upon individual OLS for slopes lying in the convex hull. Simulations show that the proposed estimator generally has a larger absolute bias but a smaller root mean squared error for projected slopes than individual and K-means estimators, with stable performance as departures from exact grouping increase. In an application, estimated weights reveal exposures to several common types within a unit and show that small coefficient values can reflect cancellation between substantial positive and negative contributions.
    \end{abstract}

\medskip

\noindent


\medskip

\noindent


\section{Introduction}\label{sec:intro}

In panel data analysis, pooled estimators are widely used because of their efficiency under the homogeneous slope specification. However, numerous studies point to slope heterogeneity across cross-sections and propose estimation and inference methods to tackle this issue. For example, \citet{swamyEfficientInferenceRandom1970} considers estimation in a model where individual slopes are completely heterogeneous and randomly distributed. There has since been an active literature on such a heterogeneous panel model, including \citet{pesaranEstimatingLongrunRelationships1995}, \citet{pesaranEstimationInferenceLarge2006}, \citet{pesaranTestingSlopeHomogeneity2008}, \citet{campelloTestingSlopeHeterogeneity2019}, and \citet{breitungEstimationHeterogeneousPanels2021}.

Another pervasive approach is to assume that cross-sectional heterogeneity can be described using discrete common types (e.g., groups, classes, and regimes). Such a strategy is used in a wide range of areas, including health economics \citep{hyppoliteAlternativeApproachesEconometric2012,borellaHealthInequalityHealth2025}, growth convergence \citep{durlaufMultipleRegimesCrosscountry1995,phillipsTransitionModelingEconometric2007}, stochastic frontier analysis \citep{tsionasMarkovSwitchingStochastic2004}, and minimum wage \citep{wangHeterogeneousEffectsMinimum2019a}. Modeling via finitely many types has its merits because, on the one hand, it reduces the risk of biased estimation due to ignored heterogeneity, and on the other hand, enhances estimation by utilizing cross-sectional information within each type.

The aim of the present work is to reconcile the two distinct approaches above: We consider a more realistic situation where modeling via discrete types conveys useful information about heterogeneity but does not fully capture it. Specifically, our focus is on the case where a number of units form several baseline groups and share the same slope parameter within each group, but the others have slopes deviating from the baseline slopes. This situation generalizes the exact group structure considered in the literature and naturally arises from a certain class of finite-mixture/regime-switching/threshold panel models where the state variables determine the class/regime to which each cross-section belongs \citep{hansenThresholdEffectsNondynamic1999,oreaEfficiencyMeasurementUsing2004, hyppoliteAlternativeApproachesEconometric2012,agudzeMarkovSwitchingPanel2022}. Under this model, which we call \textit{weak} group structure (WGS), a finite number of discrete types is used to approximate the underlying heterogeneity structure, rather than to exactly recover it. Our goal is to leverage the information from discrete types to capture the individual slope parameters under such a setting, where K-means is used for this purpose. 

The properties of clustering methods under the situation of our interest are underexplored in the literature. \citet{bonhommeDiscretizingUnobservedHeterogeneity2022a} prove that, when heterogeneity is continuous, the squared error of a K-means estimator asymptotically vanishes if averaged over cross-sections, but their result does not allow a clear interpretation of clustering viewed as an approximation of individual heterogeneity. Our first contribution is to bridge this gap; we characterize population K-means clustering under the WGS. Specifically, we establish conditions under which the global minimizer of the population K-means objective function partitions units into groups according to their closest baseline slopes and yields the corresponding weighted centroids as the minimizing group-specific slopes. Although the resulting slopes do not necessarily coincide with the latent true baselines, they are asymptotically equivalent under the conditions stated in this work. Therefore, K-means clustering can be interpreted as estimating baseline slope parameters under the WGS.

Our second contribution is to develop a framework to capture individually heterogeneous slopes more accurately than clustering-based assignments. The core idea is to relate individual slopes to these baselines in a nonexclusive way. This is motivated by applications that utilize discrete common types or segments while allowing cross-sections to be related to more than one of them simultaneously \citep{wedelFuzzyClusterwiseRegression1989,marquesUsingClusteringEnsemble2020,ringelMultimarketMembershipMapping2023}. In such applications, individual characteristics could be better described by a hybrid of several discrete types rather than a single one of them. We formalize such relationships by projecting individual slopes onto the convex hull of the baseline slopes, or \textit{vertices}. The convex-combination representation has a natural econometric motivation because it is obtained from the conditional expectation function of a certain class of finite-mixture, regime-switching, threshold, or smooth-transition models.
We discuss conditions under which the convex weights are uniquely determined. Using K-means estimates of the vertices, we estimate the individual weights by constrained least squares and derive conditions for consistent estimation of the weights and the projected slopes. Importantly, if the individual slopes lie in the convex hull of the vertices, which is the case in the finite-mixture and regime-switching models, the proposed estimator is consistent for individual slopes themselves. 

For individual slopes in the convex hull of the vertices, uniquely determined weights characterize individual exposures to the common types and contain richer information than a clustering-based assignment alone or individual slope estimators. In particular, the weighted-average representation enables decomposition of each coefficient into positive and negative contributions from the vertices. This allows us to distinguish two cases leading to a near-zero net coefficient, where small contributions come from both positive and negative directions, and where cancellation occurs between substantial contributions of opposite sign.

We also establish estimation benefits of the weighted-average approach; we show that, when the vertices are estimated sufficiently accurately and the individual slope lies in the convex hull of the vertices, the weighted-average estimator can improve upon the individual OLS estimator obtained from time-series regression. This comparison does not require that weights be unique, and hence the usefulness of the proposed approach extends beyond the cases where individual exposures can be uniquely recovered.

As a practical implementation, we discuss selecting the number of baseline groups and choosing between weighted-average estimation and individual OLS. We propose an information criterion for the number of groups that is consistent when departures from exact grouping are sufficiently limited; when departures are more prevalent, the criterion can select additional groups, which may improve the approximation of individual slopes. We then compare the prediction errors of weighted-average estimation and individual OLS by cross-validation.

Our finite-sample simulation shows that, when the group structure does not exactly hold, the one-step updated version of the proposed estimator generally has a larger absolute bias but a smaller root mean squared error (RMSE) for projected slopes than the K-means estimator and the individual estimator obtained from the unit-wise time-series regression. The K-means estimator performs best among the estimators considered when the design is close to the pure group model but performs poorly when departures from the pure group structure are sufficiently prevalent. Although the individual estimator is unbiased regardless of the underlying structure, it is inefficient and thus has a relatively large RMSE. In contrast, the proposed estimator performs stably across the underlying structures considered, having the smallest RMSE when departures from the exact group structure are sufficiently prevalent.

We illustrate the value of our approach by investigating the relationship between geopolitical risks (GPR) and GDP growth. \citet{caldaraMeasuringGeopoliticalRisk2022} develop GPR indices and document heterogeneity in the GPR--growth relationship across the conditional growth distribution. Using the GPR indices and a panel of 17 countries over 1963--2015 and assuming the regime-switching model as the underlying structure, we estimate three heterogeneous regime-specific slopes by K-means. We also estimate country-specific weights, which measure each country's exposure to these regimes. For every country, its clustering assignment coincides with the regime with the largest estimated weight, but the remaining weights reveal heterogeneity that these assignments do not capture.


The remainder of this paper is organized as follows. In Section \ref{sec:setup}, we provide a panel linear model with heterogeneous slopes. Section \ref{sec:weak_group} introduces the WGS and analytically derives the unique minimizer of the population K-means objective function. In Section \ref{sec:approximate}, individual slopes are projected onto the convex hull of baselines, and conditions are discussed under which the weight parameters are unique. In Section \ref{sec:est}, we detail the proposed estimation procedure, and in Section \ref{sec:theory}, asymptotic theory is established. Section \ref{sec:selection} presents procedures for selecting the number of groups and comparing weighted-average estimation with individual OLS. Sections \ref{sec:simu} and \ref{sec:empirical} give simulation results and an empirical application, respectively. Section \ref{sec:conclu} concludes. The proofs of the main results are relegated to \ref{app:proof}.

\textbf{Notation}: For any $m\times n$ matrix $A=(a_{ij})$, $\|A\|\coloneqq(\sum_{i=1}^m\sum_{j=1}^na_{ij}^2)^{1/2}$ denotes the Frobenius norm of $A$, and if $m=n$, $\lambda_{\min}(A)$ and $\lambda_{\max}(A)$ denote the minimum and maximum eigenvalues of $A$, respectively. $e_k$ denotes the $k$-th column vector of the $K$-dimensional identity matrix. For any positive integer $n$, $[n]\coloneqq\{1,2,\ldots,n\}$ is the set of positive integers up to $n$. $\stackrel{p}{\to}$ signifies convergence in probability as $N,T\to\infty$, where $N$ is the number of cross-sections and $T$ is the length of the sample period.

\section{Setup}\label{sec:setup}

We consider the following linear model with heterogeneous slopes:
\begin{align}
    y_{it} = x_{it}'\beta_i + \varepsilon_{it}, \ (i,t)\in [N]\times [T],
    \label{eqn:model}
\end{align}
where $x_{it}$ is a $p\times1$ vector of covariates, and $\beta_i\in\mathcal{B}\subset\mathbb{R}^p$ is the slope parameter of unit $i$. To simplify the discussion below, we assume that the true value of the slope, denoted by $\beta_i^0$, is the linear projection coefficient of $y_{it}$ onto $x_{it}$. This holds if $E[x_{it}(y_{it}-x_{it}'\beta_i^0)]=0$ and $E[x_{it}x_{it}']$ is invertible. Additionally, we assume that $(x_{it},y_{it})$ is covariance-stationary across $t$ for each $i$ to ensure that $\beta_i^0$ is time-invariant.
\begin{asm}\label{asm:linear_projection}
    (a) $E[x_{it}(y_{it}-x_{it}'\beta_i^0)]=0$, and $E[x_{it}x_{it}']$ is invertible. (b) $(x_{it},y_{it})$ is covariance-stationary across $t$ for each $i$.
\end{asm}
Note that Assumption \ref{asm:linear_projection} allows heterogeneous distributions of $(x_{it},y_{it})$ across $i$, and hence cross-sectional heterogeneity of $\beta_i^0=E[x_{i1}x_{i1}']^{-1}E[x_{i1}y_{i1}]$.

One of our objectives is to clarify the interpretation of clustering in the case where it cannot fully capture cross-sectional heterogeneity. To do this, we define a finite-$N$ population K-means objective function. Specifically, define for $\btheta=(\theta_1,\ldots,\theta_K)$ ($\theta_k\in\Theta \subset \mathbb{R}^p, k\in [K]$) and $\gamma_N = (k_1,\ldots,k_N)\in[K]^N$, 
\begin{align}
    \overline{Q}(\btheta,\gamma_N) \coloneqq \frac{1}{N}\sum_{i=1}^NE\left[\left\{x_{i1}'\left(\beta_i^0 - \theta_{k_i}\right)\right\}^2\right],
    \label{def:inf_objective}
\end{align}
$\btheta$ is the matrix of $K$ group-level slopes, and $\gamma_N$ is the group assignment of $N$ cross-sections. Minimizing $\overline{Q}$ is to find the best $K$-discrete approximation of $N$ slopes $\beta_i^0$. 

The minimizer of the sample analogue of \eqref{def:inf_objective} has been extensively studied under the \textit{exact} group structure, which is defined as:
\begin{definition}[Exact group structure]\label{def:egroup}  
    There exist distinct $\theta_1^*,\ldots,\theta_K^*\in\Theta$ such that $N$ cross-sections are partitioned
        \begin{align}
            \left\{1,\ldots,N\right\} = \bigcup_{k=1}^K G_k,
        \end{align}
        where all $G_k$ are nonempty, and for each $k\in[K]$,
        \begin{align}
            \beta_i^0=\theta_k^* \ \text{ if } \ i\in G_k.
        \end{align}
\end{definition}

It can be shown that under the exact group structure, $\overline{Q}$ is uniquely minimized up to group relabeling at $\theta_k =\theta_k^*$, $\forall k$, and $k_i = k$ for $i\in G_k$ if all $E[x_{i1}x_{i1}']$ are positive definite.\footnote{$(\btheta,\gamma_N)$ and $(\overline{\btheta}, \overline{\gamma}_N)$ are equivalent after relabeling of groups if and only if there exists a permutation $\sigma:[K]\to[K]$ such that $\overline{\theta}_{\sigma(k)}=\theta_k$ for all $k\in[K]$ and $\overline{k}_i=\sigma(k_i)$ for all $i$. In other words, $(\btheta,\gamma_N)$ and $(\overline{\btheta}, \overline{\gamma}_N)$ are equivalent if they produce the same group structure.} This fact gives a clear interpretation to the K-means estimator (i.e., the minimizer of the sample analogue of $\overline{Q}$) under the exact group structure; the K-means estimator estimates the group-level slopes and the group structure among $N$ cross-sections.

\section{Weak Group Structure}\label{sec:weak_group}

To study the K-means minimization problem under a more general setting, let us introduce the \textit{weak} group structure (WGS), defined as:
\begin{definition}[Weak group structure]\label{def:wgroup}
    If there exist distinct $\theta_1^*,\ldots,\theta_K^*\in\Theta$ such that the following conditions hold, then we say that $\{\beta_i^0\}$ has the weak group structure:
    
    $N$ cross-sections are partitioned as
        \begin{align}
            \left\{1,\ldots,N\right\} = \left(\bigcup_{k=1}^K G_k\right)\bigcup\mathcal{P},
        \end{align}
    where all $G_k$ are nonempty,
    \begin{align}
        \beta_i^0=\theta_k^* \ \text{ for } \ i\in G_k 
    \end{align}
    for each $k\in[K]$, and for $i\in\mathcal{P}$,
    \begin{align}
        \beta_i^0\neq \theta_k^*
    \end{align}
    for any $k\in[K]$.
\end{definition}
Under the WGS, $G_k$ forms the $k$-th ``group" with slope $\theta_k^*$, while $\mathcal{P}$ is the collection of units which deviate from any group. Although $G_k$ cannot be viewed as groups in the same sense as under the exact group structure, we may still call them so because they can be characterized by the baseline slopes $\theta_k^*$.

It is clear that the WGS generalizes the exact group structure. Moreover, the WGS arises naturally from finite-mixture/regime-switching panel models, as illustrated in Example \ref{exm:ags} below.

\begin{exm}\label{exm:ags}
Consider panel data in which observations are generated under a finite number of latent response regimes. A prominent example is the latent-class stochastic-frontier literature, where discrete latent classes or Markov-switching specifications are used to accommodate unobserved differences in production technologies across firms \citep{oreaEfficiencyMeasurementUsing2004,tsionasMarkovSwitchingStochastic2004}. In this framework, once the unit-specific time-varying latent regime is integrated out, the firm-specific mean response coefficients satisfy Definition \ref{def:wgroup} if there are ``sticking" firms.

Let $y_{it}\in\mathbb R$ denote the performance of firm $i$ in period $t$, and let $x_{it}\in\mathbb R^p$ be a vector of covariates. Suppose that there are $K$ latent operating regimes. Let $S_{it}\in[K]$ denote the latent regime associated with firm $i$ in period $t$, and let $\gamma_k\in\mathbb R^p$ denote the response coefficient under regime $k$ and be distinct across regimes. Conditional on $S_{it}=k$, firm performance is given by $x_{it}'\gamma_k+v_{it}$, where $v_{it}$ is an idiosyncratic error. In other words:
\begin{align}
    y_{it} = x_{it}'\gamma_{S_{it}} + v_{it}.
\end{align}
Suppose that each firm $i$ has time-invariant firm-specific mixing proportions $a_i=(a_{i1},\ldots,a_{iK})', a_{ik}\geq0, \sum_{k=1}^K a_{ik}=1$. Writing $X_i=(x_{i1},\ldots,x_{iT})$, assume that
\begin{align}
    P(S_{it}=k\mid X_i)=a_{ik}
\end{align}
and $E[v_{it}\mid X_i]=0$. The conditional mean response is then
\begin{align}
E[y_{it}\mid X_i] = x_{it}'\sum_{k=1}^K a_{ik}\gamma_k = x_{it}'\beta_i,
\end{align}
where $\beta_i=\sum_{k=1}^K a_{ik}\gamma_k$. Defining $\varepsilon_{it}\coloneq y_{it} - E[y_{it}\mid X_i]$, we obtain model \eqref{eqn:model} with this $\beta_i$. Furthermore, if for each $k\in[K]$ there exists some $i\in[N]$ such that $a_{ik}=1$ (sticking firms), this yields the WGS.

\end{exm}

\begin{exm}\label{exm:pstr_mean}
Consider panel data in which response coefficients depend on a unit-specific threshold or transition variable $q_{it}$. Setting individual and time effects to zero for simplicity, write
\begin{align*}
    y_{it}=x_{it}'\sum_{k=1}^K g_k(q_{it})\gamma_k+v_{it},
\end{align*}
where $\gamma_1,\ldots,\gamma_K\in\mathbb R^p$ are distinct common response coefficients, and $g_k:\mathbb R\to[0,1]$ are measurable functions satisfying $\sum_{k=1}^K g_k(q)=1$ for every $q$.

The panel threshold model of \citet{hansenThresholdEffectsNondynamic1999}, including its multiple-threshold extension, is obtained by taking $g_k(q)=1\{c_{k-1}<q\leq c_k\}$ with $-\infty=c_0<c_1<\cdots<c_{K-1}<c_K=\infty$. For $K=2$, the choices $g_1(q)=1-g_2(q)$ and $g_2(q)=\{1+\exp[-\lambda(q-c)]\}^{-1}$ $(\lambda>0)$ give the logistic panel smooth transition regression (PSTR) specification of \citet{gonzalezPanelSmoothTransition2017}, with $\gamma_1$ and $\gamma_2$ as its two extreme-regime slopes.

Writing $X_i=(x_{i1},\ldots,x_{iT})$, assume additionally that
\begin{align*}
    E[g_k(q_{it})\mid X_i]=a_{ik},
\end{align*}
and $E[v_{it}\mid X_i]=0$ where $a_{ik}$ is unit-specific and constant over $t$. The first restriction holds, for example, if $\{q_{it}\}_t$ is strictly stationary and independent of $X_i$. Conditional expectation of $y_{it}$ is then given by
\begin{align*}
    E[y_{it}\mid X_i]
    &=x_{it}'\sum_{k=1}^K a_{ik}\gamma_k
    =x_{it}'\beta_i,
\end{align*}
where $\beta_i=\sum_{k=1}^K a_{ik}\gamma_k$ is a convex combination of $\gamma_k$'s, since $a_{ik}\geq0$ and $\sum_{k=1}^K a_{ik}=1$ by restriction. Defining $\varepsilon_{it}\coloneqq y_{it}-E[y_{it}\mid X_i]$, we obtain model \eqref{eqn:model}. The weights are regime probabilities in threshold regression and mean transition weights in PSTR.
\end{exm}

To illustrate how the minimizer of $\overline{Q}$ can be characterized under the WGS, let us first consider a simple location model with $K=2$. 

\begin{lem}\label{lem:equal_weight}
    Consider \eqref{eqn:model} satisfying Definition \ref{def:wgroup} with $x_{it}=1$ and $K=2$: $y_{it}=\beta_i^0 + \varepsilon_{it}$, where $\beta_i^0=\theta_1^*$ for $i\in G_1 \subset [N-1]$, $\beta_i^0=\theta_2^*$ for $i\in G_2\subset [N-1]$ ($G_1\cup G_2 = [N-1]$, $\theta_1^*\neq \theta_2^*$), and $\beta_N^0\notin \{\theta_1^*, \theta_2^*\}$ for $i=N$. Assume $\theta_1^*$, $\theta_2^*$ and $\beta_N^0$ are all fixed and finite, and any convex combination of $\{\beta_i^0\}$ belongs to $\Theta$. Define $N_1= |G_1|$ and $N_2= |G_2|$. Suppose $\liminf_{N\to\infty}(N_j/N)>0, \ j=1,2$, and $N$ is sufficiently large.

    Let $\overline{g}=1$ if $|\theta_1^*-\beta_N^0|<|\theta_2^*-\beta_N^0|$, and $\overline{g}=2$ if $|\theta_2^*-\beta_N^0| < |\theta_1^*-\beta_N^0|$, and define $\widetilde{g} \in \{1,2\} \setminus \{\overline{g}\}$. If $|\theta_1^*-\beta_N^0|\neq|\theta_2^*-\beta_N^0|$, then $\overline{Q}(\btheta,\gamma_N)=N^{-1}\sum_{i=1}^N(\beta_i^0-\theta_{k_i})^2$ has the following unique minimizer up to group relabeling: $\theta_{N,1}^0=(N_{\overline{g}}\theta_{\overline{g}}^* + \beta_N^0)/(N_{\overline{g}}+1)\to\theta_{\overline{g}}^*$, $\theta_{N,2}^0=\theta_{\widetilde{g}}^*$, $k_i^0=1$ for $i\in G_{\overline{g}}$, $k_i^0=2$ for $i\in G_{\widetilde{g}}$, and $k_N^0=1$.

    If $|\theta_1^*-\beta_N^0|=|\theta_2^*-\beta_N^0|$, and if $N_1=N_2=(N-1)/2$, then $\overline{Q}$ is minimized at $(\btheta,\gamma_N)=(\btheta_{N}^{(1)}, \gamma_N^{(1)})$ and $(\btheta,\gamma_N)=(\btheta_{N}^{(2)}, \gamma_N^{(2)})$, where $\theta_{N,1}^{(1)} = (N_1\theta_1^* + \beta_N^0)/(N_1+1)$, $\theta_{N,2}^{(1)} = \theta_2^*$, $k_i^{(1)}=1$ for $i\in G_1$, $k_i^{(1)}=2$ for $i\in G_2$, and $k_N^{(1)}=1$, while $\theta_{N,1}^{(2)} = (N_2\theta_2^* + \beta_N^0)/(N_2+1)$, $\theta_{N,2}^{(2)} = \theta_1^*$, $k_i^{(2)}=2$ for $i\in G_1$, $k_i^{(2)}=1$ for $i\in G_2$, and $k_N^{(2)}=1$; that is, $\overline{Q}$ has two global minima.\footnote{If $|\theta_1^*-\beta_N^0|=|\theta_2^*-\beta_N^0|$ but $N_1\neq N_2$, then one of $(\btheta_{N}^{(1)}, \gamma_N^{(1)})$ and $(\btheta_{N}^{(2)}, \gamma_N^{(2)})$ is the unique minimizer, and the other one is a local minimizer for finite $N$. But both of them are asymptotically global minimizers in the sense that $|\overline{Q}(\btheta_{N}^{(1)}, \gamma_N^{(1)}) - \overline{Q}(\btheta_{N}^{(2)}, \gamma_N^{(2)})|\to0$ as $N\to\infty$.}
\end{lem}

Three points are worth mentioning. First, the minimizer of \eqref{def:inf_objective} puts units $i\in G_1$ and $j\in G_2$ in different groups (i.e., $k_i^0\neq k_j^0$), and unit $i=N$ is assigned to the closer of $G_1$ and $G_2$, depending on the distances from unit $N$ to $G_1$ and $G_2$, i.e., $|\theta_1^*-\beta_N^0|$ and $|\theta_2^*-\beta_N^0|$. Second, the minimizing intercept, $\theta_{N,j}^{0}$, is the average, or centroid, of $\beta_i^0$, where the average is taken within the group of units $i$ with $k_i^0=j$ ($j\in\{1,2\}$). Consequently, the K-means centroids of $\beta_i^0$ depend on $N$ and are different from the baseline group-level intercepts $(\theta_1^*,\theta_2^*)$ in finite samples, but they are identical in the limit. Third, to identify a unique closest baseline slope for $i=N$, the case where unit $N$ is equally distant from $G_1$ and $G_2$ ($|\theta_1^*-\beta_N^0|=|\theta_2^*-\beta_N^0|$) should be excluded. This is because the two group-level slopes are qualified to be labeled as the closest slope to such a unit. This argument can be extended to a more general regression model where there are $K$ groups and many units that do not belong to any group.

\begin{lem}\label{lem:minimizer_consistency}
    Consider \eqref{eqn:model} satisfying Definition \ref{def:wgroup}. Let the following conditions hold:
    \begin{itemize}
        \item[(a)] $\Theta$ is compact.
    
        \item[(b)] There exists some constant $c'>0$ such that $d^*\coloneqq \min_{k\neq\ell}\|\theta_k^*-\theta_\ell^*\|>c'$.

        \item[(c)] There exist some finite positive constants $c_0$ and $c_1$ such that $c_0<\lambda_{\min}(E[x_{i1}x_{i1}'])\leq \lambda_{\max}(E[x_{i1}x_{i1}'])<c_1$ for all $i$.

        \item[(d)] $\overline{\delta}_N^2|\cP|/\min_{k\in[K]}N_k\to0$ as $N\to\infty$, where $N_k\coloneqq |G_k|$, and $\overline{\delta}_N\coloneqq \max_{i\in\cP}\max_{k\in[K]}\|\beta_i^0-\theta_k^*\|$.\footnote{If $\cP=\varnothing$, we set $\overline\delta_N=0$.}  
    \end{itemize}

    Then, defining $\btheta^*=(\theta_1^*,\ldots,\theta_K^*)$, we have, for any global minimizer $\btheta_N^0$ of $\overline{Q}$, $d_H(\btheta_N^0,\btheta^*)\to0$ as $N\to\infty$.
\end{lem}

Lemma \ref{lem:minimizer_consistency} shows that any global minimizer of the K-means objective function converges to the latent baseline slope $\btheta^*$ under regularity conditions. While conditions (a)--(c) are somewhat standard, condition (d) controls the deviations of $\beta_i^0$ from $\btheta^*$ for $i\in\cP$ and the cardinality of $\cP$. Intuitively speaking, condition (d) ensures that $\theta_1^*,\ldots,\theta_K^*$ may legitimately be called the ``baseline" slopes. Given Lemma \ref{lem:minimizer_consistency}, minimizing the K-means objective function may be justified even when the group structure does not exactly hold. But Lemma \ref{lem:minimizer_consistency} does not allow us to fully characterize the resulting minimizing slopes $\btheta_N^0$. Lemma \ref{lem:minimizer_characterize} below does this by imposing additional restrictions.

\begin{lem}\label{lem:minimizer_characterize}
    Consider the same model and conditions as in Lemma \ref{lem:minimizer_consistency}. Additionally, assume the following:
    \begin{itemize}
         \item[(e)] The vertices $\btheta^*=(\theta_1^*,\ldots,\theta_K^*)$ are fixed as $N\to\infty$, and there exists some $r>0$ such that the closed $r$-ball whose center is $\theta_k^*$ is contained in $\Theta$ for all $k\in[K]$, i.e.,
        \[
         \{\vartheta\in\mathbb R^p:\|\vartheta-\theta_k^*\|\leq r\}\subset\Theta
         \qquad\text{for all }k\in[K].
        \]

        \item[(f)] $\cP$ is partitioned as $\cP=\bigcup_{k=1}^K \cP_k$, where for $i\in\cP_k$, $Q_i(\theta_k^*)<Q_i(\theta_\ell^*)$ for all $\ell\neq k$ with $Q_i(\theta)\coloneqq (\beta_i^0-\theta)'E[x_{i1}x_{i1}'](\beta_i^0-\theta)$.

        \item[(g)] $\overline{\delta}_N^2a_N^2/m_N\to0$ as $N\to\infty$, where $a_N\coloneqq \sqrt{|\cP|/\min_{k\in[K]}N_k}$, and $m_N\coloneqq \min_{k\in[K]}\min_{i\in\cP_k}\min_{\ell\neq k}(Q_i(\theta_\ell^*) - Q_i(\theta_k^*))$.\footnote{If $\cP_k=\varnothing$ for some $k$, the minimum defining $m_N$ is taken over nonempty $\cP_k$'s.}
    \end{itemize}

    Then, for sufficiently large $N$, $\overline{Q}(\btheta,\gamma_N)$ has the following unique global minimizer up to group relabeling:
    \begin{align}
        \theta_{N,k}^0
        =\left(\sum_{i\in G_k\cup \cP_k}E[x_{i1}x_{i1}^{\prime}]\right)^{-1}
        \left\{\sum_{i\in G_k}E[x_{i1}x_{i1}^{\prime}]\theta_k^*+\sum_{i\in\cP_k}E[x_{i1}x_{i1}^{\prime}]\beta_i^0\right\}\to\theta_k^*,
    \end{align}
    and $k_i^0=k$ for $i\in G_k\cup\cP_k$ for all $k\in[K]$.
\end{lem}

Condition (e) guarantees that weighted centroids of $\beta_i^0$ are asymptotically feasible solutions to $\min\overline{Q}$. Condition (f) implies that for each $i\in\cP$ there exists a unique closest vertex $\theta_k^*$ in the sense that it strictly minimizes the unit-level objective function $Q_i(\theta)$ among $\theta_1^*,\ldots,\theta_K^*$. Note that a tie $Q_i(\theta_\ell^*) = Q_i(\theta_k^*)$ is not allowed (recall the discussion following Lemma \ref{lem:equal_weight}). 

In Lemma \ref{lem:minimizer_characterize}, the unique minimizer of $\overline{Q}$ assembles units $i\in G_k \cup \cP_k$---those for which $\theta_k^*$ is the closest baseline slope---in the same group. $\theta_{N,k}^0$ are consequently the weighted centroids of $\beta_i^0$ (with weights given by $E[x_{i1}x_{i1}']$) taken within the groups thus formed. In a special case where $E[x_{i1}x_{i1}']=1$ for all $i$, $\theta_{N,k}^0$ are given by $\theta_{N,k}^0=(N_k + |\cP_k|)^{-1}(N_k\theta_k^* + \sum_{i\in\cP_k}\beta_i^0)$, that is, the centroids or averages. Again they differ from the latent group-level slopes in finite samples but asymptotically coincide with them. For this reason, we will use $\btheta^0=(\theta_1^0,\ldots,\theta_K^0)$ to denote both $\btheta^*$ and the limit of $\btheta_N^0$ in what follows. Also let us call $\btheta_N^0$ and $\btheta^0$ the pseudo-true and true baseline slopes, respectively.

The discussion above points out that, if the group structure does not exactly hold, the unique minimizer $\btheta_{N}^0$ of $\overline{Q}$ (if it exists) may depend on $N$ unlike under the exact group structure, and that $\btheta_N^0$ converges to the latent baseline slopes as $N\to\infty$ under suitable conditions. In what follows, we assume these results as high-level conditions, bearing in mind that primitive conditions are given in Lemmas \ref{lem:minimizer_consistency} and \ref{lem:minimizer_characterize}. 

\begin{asm}\label{asm:unique_min}
    \noindent (a) For sufficiently large $N$, a unique minimizer $(\btheta_{N}^0,\gamma_N^0) = \argmin_{(\btheta,\gamma_N)}\overline{Q}(\btheta,\gamma_N)$ exists up to group relabeling. 

    \noindent (b) There exists a $\btheta^0=(\theta_1^0,\ldots,\theta_K^0)$ such that $d_H(\btheta_{N}^0,\btheta^0)\to0$ as $N\to\infty$, where $d_H$ is the Hausdorff distance.\footnote{For $\btheta,\overline{\btheta}\in\Theta^K$, the Hausdorff distance is defined as $d_H(\btheta,\overline{\btheta})=\max\{\max_{k\in[K]}\min_{\widetilde{k}\in[K]}\|\theta_{\widetilde{k}}-\overline{\theta}_k\|,\max_{\widetilde{k}\in[K]}\min_{k\in[K]}\|\theta_{\widetilde{k}}-\overline{\theta}_k\|\}$.}

    \noindent (c) $\theta_1^0,\ldots,\theta_K^0$ are all distinct.
\end{asm}

\section{Projection Onto the Convex Hull of Baselines}\label{sec:approximate}

The analysis in Section~\ref{sec:weak_group} shows that, under the WGS, population K-means groups units that share the same closest baseline slope, and its minimizing slopes converge to the latent baselines. Clustering therefore provides useful information about the individual slopes. Our objective is to develop a concrete procedure that leverages this information to capture heterogeneity. To this end, we project individual slopes onto the convex hull of the baseline slopes, allowing each unit to be related to several discrete types.

This approach is in line with existing applications. For example, \citet{marquesUsingClusteringEnsemble2020} point out that hard clustering may not fully capture heterogeneity in banking business models because banks can combine features of several types following a merger or acquisition. In marketing, \citet{ringelMultimarketMembershipMapping2023} argues that products can compete simultaneously in several submarkets characterized by common patterns in consumer preferences, while \citet{wedelFuzzyClusterwiseRegression1989} emphasize that consumers can belong to several segments described by common preference patterns. These studies utilize common patterns while allowing individual units to have nonexclusive relationships with them. Furthermore, as illustrated in Examples~\ref{exm:ags} and~\ref{exm:pstr_mean}, the convex-combination representation has a good econometric motivation because it can be obtained from the conditional expectation function of certain latent-class, threshold, and smooth transition regression models.

\subsection{Representation via projection}\label{subsec:ags_defined}

Define $\Delta^{K-1} \coloneqq\{w=(w_1,\ldots,w_K)\in\mathbb{R}^K:w_k\geq 0, \sum_{k=1}^Kw_k = 1\}$, and let $\mathcal C(\btheta)\coloneqq\{\btheta w:w\in\Delta^{K-1}\}$ denote the convex hull of $\btheta$. Consider minimizing the mean squared prediction error of $y_{it}$ by $x_{it}'a$ over $a\in \mathcal{C}(\btheta^0)$:
\begin{align}
    &\min_{w\in \Delta^{K-1}}E\left[\left(y_{it} - x_{it}'\btheta^0w\right)^2\right]  = E\left[\varepsilon_{it}^2\right]
        +\min_{w\in \Delta^{K-1}}\left(\beta_i^0-\btheta^0w\right)'E\left[x_{it}x_{it}'\right]\left(\beta_i^0-\btheta^0w\right),
\end{align}
where the equality follows from \eqref{eqn:model} and Assumption \ref{asm:linear_projection}(a), and the existence of a minimizer is guaranteed by $\Delta^{K-1}$ being closed and compact. Based on this representation, we define for each $i$ the individual weight by
\begin{align}
    w_i=(w_{i,1},\ldots,w_{i,K}) \in \argmin_{w\in \Delta^{K-1}}\overline L_i\left(w\right),
    \label{def:projection_weight}
\end{align}
where $\overline L_i(w)\coloneqq(\beta_i^0-\btheta^0w)'E[x_{i1}x_{i1}'](\beta_i^0-\btheta^0w)$. For any $w_i$ satisfying \eqref{def:projection_weight}, $\btheta^0w_i$ is the projection of $\beta_i^0$ onto $\mathcal C(\btheta^0)$. While $w_i$ may not be unique without additional assumptions, the projection is unique because $E[x_{i1}x_{i1}']$ is positive definite by Assumption \ref{asm:linear_projection}(a); see the discussion in Section \ref{subsec:add_projection}. Let $\delta_i$ denote the projection error, so that
\begin{align}
    \beta_i^0=\btheta^0w_i+\delta_i.
    \label{eqn:projection_slope}
\end{align}
Under Definition \ref{def:wgroup}, we take $(w_i,\delta_i)=(e_k,0)$ for $i\in G_k$. If $i\in\cP$ but $\beta_i^0\in \mathcal C(\btheta^0)$, then $\delta_i=0$. If $\delta_i=0$ and $w_i$ is unique, then $w_{i,k}$ can be interpreted as denoting the grade of membership of $i$ to group $k$. In what follows, we shall call the baseline slopes $\btheta^0$ \textit{vertices}.

To facilitate the estimation of $\btheta^0$ and $w_i$, projection errors $\delta_i$ are treated as nuisance parameters. Accordingly, we will propose estimators for $\btheta^0$, $w_i$, and the projected slope $\btheta^0w_i$. Note that every $\beta_i^0$ satisfies \eqref{eqn:projection_slope} with $\delta_i=0$ in econometric models given in Examples \ref{exm:ags} and \ref{exm:pstr_mean}, upon taking conditional expectation. Therefore, the proposed estimator for the projected slope also estimates $\beta_i^0$ itself in such a case. This interpretation underpins the empirical analysis in Section \ref{sec:empirical}.

When $\delta_i\neq0$ in general, the magnitude of $\|\delta_i\|$ determines the approximation accuracy of the convex projection. One extreme case is that $\|\delta_i\|$ is so large that the convex projection approximates $\beta_i^0$ too poorly and hence the individual time regression estimator, which is asymptotically unbiased, is preferred. Therefore, it is important in applications to determine which estimator (convex projection or individual) to use; this is a topic discussed in Section \ref{sec:selection}.

\subsection{Uniqueness of individual weights}\label{subsec:id_weight}

In this section, we discuss conditions under which $w_i$ in \eqref{def:projection_weight} is unique. Below, we argue that the solution to \eqref{def:projection_weight} is unique if the columns of $\btheta^0=(\theta_1^0,\ldots,\theta_K^0)$ are affinely independent. The columns of $\btheta^0$ are said to be affinely independent if the $p\times (K-1)$ matrix $A_k(\btheta^0)\coloneqq (\theta_{\ell}^0 - \theta_k^0)_{\ell\neq k}$ is of full column rank for any $k\in[K]$. The uniqueness condition needs to be discussed separately for the cases where $p\geq K-1$ and $p < K-1$.

First consider the case $p \geq K-1$. To see that the affine independence of the columns of $\btheta^0$ is sufficient for the uniqueness of the solution, rewrite \eqref{eqn:projection_slope} as $A_k(\btheta^0)w_{i,-k}=\beta_i^0-\delta_i-\theta_k^0$, where we used the sum-to-one property of $w_i$ to obtain
\begin{align}
    \btheta^0w_i = \sum_{\ell=1}^Kw_{i,\ell}\theta_\ell^0 = \sum_{\ell\neq k}w_{i,\ell}\left(\theta_\ell^0 - \theta_k^0\right) + \theta_k^0\sum_{\ell=1}^Kw_{i,\ell} = A_k\left(\btheta^0\right)w_{i,-k} + \theta_k^0,
\end{align}
with $w_{i,-k}$ a $(K-1)\times 1$ vector obtained by deleting the $k$-th element of $w_i$. Since the projected slope $\beta_i^0-\delta_i$ is unique, a standard result of linear algebra implies that the solution to $A_k(\btheta^0)w_{i,-k}=\beta_i^0-\delta_i-\theta_k^0$ is unique if $A_k(\btheta^0)$ is of full column rank, showing that the affine independence of the columns of $\btheta^0$ is sufficient for the uniqueness of the weight in \eqref{def:projection_weight}.\footnote{In fact, affine independence is necessary and sufficient for all $\beta$ in the convex hull of $\btheta^0$ to have unique barycentric coordinates.} We shall denote this unique weight by $w_i^0$ under this affine independence.

The unique weight facilitates estimation. In Section \ref{sec:est}, we estimate the weight parameter using the following least squares objective function for each unit $i$:
\begin{align}
    L_i\left(w,\btheta\right) \coloneqq \frac{1}{T}\sum_{t=1}^T\left(y_{it}-x_{it}'\btheta w\right)^2
    =\frac{1}{T}\sum_{t=1}^T\left\{\sum_{k=1}^Kw_k\left(y_{it}-x_{it}'\theta_k\right)\right\}^2.
\end{align}
Suppose we have some consistent estimator $\widehat{\btheta}$ for $\btheta^0$. Inserting $\btheta=\widehat{\btheta}$ into $L_i(w,\btheta)$, we obtain
\begin{align}
    \widehat{L}_i\left(w\right)
    \coloneqq L_i\left(w,\widehat{\btheta}\right)
    &=\frac{1}{T}\sum_{t=1}^T\left\{\sum_{k=1}^Kw_k\left(y_{it}-x_{it}'\widehat{\theta}_k\right)\right\}^2 \\
    &\stackrel{p}{\to} \left(\beta_i^0-\btheta^0w\right)'E\left[x_{i1}x_{i1}'\right]\left(\beta_i^0-\btheta^0w\right)+\sigma_i^2
    =\overline L_i\left(w\right)+\sigma_i^2,
\end{align}
under suitable conditions (including Assumptions \ref{asm:linear_projection} and \ref{asm:unique_min}), where $\sigma_i^2\coloneqq\allowbreak \plim_{T\to\infty}T^{-1}\sum_{t=1}^T\varepsilon_{it}^2$; see the proof of Theorem \ref{thm:consitency_weight} given below. Apart from the constant $\sigma_i^2$, this limit is the objective function defining $w_i$ in \eqref{def:projection_weight}. By the definition of $w_i^0$, $\overline L_i(w)$ is uniquely minimized at $w=w_i^0$. Consequently, minimizing $\widehat{L}_i(w)$ is asymptotically equivalent to minimizing $\overline{L}_i(w)$, and hence the solution to $\min \widehat{L}_i(w)$ is consistent. We will formally prove this in Section \ref{sec:theory} relying on the standard theory of extremum estimators.

Next consider the case $p<K-1$. In this case, the minimizer of $\overline{L}_i(w)$ is not unique in general since $A_k(\btheta^0)$ does not have full column rank. To facilitate the discussion on the uniqueness of weights, it is helpful to restrict the parameter space to the set of sparse weights, i.e., weights with (at least) $K-1-p$ zero elements. A benefit from such a restriction is that, if the position of zeros in $w_i$ were determined a priori, then the affine independence of any $(p+1)$ columns of $\btheta^0$ is sufficient for $w_i$ to be unique. In such a case, $\overline{L}_i(w)$ is minimized at this unique value if the parameter space is restricted such that each weight satisfies the zero restriction determined a priori.

However, the position of zeros is usually unknown in advance. In such a situation, there may be several weights (with at least $K-1-p$ zeros) that satisfy \eqref{eqn:projection_slope}. To state this formally, we restrict the parameter space such that its points have at least $K-1-p$ zeros, denoted by $\Delta_0^{K-1}$:
\begin{align}
    \Delta_0^{K-1} \coloneqq\left\{w\in\Delta^{K-1}: \text{ at least } K-1-p \text{ elements of } w \text{ are } 0\right\}.
\end{align}
Then, for each $i$, there exists a nonempty finite subset $\Delta_{0,i}^{K-1}\coloneqq \{w_i\in\Delta_0^{K-1}:\btheta^0w_i=\beta_i^0-\delta_i\}$ of $\Delta_0^{K-1}$.\footnote{Nonemptiness follows from \eqref{eqn:add_sparse_hull} below, and finiteness follows from the finiteness of $\binom{K}{K-1-p}$ and Assumption \ref{asm:linear_eqn_solution}(b) below.} In this case $\overline{L}_i(w)$ is minimized over $\Delta_{0,i}^{K-1}$ and hence may have multiple minima. This does not necessarily hinder consistent estimation of the projected slope $\btheta^0w_i=\beta_i^0-\delta_i$ as long as one of $w_i\in\Delta_{0,i}^{K-1}$ is asymptotically picked by some weight estimator, but any ``structural" interpretation of the weight estimate will be dismissed without additional restrictions since there is no knowing which $w_i\in\Delta_{0,i}^{K-1}$ the weight estimator actually estimates; see Sections \ref{subsec:est_weight} and \ref{subsubsec:asym_weight} for further discussions.

Let us summarize the above discussion.

\begin{asm}\label{asm:linear_eqn_solution}
    \noindent (a) If $p\geq K-1$, the columns of $\btheta^0$ are affinely independent.

    \noindent (b) If $p<K-1$, all $w_i$ belong to $\Delta_0^{K-1}$, and any $(p+1)$ columns of $\btheta^0$ are affinely independent.
\end{asm}

\subsection{Interpreting heterogeneity beyond group assignments}\label{subsec:interpret_weights}

The weights describe the individual response relative to the baselines. In Example \ref{exm:ags}, they are regime exposure probabilities. In Example \ref{exm:pstr_mean}, they are regime probabilities in threshold regression and mean transition weights in PSTR. If the weights are unique, information about them gives us a deeper insight into heterogeneity than hard clustering.

Consider units whose slopes satisfy $\beta_i^0=\btheta^0w_i^0$ with unique weights. Under the conditions of Lemma \ref{lem:minimizer_characterize}, their population group assignments satisfy, for sufficiently large $N$,
\begin{align*}
    k_i^0=\argmin_{k\in[K]}
    (\beta_i^0-\theta_k^0)'E[x_{i1}x_{i1}'](\beta_i^0-\theta_k^0).
\end{align*}
This selects the best baseline approximation to the individual response, but need not select a type with the largest weight in $w_i^0$, $\argmax_{k\in[K]} w_{i,k}^0$. Therefore, a unique assignment does not necessarily tell us the dominant type in the convex-combination representation.

An advantage of the weighted-average representation over hard clustering is that it allows each individual coefficient to be decomposed into positive and negative contributions from the baselines. Writing $\theta_{j,k}^0$ for the $j$-th element of $\theta_k^0$, we have
\begin{align}\label{eqn:response_cancellation}
    \beta_{i,j}^0
    =\sum_{k=1}^K w_{i,k}^0(\theta_{j,k}^0)_+
    -\sum_{k=1}^K w_{i,k}^0(-\theta_{j,k}^0)_+,
\end{align}
where $(u)_+=\max\{u,0\}$. The two sums give the magnitudes of the weighted positive and negative contributions. A near-zero net response can reflect either small contributions on both sides or cancellation between substantial contributions of opposite sign. This interpretation is illustrated in our application in Section \ref{sec:empirical}.

For illustration, let $p=2$, $K=3$, and $E[x_{i1}x_{i1}']=I_2$, with the affinely independent vertices $\theta_1^0=(-1,0)'$, $\theta_2^0=(2,0)'$, $\theta_3^0=(0,1/2)'$. A unit with $w_i^0=(2/3,1/3,0)'$ has $\beta_i^0=(0,0)'$. Its squared distances from the three baselines are $1$, $4$, and $1/4$, respectively. Thus, although type~1 has the largest weight, the unit's closest type is type~3, on which it places zero weight. For $\beta_i^0$, its first coefficient is zero because the negative contribution $-2/3$ from type~1 cancels the positive contribution $2/3$ from type~2. A unit with $\beta_i^0=\theta_3^0$ also has $k_i^0=3$ and a zero first coefficient, but both positive and negative contributions are zero. Hence, the same hard label and the same response to one covariate can arise from quite different relationships with the baselines. The convex-combination representation allows us to distinguish these cases.

\begin{rem}
    The above interpretation of the weights is not permitted when the weight parameters are not uniquely determined (as can occur when $p<K-1$). Even in such a case, the weighted-average representation is still useful, because if some estimator $\widehat{\btheta}$ for $\btheta^0$ is calculated using information from all cross-sections, then, for units with $\delta_i=0$, estimators for $\beta_i^0$ based on the weighted-average representation and $\widehat{\btheta}$ are expected to be more efficient than the unit-wise regression estimators, each of which uses only the time series of a single cross-section and does not improve as $N\to\infty$. A detailed analysis is given in Section \ref{subsec:add_convex_improvement} below.
\end{rem}

\section{Estimation Approach}\label{sec:est}

In this section, we detail the procedure to estimate $\btheta$ and $\{w_i\}$.

\subsection{First step: K-means clustering of cross-sections}\label{subsec:est_vertices}

For $\gamma_N = (k_1,\ldots,k_N)\in[K]^N$, we define the empirical K-means objective function:
\begin{align}
    \widehat{Q}(\btheta,\gamma_N) \coloneqq \frac{1}{NT}\sum_{i=1}^N\sum_{t=1}^T\left(y_{it} - x_{it}'\theta_{k_i}\right)^2.
    \label{def:objective}
\end{align}

Let $(\widehat{\btheta},\widehat{\gamma}_N)$ denote the minimizer of \eqref{def:objective}. In this step, we are interested in $\widehat{\btheta} \coloneqq (\widehat{\theta}_1, \ldots, \widehat{\theta}_K)$ only, and $\widehat{\gamma}_N = (\widehat{k}_1,\ldots,\widehat{k}_N)$ is not used in the subsequent estimation steps since it is interpreted at best as a discrete approximation of the individual weights that are potentially continuous.\footnote{The estimates of $\beta_i$ based on K-means, $\dot{\beta}_i = \widehat{\theta}_{\widehat{k}_i}$ (say), can be written as $\dot{\beta}_i=\widehat{\btheta}e_{\widehat{k}_i}$; that is, each $\widehat{k}_i$ is equivalent to a discrete weight $e_{\widehat{k}_i}$.}

\subsection{Second step: estimation of individual weights}\label{subsec:est_weight}

As in Section \ref{subsec:id_weight}, we discuss separately the cases with $p\geq K-1$ and $p<K-1$. When $p\geq K-1$, the estimator of individual weight $w_i^0$ is the minimizer of $\widehat{L}_i(w)$:
\begin{align}
    \widehat{w}_i
    =\argmin_{w\in\Delta^{K-1}}\widehat{L}_i(w) =\argmin_{w\in\Delta^{K-1}}\frac{1}{T}\sum_{t=1}^T\left\{\sum_{k=1}^Kw_{k}\left(y_{it}-x_{it}'\widehat{\theta}_k\right)\right\}^2 = \argmin_{w\in\Delta^{K-1}}w'\widehat{\Sigma}_iw,
    \label{def:weight_est}
\end{align}
where $\widehat{\Sigma}_i =T^{-1}\sum_{t=1}^T\widehat{\varepsilon}_{it}\widehat{\varepsilon}_{it}'$ with $\widehat{\varepsilon}_{it} = (\widehat{\varepsilon}_{it,1}, \widehat{\varepsilon}_{it,2}, \ldots, \widehat{\varepsilon}_{it,K})'$ and $\widehat{\varepsilon}_{it,k}\coloneqq y_{it}-x_{it}'\widehat{\theta}_k, \ k\in[K]$. Since minimization \eqref{def:weight_est} is a quadratic programming problem with linear constraints, ready-made packages for solving \eqref{def:weight_est} are available in statistical software.

Next consider the case $p<K-1$. In this case, we restrict the parameter space for $\widehat{L}_i(w)$ to $\Delta_0^{K-1}$, given Assumption \ref{asm:linear_eqn_solution}(b) (sparsity). Additionally, we write $\Delta_0^{K-1}$ as the union of $H\coloneqq\binom{K}{K-1-p}$ subsets as $\Delta_0^{K-1} = \bigcup_{h\in[H]}\Delta_{0,h}^{K-1}$, where each $\Delta_{0,h}^{K-1}$ is a set of possible weights with zero elements in (at least) particular $K-1-p$ coordinates. Then, the weight ``estimator" is defined as
\begin{align}
\widehat{w}_i = \argmin_{w\in\Delta_0^{K-1}}\widehat{L}_i(w) = \argmin_{w\in\{\widehat{w}_1,\ldots,\widehat{w}_H\}}\widehat{L}_i(w),
\end{align}
with $\widehat{w}_h\coloneqq\argmin_{w\in\Delta_{0,h}^{K-1}}\widehat{L}_i(w)$. It should be emphasized that there is no knowing what $\widehat{w}_i$ actually estimates in this case. This is because, as verified below, $\widehat{w}_i$ asymptotically picks one of $w_i\in\Delta_{0,i}^{K-1}$ that satisfies \eqref{eqn:projection_slope}. 

In both cases, the estimators for the projected slopes are given by $\widehat{\beta}_i = \widehat{\btheta}\widehat{w}_i = \sum_{k=1}^K\widehat{w}_{i,k}\widehat{\theta}_k$.

\begin{rem}
    Our estimation approach is similar to but different from that employed in the fuzzy c-means analysis, whose objective function is given by $F_m(\btheta,\boldsymbol{w})=\sum_{i=1}^NF_{m,i}(\btheta,w_i)$ with $\boldsymbol{w}=(w_i)\in\mathbb{R}^{K\times N}$ and
    \begin{align}
        F_{m,i}(\btheta,w) = \frac{1}{T}\sum_{k=1}^K\sum_{t=1}^Tw_k^m\left(y_{it}-x_{it}'\theta_k\right)^2
    \end{align}
    for some $m>1$ \citep[see, e.g.,][]{bezdekFCMFuzzyCmeans1984,ruspiniFuzzyClusteringHistorical2019,lewisApproximatingGroupedFixed2023}. In the fuzzy c-means analysis, weights (or membership degree functions) and vertices are estimated by minimizing $F_m(\btheta,\boldsymbol{w})$. Our proposal and fuzzy c-means differ in three respects. First, our objective function $\widehat{L}_i(w)$ and the unit-wise fuzzy objective function $F_{m,i}(\btheta,w)$ generally differ if $\btheta=\widehat{\btheta}$ is substituted into $F_{m,i}(\btheta,w)$. For example, for $m=2$, $F_{2,i}(\widehat{\btheta},w)=w'\overline{\Sigma}_iw$ with $\overline{\Sigma}_i\coloneqq T^{-1}\sum_{t=1}^T\mathrm{diag}(\widehat{\varepsilon}_{it,1}^2,\ldots,\widehat{\varepsilon}_{it,K}^2)$ generally differs from $\widehat{L}_i(w)$.\footnote{The two functions agree when, for example, $w\in\{e_1,\ldots,e_K\}$.} Second, minimizing our objective function $\widehat{L}_i(w)$ is equivalent to maximizing the log-likelihood under a Gaussian model with mean $x_{it}'\widehat{\btheta}w$,\footnote{The consistency of our estimators, $\widehat{\btheta}$ and $\widehat{w}_i$, does not require the normality assumption on $\varepsilon_{it}$, as established in Section \ref{sec:theory}.} while minimizing $F_m(\btheta,\boldsymbol{w})$ generally differs from maximizing the likelihood obtained by normalizing $f(y|x;w,\btheta)=\exp(-\sum_{k=1}^Kw_k^m(y- x'\theta_k)^2)$; the normalizing factor depends on $w$ and $\btheta$, so the corresponding negative log-likelihood contains an additional parameter-dependent term \citep[see][for a discussion of this distinction]{wuStatisticalInferenceFuzzy2026}. As discussed by \citet{lewisApproximatingGroupedFixed2023}, the fuzzy c-means minimization problem can rather be formulated as a GMM problem if the weight parameter is concentrated out. Third, we provide in Section \ref{sec:weak_group} sufficient conditions under which pseudo-true vertices $\btheta_N^0$ asymptotically coincide with the latent vertices, and define the weight parameters as minimizers of $\overline{L}_i(w)$ in Section \ref{sec:approximate}. On the other hand, \citet{lewisApproximatingGroupedFixed2023} do not establish for fixed $m>1$ when the vertices obtained by minimizing the population counterpart of $F_m(\btheta,\boldsymbol{w})$ coincide with the latent vertices under the WGS.\footnote{\citet{lewisApproximatingGroupedFixed2023} discuss the relation between the latent and pseudo-true parameters only in the pure group structure model (i.e., $w_i^0=e_k$ for some $k\in[K]$ for all $i$) and the limiting case where $m\to1^+$.}
\end{rem}

\subsection{Updating vertices and weight estimators}

Although $\widehat{\btheta}$ and $\widehat{w}_i$ are both consistent under the conditions given in Section \ref{sec:theory} below, they can perform poorly in finite samples. To overcome this, we propose updating them to improve estimation accuracy. To motivate the update, suppose that $\delta_i=0$ for every $i$. Our updating strategy is motivated by the following mean squared error:
\begin{align}
     \sum_{i=1}^N\sum_{t=1}^TE\left[\left(y_{it}-x_{it}'\btheta w_i\right)^2\right]
     =  \sum_{i=1}^N\sum_{t=1}^TE\left[\left(y_{it}-z_{it}\left(w_i\right)'\mathrm{vec}\left(\btheta\right)\right)^2\right],
    \label{eqn:population_theta_reg}
\end{align}
where $z_{it}\left(w\right) = w\otimes x_{it}$. If $w_i=w_i^0$ were known, then Assumption \ref{asm:linear_projection}(a) implies that $\btheta=\btheta^0$ uniquely minimizes \eqref{eqn:population_theta_reg} if $\sum_{i=1}^N\sum_{t=1}^TE[z_{it}(w_i^0)z_{it}(w_i^0)']$ is of full rank. Hence the first-order condition yields $\mathrm{vec}(\btheta^0) = (\sum_i\sum_tE[z_{it}(w_i^0)z_{it}(w_i^0)'])^{-1}\sum_i\sum_tE[z_{it}(w_i^0)y_{it}]$, and $\btheta^0$ will be estimated by
\begin{align}
    \widehat{\btheta}(\boldsymbol{w}^0) \coloneqq \mathrm{vec}^{-1}\left(\left(\sum_{i=1}^N\sum_{t=1}^Tz_{it}\left(w_i^0\right)z_{it}\left(w_i^0\right)'\right)^{-1}\sum_{i=1}^N\sum_{t=1}^Tz_{it}\left(w_i^0\right)y_{it}\right).
\end{align}
Using this formula and the individual weight estimators, $\widehat{w}_i$, we obtain the updated vertex estimators $\widehat{\btheta}^{(1)}\coloneqq\widehat{\btheta}(\widehat{\boldsymbol{w}})$. The individual weight estimators can be updated by exactly following the same step described in Section \ref{subsec:est_weight} with $\widehat{\btheta}^{(1)}$ used in place of $\widehat{\btheta}$. Let $\widehat{w}_i^{(1)}$ denote the updated weight estimators, and $\widehat{\beta}_i^{(1)} = \widehat{\btheta}^{(1)}\widehat{w}_i^{(1)}$ the resulting estimators for the projected slopes.

\begin{rem}
    One may alternate between these updating formulae for $\widehat{\btheta}$ and $\widehat{\boldsymbol{w}}$ until convergence. However, our limited simulation shows that such an iteration decreases the bias but increases the variance of the estimator; there is a tradeoff between bias and variance.
\end{rem}

\subsection{Weighted-average estimator as a projection}
\label{subsec:add_projection}
Analogously to the population-level argument, the weighted-average estimator can be interpreted as the projection of the individual OLS estimator onto the convex hull of the estimated vertices.

To see this, define
$\widehat M_{iT}\coloneqq T^{-1}\sum_{t=1}^T x_{it}x_{it}'$, and
$\|v\|_{\widehat M_{iT}}^2\coloneqq v'\widehat M_{iT}v$.
When $\widehat M_{iT}$ is positive definite, let $\widetilde\beta_i\coloneqq \widehat M_{iT}^{-1}(T^{-1}\sum_{t=1}^T x_{it}y_{it})$ denote the individual OLS estimator, and
\begin{align}
    \widehat\beta_i^{\mathrm{or}}
    &\coloneqq \argmin_{b\in\mathcal C\left(\btheta^0\right)}
        \left\|\widetilde\beta_i-b\right\|_{\widehat M_{iT}}^2.
    \label{eqn:add_oracle_definition}
\end{align}
Here $\widehat\beta_i^{\mathrm{or}}$ is the oracle projection of
$\widetilde\beta_i$ onto $\mathcal C(\btheta^0)$.
By elementary algebra, the individual criterion for weight estimation satisfies, for every $w\in\Delta^{K-1}$,
\begin{align}
    \widehat L_i\left(w\right)
    = \frac{1}{T}\sum_{t=1}^T
        \left(y_{it}-x_{it}'\widetilde\beta_i\right)^2
      +\left\|\widetilde\beta_i - \widehat{\btheta}w\right\|_{\widehat M_{iT}}^2.
    \label{eqn:add_square_completion}
\end{align}
Consequently, the feasible
weighted-average estimator in Section~\ref{subsec:est_weight} satisfies
\begin{align}
    \widehat\beta_i
    =\argmin_{b\in\mathcal C\left(\widehat{\btheta}\right)}
        \left\|\widetilde\beta_i - b\right\|_{\widehat M_{iT}}^2,
    \label{eqn:add_slope_projection}
\end{align}
where the minimum is attained since $\mathcal C(\widehat{\btheta})$
is nonempty, compact, and convex.
To see that both minimizing slopes in \eqref{eqn:add_oracle_definition}
and \eqref{eqn:add_slope_projection} are unique, suppose that some
distinct $b_1,b_2\in\mathcal C(\btheta)$ minimize
$\|b-\widetilde\beta_i\|_{\widehat M_{iT}}^2$ over
$b\in\mathcal C(\btheta)$, where $\btheta=\btheta^0$ or
$\widehat{\btheta}$. But we have, for $\tau\in(0,1)$,
\begin{align}
    &\left\|\tau b_1+\left(1-\tau\right)b_2-\widetilde\beta_i\right\|_{\widehat M_{iT}}^2\\
    &\quad =\tau^2\left\|b_1-\widetilde\beta_i\right\|_{\widehat M_{iT}}^2
        +\left(1-\tau\right)^2\left\|b_2-\widetilde\beta_i\right\|_{\widehat M_{iT}}^2
        +2\tau\left(1-\tau\right)\left(b_1-\widetilde\beta_i\right)'
            \widehat M_{iT}\left(b_2-\widetilde\beta_i\right)\\
    &\quad =\tau\left\|b_1-\widetilde\beta_i\right\|_{\widehat M_{iT}}^2
        +\left(1-\tau\right)\left\|b_2-\widetilde\beta_i\right\|_{\widehat M_{iT}}^2
        -\tau\left(1-\tau\right)\left\|b_1-b_2\right\|_{\widehat M_{iT}}^2\\
    &\quad <\tau\left\|b_1-\widetilde\beta_i\right\|_{\widehat M_{iT}}^2
        +\left(1-\tau\right)\left\|b_2-\widetilde\beta_i\right\|_{\widehat M_{iT}}^2\\
    &\quad =\min_{b\in\mathcal C\left(\btheta\right)}
             \left\|b-\widetilde\beta_i\right\|_{\widehat M_{iT}}^2,
\end{align}
which contradicts $\tau b_1+(1-\tau)b_2\in\mathcal C(\btheta)$.
When $p<K-1$,
\begin{align}
    \left\{\btheta w:w\in\Delta_0^{K-1}\right\}
    =\mathcal C\left(\btheta\right),
    \label{eqn:add_sparse_hull}
\end{align}
so \eqref{eqn:add_slope_projection} also holds for the sparse-weight
estimator; see \ref{app:proof} for the proof of
\eqref{eqn:add_sparse_hull}.

\section{Theoretical Results}\label{sec:theory}
In this section, we first provide conditions under which we work, and then derive the consistency of the K-means estimator $\widehat{\btheta}$, weight estimators $\widehat{w}_i$, and the one-step updated estimators. We also compare the asymptotic performance of $\widehat{\beta}_i$ and the unit-wise OLS slope estimators.

\subsection{Assumptions}\label{subsec:assumption}

We suppose that the WGS (Definition \ref{def:wgroup}) holds where $\btheta^0=(\theta_1^0,\ldots,\theta_K^0)$ is the limit of the unique minimizer of $\overline Q$ (Assumption \ref{asm:unique_min}) and understood to coincide with the latent vertices. Specifically, let us assume the following condition.

\begin{asm}\label{asm:partition_units}
    $N$ units can be partitioned as $[N]=G(0)\cup G(1)$, where $G(0)\cap G(1)=\varnothing$ and $G(0)=\bigcup_{k=1}^K G_k(0)$ such that $G_k(0)\coloneqq\{i\in[N]:\beta_i^0=\theta_k^0,\ k_i^0=k\}$, where $k_i^0$ is defined in Assumption \ref{asm:unique_min}, while $G(1)\coloneqq\{i\in[N]:\beta_i^0\neq\theta_k^0\text{ for every }k\in[K]\}$.
\end{asm}

In Assumption \ref{asm:partition_units}, units $i\in G_k(0)$ are exact members of group $k$, with $(w_i,\delta_i)=(e_k,0)$. $G(1)$ collects the remaining units, for which $w_i\neq e_k$ for every $k$ or $\delta_i\neq0$. Let $N_k(0)\coloneqq |G_k(0)|=\sum_{i=1}^N1\{i\in G_k(0)\}$ denote the size of the $k$-th group. We also divide $G(1)$ as $G(1)=\bigcup_{k=1}^K G_k(1)$, where $G_k(1)\coloneqq\{i\in G(1):k_i^0=k\}$.

\begin{asm}\label{asm:groupsize}
    $|G(1)|/\min_{k\in [K]}N_k(0)\to0$.
\end{asm}
Assumption \ref{asm:groupsize} requires that the number of units whose slopes deviate from the $K$ vertices be negligible relative to the size of the smallest group. Note that Assumption \ref{asm:groupsize} allows a diverging number of units to have slope parameters $\beta_i^0\neq\theta_k^0$ for all $k$ (unless $\min_{k\in [K]}N_k(0)$ is bounded).

\begin{asm}\label{asm:asym}
        There exists a constant $C>0$ such that:
    
        \noindent(a) $\mathcal{B}$ and $\Theta$ are compact, and there exists some $r>0$ such that $\{\vartheta\in\mathbb R^p:\|\vartheta-\theta_k^0\|\leq r\}\subset\Theta$ for all $k\in[K]$.
        
        \noindent(b) $E\left[\left\|x_{it}\right\|^4\right]\leq C$ for all $i,t$.
        
        \noindent(c) $\left|(NT)^{-1}\sum_{i=1}^N\sum_{t=1}^T\sum_{s=1}^T E\left[x_{it}'x_{is}\varepsilon_{it}\varepsilon_{is}\right]\right|\leq C$.
        
        \noindent(d) Let $\rho_{NT}(\gamma_N,k,\widetilde{k})$ be the minimum eigenvalue of $(N_k(0))^{-1}\sum_{i\in G_k(0)}1\{k_i=\widetilde{k}\}T^{-1}\sum_{t=1}^Tx_{it}x_{it}'$, where $\gamma_N=(k_1,\ldots,k_N)\in[K]^N$. There exists a $\widehat{\rho}_{NT}\stackrel{p}{\to}\rho>0$ such that for all $k\in[K]$ and sufficiently large $T$, $\min_{\gamma_N\in[K]^N}\max_{\widetilde{k}\in[K]}\rho_{NT}(\gamma_N,k,\widetilde{k})\geq \widehat{\rho}_{NT}$.
        
        \noindent(e) $\max_{1\leq i\leq N}\|T^{-1}\sum_{t=1}^T(x_{it}x_{it}'-E[x_{it}x_{it}'])\| \stackrel{p}{\to}0$.

        \noindent(f) There exists a finite constant $c_0>0$ such that $\lambda_{\min}(E[x_{i1}x_{i1}'])>c_0$ for all $i$.

        \noindent(g) For each $k\in[K]$, $\liminf_{N\to\infty}(N_k(0)/N)>0$.
\end{asm}

The second part of Assumption \ref{asm:asym}(a) is the same as condition (e) of Lemma \ref{lem:minimizer_characterize}. Assumption \ref{asm:asym}(b) is a standard moment condition. Assumption \ref{asm:asym}(c) is the same condition as Assumption 1(d) of \citet{bonhommeGroupedPatternsHeterogeneity2015a} and essentially requires that $x_{it}\varepsilon_{it}$ be weakly serially correlated. Assumption \ref{asm:asym}(d) is similar to but stronger than the usual rank condition in OLS estimation. In particular, this condition implies that $(N_k(0)T)^{-1}\sum_{i\in G_k(0)}\sum_{t=1}^Tx_{it}x_{it}'$ is positive definite for sufficiently large $N$ and $T$. Assumption \ref{asm:asym}(e) holds if $\{x_{it}\}_t$ is weakly serially dependent and a suitable moment of $x_{it}$ exists; see, e.g., Lemma S1.2 of \citet[][Supplementary Material]{suIdentifyingLatentStructures2016a}. Assumption \ref{asm:asym}(f) imposes a uniform positive definiteness condition on the second moment matrix of $x_{it}$.

\subsection{Asymptotic results}\label{subsec:asymptotics}

\subsubsection{Theory for the K-means estimator}\label{subsubsec:asym_vertices}

Assumptions \ref{asm:partition_units}--\ref{asm:asym} ensure that the pseudo-true group-specific slopes, $\theta_{N,k}^0$, are the weighted centroids of $\beta_i^0$ taken within groups of units with $k_i^0=k$.
\begin{lem}\label{lem:pseudo_true_consistency}
    Suppose that Assumptions \ref{asm:linear_projection}, \ref{asm:unique_min}, \ref{asm:partition_units}, \ref{asm:groupsize} and \ref{asm:asym}(a), (b), (f), (g) hold. Then, for sufficiently large $N$,
    \begin{align}
        \theta_{N,k}^0
        &=A_k^{-1}\left(\frac{1}{N}\sum_{i\in G_k(0)}E[x_{i1}x_{i1}']\theta_k^0 + \frac{1}{N}\sum_{i\in G_k(1)}E\left[x_{i1}x_{i1}'\right]\beta_i^0\right)\\
        &= \theta_k^0 + O\left(\frac{|G(1)|}{N}\right) \\
        &\to \theta_k^0
    \end{align}
     for all $k\in[K]$ after relabeling, where $A_k\coloneqq N^{-1}\sum_{i: k_i^0=k}E\left[x_{i1}x_{i1}'\right]$.
\end{lem}
Lemma \ref{lem:pseudo_true_consistency} points to finite-sample ``bias" inherent in the population K-means centroids $\theta_{N,k}^0$. In particular, Lemma \ref{lem:pseudo_true_consistency} indicates that if $|G(1)|$ is large, that is, the underlying structure is far from the exact group model, then the approximation of $\theta_k^0$ by $\theta_{N,k}^0$ may be poor in finite samples. The bias of the K-means centroids translates into the finite-sample bias of the K-means estimator, $\widehat{\btheta}$, as evidenced through Monte Carlo simulations given in Section \ref{sec:simu}.

The following theorem establishes the consistency of $\widehat{\btheta}$.
\begin{thm}\label{thm:consistency_vertices}
    Suppose that Assumptions \ref{asm:linear_projection}, \ref{asm:unique_min}, and \ref{asm:partition_units}--\ref{asm:asym} hold. Then we have $d_H(\widehat{\btheta},\btheta^0)\stackrel{p}{\to}0$.
\end{thm}

The proof of Theorem \ref{thm:consistency_vertices} shows that there exists a permutation $\sigma:[K]\to[K]$ such that $\|\widehat{\theta}_{\sigma(k)} -\theta_k^0\|\stackrel{p}{\to}0$ for any $k\in[K]$. By relabeling groups, we may take $\sigma(k)=k$ and assume $\|\widehat{\theta}_k-\theta_k^0\|\stackrel{p}{\to}0$ without loss of generality. We also assume that the coordinates of $w_i^0$ are rearranged upon this relabeling accordingly.

\subsubsection{Theory for weight estimators}\label{subsubsec:asym_weight}

First, we establish the consistency of the weight estimator $\widehat{w}_i$ for the case $p\geq K-1$.

\begin{thm}\label{thm:consitency_weight}
    Suppose that Assumptions \ref{asm:linear_projection}-\ref{asm:asym} hold, and that $p\geq K-1$. Suppose also that $T^{-1}\sum_{t=1}^Tx_{it}\varepsilon_{it}\stackrel{p}{\to}E[x_{i1}\varepsilon_{i1}]$ and that for each $i$, there exists some $\sigma_i^2$ such that $T^{-1}\sum_{t=1}^T\varepsilon_{it}^2\stackrel{p}{\to}\sigma_i^2$. Then, the following holds.
    
    \noindent(i) $\widehat{w}_i\stackrel{p}{\to}w_i^0$ for each $i$. 

    \noindent(ii) $N^{-1}\sum_{i=1}^N\left\|\widehat w_i-w_i^0\right\|^2
        =o_p\left(1\right)$, and $N^{-1}\sum_{i=1}^N\left\|\widehat w_i-w_i^0\right\|
        =o_p\left(1\right)$.
\end{thm}

When $p<K-1$, we can show that the distance from $\widehat w_i$ to the set $\Delta_{0,i}^{K-1}$ of weights satisfying \eqref{eqn:projection_slope} converges to zero in probability.

\begin{thm}\label{thm:consitency_weight_2}
    Suppose the same assumptions as in Theorem \ref{thm:consitency_weight} but with $p < K-1$. Let $\widehat w_i$ be obtained by minimizing the individual weight criterion over $\Delta_0^{K-1}$. Then, the following holds.
    
    \noindent(i) $\mathrm{dist}(\widehat{w}_i,\Delta_{0,i}^{K-1})\stackrel{p}{\to}0$ for each $i$, where $\mathrm{dist}(w,A)\coloneqq \inf_{v\in A}\|w-v\|$.

    \noindent(ii) $N^{-1}\sum_{i=1}^N \mathrm{dist}\left(\widehat w_i,\Delta_{0,i}^{K-1}\right)^2         =o_p\left(1\right)$, and $N^{-1}\sum_{i=1}^N \mathrm{dist}\left(\widehat w_i,\Delta_{0,i}^{K-1}\right) =o_p\left(1\right)$.
\end{thm}

Theorems \ref{thm:consistency_vertices}--\ref{thm:consitency_weight_2} imply $\widehat{\beta}_i=\widehat{\btheta}\widehat{w}_i\stackrel{p}{\to}\beta_i^0$ for $i\in G(0)$ and $i\in G(1)$ with $\delta_i=0$. For the other $i$, $\widehat{\beta}_i\stackrel{p}{\to}\beta_i^0-\delta_i$, so the individual slopes are consistently estimated up to the projection errors.

\subsubsection{Consistency of one-step updated estimators}
\label{subsec:add_update_consistency}

We next establish consistency of the updated estimators.
\begin{thm}\label{thm:add_update_consistency}
    Suppose that the assumptions of Theorem~\ref{thm:consitency_weight} hold.
    Then $(NT)^{-1}\sum_{i=1}^N\sum_{t=1}^Tz_{it}\left(\widehat w_i\right)z_{it}\left(\widehat w_i\right)'$ is positive definite w.p.a.1, $\widehat{\btheta}^{\left(1\right)}\stackrel{p}{\to}\btheta^0$, and
    \begin{align}
        \widehat w_i^{\left(1\right)}\stackrel{p}{\to}w_i^0,
        \qquad
        \widehat\beta_i^{\left(1\right)}\stackrel{p}{\to}\btheta^0w_i^0
        \label{conv:add_updated_slope_consistency}
    \end{align}
    for each $i$.
\end{thm}

\begin{thm}\label{thm:add_sparse_update_consistency}
Suppose that the assumptions of Theorem~\ref{thm:consitency_weight_2}(ii) hold. Suppose additionally that
\begin{align}
    \theta_k^0\notin\operatorname{conv}
        \left\{\theta_\ell^0:\ell\in\left[K\right],\ \ell\neq k\right\}
        \qquad\text{for every }k\in\left[K\right].
    \label{cond:add_sparse_extreme_vertices}
\end{align}
Let both $\widehat w_i$ and $\widehat w_i^{(1)}$ be obtained by minimizing
their respective individual criteria over $\Delta_0^{K-1}$.
Then $(NT)^{-1}\sum_{i=1}^N\sum_{t=1}^Tz_{it}\left(\widehat w_i\right)z_{it}\left(\widehat w_i\right)'$ is positive definite w.p.a.1, $\widehat{\btheta}^{\left(1\right)}\stackrel{p}{\to}\btheta^0$, and
\begin{align}
    &\mathrm{dist}\left(\widehat w_i^{\left(1\right)},
                    \Delta_{0,i}^{K-1}\right)
        \stackrel{p}{\to}0, \qquad \widehat\beta_i^{\left(1\right)}
        \stackrel{p}{\to}\beta_i^0-\delta_i
    \label{conv:add_sparse_updated_slopes}
\end{align}
for each $i$.
\end{thm}

\eqref{cond:add_sparse_extreme_vertices} is necessary for $\Delta_{0,i}^{K-1}=\{e_k\}$ for $i\in G_k(0)$. To see this, suppose that $\theta_k^0$ equals some convex combination of $\{\theta_{\ell}^0\}_{\ell\neq k}$ with weights $(w_\ell^*)_{\ell\neq k}$. Then, applying the argument for \eqref{eqn:add_sparse_hull} to the \(K-1\) vertices shows that, for $i\in G_k(0)$, $\Delta_{0,i}^{K-1}$ includes not only $e_k$ but also a sparse weight whose $k$-th element is zero. A drawback of assuming \eqref{cond:add_sparse_extreme_vertices} is that it excludes the case with $p=1$.

\subsubsection{Improvement via convex-combination estimation}
\label{subsec:add_convex_improvement}
Finally, we derive conditions under which the weighted-average estimator improves upon the individual OLS estimator obtained from time-series regression.

\begin{prop}\label{prop:add_oracle_error}
    Suppose that $\widehat M_{iT}$ is positive definite. Then, for
    any $i$ with $\delta_i=0$,
    \begin{align}
        \left\|\widehat\beta_i^{\mathrm{or}}-\beta_i^0\right\|_{\widehat M_{iT}}^2
        +\left\|\widetilde\beta_i-\widehat\beta_i^{\mathrm{or}}\right\|_{\widehat M_{iT}}^2
        \leq
        \left\|\widetilde\beta_i-\beta_i^0\right\|_{\widehat M_{iT}}^2.
        \label{ineq:add_oracle_error}
    \end{align}
    In particular,
    \begin{align}
        \left\|\widehat\beta_i^{\mathrm{or}}-\beta_i^0\right\|_{\widehat M_{iT}}^2
        <\left\|\widetilde\beta_i-\beta_i^0\right\|_{\widehat M_{iT}}^2
        \quad\text{if }\widetilde\beta_i\notin\mathcal C\left(\btheta^0\right).
        \label{ineq:add_oracle_strict}
    \end{align}
\end{prop}
Proposition~\ref{prop:add_oracle_error} states that the oracle projection
$\widehat\beta_i^{\mathrm{or}}$ is no worse than $\widetilde\beta_i$
in terms of the $\|\cdot\|_{\widehat M_{iT}}^2$ loss for
units with $\delta_i=0$, and strictly improves upon it when
$\widetilde\beta_i$ cannot be written as a convex combination of the
columns of $\btheta^0$.
The following proposition shows that the feasible estimator inherits this
error comparison to first order when the vertices are estimated
sufficiently accurately.

\begin{prop}\label{prop:add_oracle_equivalence}
    Suppose that Assumptions~\ref{asm:linear_projection}(b) and
    \ref{asm:asym}(b), (e), (f) hold.
    For any $i$ with $\delta_i=0$, suppose additionally that
    \begin{align}
        T^{-1/2}\sum_{t=1}^T x_{it}\varepsilon_{it}=O_p\left(1\right),
        \qquad
        \sqrt T\,\left\|\widehat{\btheta}-\btheta^0\right\|
        \stackrel{p}{\to}0.
        \label{cond:add_oracle_equivalence}
    \end{align}
    Then $\sqrt T(\widehat\beta_i-\widehat\beta_i^{\mathrm{or}})\stackrel{p}{\to}0$, and
    \begin{align}
        \left\|\widehat\beta_i-\beta_i^0\right\|_{\widehat M_{iT}}^2
        &\leq
        \left\|\widetilde\beta_i-\beta_i^0\right\|_{\widehat M_{iT}}^2
        -\left\|\widetilde\beta_i-\widehat\beta_i^{\mathrm{or}}\right\|_{\widehat M_{iT}}^2
        +o_p\left(T^{-1}\right).
        \label{ineq:add_first_order_improvement}
    \end{align}
\end{prop}

The conditions in \eqref{cond:add_oracle_equivalence} follow from a
restriction on score covariances and the number of deviating units. The following result supplies one such restriction.

\begin{prop}\label{prop:add_vertex_rate}
Suppose that Assumptions~\ref{asm:linear_projection},
\ref{asm:unique_min}(c), \ref{asm:partition_units},
\ref{asm:groupsize}, and \ref{asm:asym}(a), (b), (e)--(g)
hold, and that, for some constant $C<\infty$,
\begin{align}
    \max_{i\in[N]}\frac1T\sum_{j=1}^N\sum_{t=1}^T\sum_{s=1}^T
    \left\|E\left[x_{it}x_{js}'\varepsilon_{it}\varepsilon_{js}\right]\right\|
    \leq C.
    \label{cond:add_score_covariance}
\end{align}
Then, after group relabeling,
\begin{align}
    \left\|\widehat{\btheta}-\btheta^0\right\|
    =O_p\left(\frac1{\sqrt{NT}}+\frac1T
                    +\frac{|G(1)|}{N}\right).
    \label{order:add_vertex_rate}
\end{align}
Consequently, if $\sqrt{T}|G(1)|/N\to0$, both conditions in \eqref{cond:add_oracle_equivalence} hold for each $i$.
\end{prop}

Condition~\eqref{cond:add_score_covariance} bounds the sum of absolute
covariances of scores and allows weak serial and cross-sectional dependence.
The term $|G(1)|/N$ in \eqref{order:add_vertex_rate} reflects the
effect of deviating units on the estimated vertices, as in Lemma \ref{lem:pseudo_true_consistency}.

\section{Selecting the Number of Groups and the Estimator}\label{sec:selection}

The preceding analysis takes the number of baseline slopes, $K$, as given. In this section, we first propose an information criterion to estimate $K$. As shown in Theorem \ref{thm:group_ic} below, the condition for consistency of the information criterion depends on $T$ and the unknown $|G(1)|$. This makes it difficult to construct an information criterion that is uniformly consistent in $|G(1)|$. Therefore, the information criterion proposed here is deliberately designed to consistently estimate $K$ when $|G(1)|$ is sufficiently small but possibly overestimate $K$ when $|G(1)|$ is larger. The latter property is motivated by the fact that additional groups may improve the approximation of individual slopes when departures from exact grouping are sufficiently prevalent.

In applications, it is also important to choose an appropriate estimator for individual slopes. On the one hand, weighted-average estimation can reduce estimation variability by leveraging cross-sectional information through estimated baseline slopes, but approximation by their convex hull can introduce errors for individual units. On the other hand, individual OLS accommodates unrestricted slopes but uses only the observations for each unit. After selecting the number of groups, we therefore compare the prediction errors of these two procedures by cross-validation to decide which estimator to use.

\subsection{Selecting the number of baseline groups}\label{subsec:select_groups}

Let $K_{\max}\geq K$ be a fixed upper bound on the candidate group number.
For each $J\in[K_{\max}]$, let
\begin{align}
    \widehat Q_J
    &\coloneqq\min_{\btheta\in\Theta^J,\,\gamma_N\in[J]^N}
       \frac1{NT}\sum_{i=1}^N\sum_{t=1}^T
       (y_{it}-x_{it}'\theta_{k_i})^2,\\
    \widehat K&=\argmin_{J\in[K_{\max}]}
       \{\widehat Q_J+pJ\lambda_{NT}\},
    \label{eqn:group_ic}
\end{align}
where the penalty $\lambda_{NT}\geq0$ may be data-dependent. Write $q_N\coloneqq\min_{\btheta\in\Theta^K,\,\gamma_N\in[K]^N} \overline Q(\btheta,\gamma_N)$ for the population approximation error with $K$ groups. Using the true baseline slopes and Assumptions~\ref{asm:asym}(a)--(b), we get
\begin{align}
    0\leq q_N
    &\leq\frac1N\sum_{i\in G(1)}\min_{k\in[K]}
      (\beta_i^0-\theta_k^0)'E[x_{i1}x_{i1}'](\beta_i^0-\theta_k^0)
      \leq C\frac{|G(1)|}{N}.
    \label{ineq:ic_approximation}
\end{align}

\begin{thm}\label{thm:group_ic}
Suppose that Assumptions~\ref{asm:linear_projection},
\ref{asm:unique_min}(c), \ref{asm:partition_units},
\ref{asm:groupsize}, and \ref{asm:asym}(a)--(c), (e)--(g)
hold.
\begin{enumerate}[label=(\roman*)]
    \item If $\lambda_{NT}\stackrel{p}{\to}0$, then
    $P(\widehat K<K)\to0$.
    \item If $(T^{-1}+q_N)/\lambda_{NT}\stackrel{p}{\to}0$, then
    $P(\widehat K>K)\to0$.
\end{enumerate}
Consequently, $P(\widehat K=K)\to1$ when both conditions hold.
\end{thm}

The consistency condition in Theorem \ref{thm:group_ic} implies that $\lambda_{NT} \gg \max\{T^{-1}, q_N\}$. Based on the bound in \eqref{ineq:ic_approximation}, a rate for
$\lambda_{NT}$ that dominates $|G(1)|/N$ uniformly over all sequences permitted by Assumption~\ref{asm:groupsize} cannot vanish, because this assumption allows $|G(1)|/N$ to vanish arbitrarily slowly; such a penalty fails to satisfy the condition in part (i). Put differently, the information criterion may asymptotically overestimate if $\lambda_{NT}\stackrel{p}{\to}0$ but $|G(1)|/N\gg\lambda_{NT}$; intuitively speaking, additional groups may reduce the fitted loss by more than the additional penalty when $|G(1)|$ is sufficiently large. In contrast, Proposition~\ref{prop:add_vertex_rate} indicates that, if $|G(1)|$ is sufficiently small (that $\sqrt{T}|G(1)|/N\to0$), the correct number of groups helps improve estimation accuracy. By \eqref{ineq:ic_approximation}, $\sqrt{T}|G(1)|/N\to0$ implies $q_N=o(T^{-1/2})$, under which $\lambda_{NT}\asymp T^{-1/2}$ is sufficient for consistency. We therefore use the penalty
\begin{align}
    \lambda_{NT}=\frac{c\widetilde\sigma^2}{\sqrt T},
    \label{eqn:ic_sqrt_penalty}
\end{align}
where $\widetilde\sigma^2=\widehat Q_{K_{\max}}$, and $c>0$ is fixed.

\begin{cor}\label{cor:group_ic_sqrt}
Under the assumptions of Theorem~\ref{thm:group_ic}, suppose additionally that 
$N^{-1}\sum_{i=1}^N E[\varepsilon_{i1}^2]=O(1)$. Then the penalty
$\lambda_{NT}=c\widetilde\sigma^2/\sqrt T$ gives $P(\widehat K<K)\to0$.
If additionally $(\widetilde\sigma^2)^{-1}=O_p(1)$ and
$q_N=o(T^{-1/2})$, then $P(\widehat K=K)\to1$.
\end{cor}

\subsection{Comparison with individual OLS}\label{subsec:select_estimator}

We next discuss how to compare weighted-average and OLS estimators by cross-validation. We omit neighboring periods of the validation set from the training sample to accommodate temporal dependence. Fix a nonnegative integer $h$ and, for each $t\in[T]$, define the training periods by
\begin{align}
    \mathcal I_t\coloneqq\{s\in[T]:|s-t|>h\}.
    \label{def:selection_training_periods}
\end{align}
For temporally independent observations, $h=0$ gives leave-one-period-out cross-validation, with $T-1$ periods used for each fit. The comparison can use either $\widehat\beta_i$ or its one-step updated version $\widehat\beta_i^{(1)}$.

\begin{algo}[Comparison with individual OLS]\label{algo:estimator_selection}
\begin{enumerate}
    \item For each $t\in[T]$, select the number of groups using the criterion in Section~\ref{subsec:select_groups} on $\{(y_{is},x_{is}):i\in[N],\ s\in\mathcal I_t\}$.
    
    \item Using the selected number of groups, estimate the vertices and individual weights on the same training sample, applying the one-step update if necessary. Denote the resulting weighted-average slope by $\widehat\beta_i^{(-t)}$, and compute the individual OLS slope $\widetilde\beta_i^{(-t)}$ from the same periods.
    
    \item Calculate the average difference in prediction errors,
    \begin{align}
        \mathrm{CV}_h
        \coloneqq\frac{1}{NT}\sum_{i=1}^N\sum_{t=1}^T
        \left\{
            \left(y_{it}-x_{it}'\widehat\beta_i^{(-t)}\right)^2
            -\left(y_{it}-x_{it}'\widetilde\beta_i^{(-t)}\right)^2
        \right\}.
        \label{def:estimator_cv}
    \end{align}
    Select weighted-average estimation if $\mathrm{CV}_h<0$ and individual OLS otherwise. 
\end{enumerate}
\end{algo}

After Algorithm \ref{algo:estimator_selection} is conducted, estimate the slopes using the selected method and all $T$ periods, selecting the number of groups again by the full-sample criterion when weighted-average estimation is selected.

\section{Simulation}\label{sec:simu}

In this section, we evaluate the finite-sample performance of the proposed estimators, $\widehat{\beta}_i=\widehat{\btheta}\widehat{w}_i$ and $\widehat{\beta}_i^{(1)} = \widehat{\btheta}^{(1)}\widehat{w}_i^{(1)}$, along with two alternative approaches: the individual time-series regression estimate, $\widetilde{\beta}_i=(\sum_{t=1}^Tx_{it}x_{it}')^{-1}\sum_{t=1}^Tx_{it}y_{it}$, and the K-means estimate, $\widehat{\theta}_{\widehat{k}_i}$. The individual estimate, calculated using only $T$ observations for each unit, is asymptotically unbiased but inefficient. On the other hand, the K-means estimator exploits cross-sectional information and hence is efficient but is prone to misspecification when a nonnegligible number of units deviate from the baselines.

We simulate panels of $N\in\{30K,60K\}$ and $T\in\{20,40\}$ using the following data generating process (DGP):
\begin{align}
    y_{it} = x_{it,1}\beta_{i,1} + x_{it,2}\beta_{i,2} + \varepsilon_{it}, \ i\in[N], \ t\in[T]
\end{align}
where $x_{it,j} \sim N(0,1)$, $j=1,2$, and $\varepsilon_{it}\sim N(0,1)$. For the slope parameters, we randomly determine the values of $\beta_i=(\beta_{i,1},\beta_{i,2})'$ in the following way:
\begin{itemize}
    \item[1.] Fix $K$ vertices, $\theta_k\in\mathbb{R}^2$.
    \item[2.] For $i\in\{(k-1)N/K+1,\ldots,kN/K\}$ ($k\in[K]$), let $\beta_i = \theta_k$.
    \item[3.] Randomly select $M$ units, $(i_1,\ldots,i_M)$ from $[N]$. For each $i_m$, randomly draw a weight $w_m\in\Delta^{K-1}$, and set $\beta_{i_m}=\btheta w_m$.
\end{itemize}
We draw weights uniformly from the simplex using a Dirichlet distribution with all parameters equal to one. For sparse weights, we first select the zero coordinates at random and draw the remaining weights in the same way. In this way, $M$ units are allowed to deviate from $K$ groups, while the remaining $N-M$ units are exact members of one of the $K$ groups. We set $M=M_\alpha=\lfloor c_{\alpha}N^{\alpha}\rfloor$, where $\alpha\in\{0.1,0.2,\ldots,0.8\}$, and
\begin{align}
    c_{\alpha} = \begin{cases}
        0.6 & \text{for} \ \alpha=0.8 \\
        0.8 & \text{for} \ \alpha=0.7 \\
        1 & \text{otherwise}
    \end{cases}\ ;
\end{align}
$\alpha$ controls the diverging rate of $M$ as $N\to\infty$. A larger $\alpha$ implies that the underlying structure deviates further from the exact group structure. Note that under the above DGP, all $\beta_i$ lie in the convex hull of $(\theta_k)_k$, that is, there is no projection error for all $i$ ($\delta_i=0$).

We consider two cases with $K\in\{3,4\}$. For the case with $K=3$, we set $\theta_1=(2,3)$, $\theta_2=(0,-2)$, and $\theta_3=(3,0)$. For the case where $K=4$, we set $\theta_1=(2,3)$, $\theta_2=(0,-2)$, $\theta_3=(3,0)$, and $\theta_4=(1,-3)$. As the performance measure, we calculate the bias of the estimate for $\beta_{i,1}$, $\sum_{i=1}^N(\bar{\beta}_{i,1} - \beta_{i,1})/N$, and the root mean squared error (RMSE), $(\sum_{i=1}^N\|\bar{\beta}_i - \beta_i\|^2/N)^{1/2}$, where $\bar{\beta}_i$ denotes any of the four slope estimators considered here. We report mean bias and mean RMSE taken across 200 simulations.

\begin{figure}
    \centering
    \begin{subfigure}{0.7\columnwidth}
        \includegraphics[width=\columnwidth]{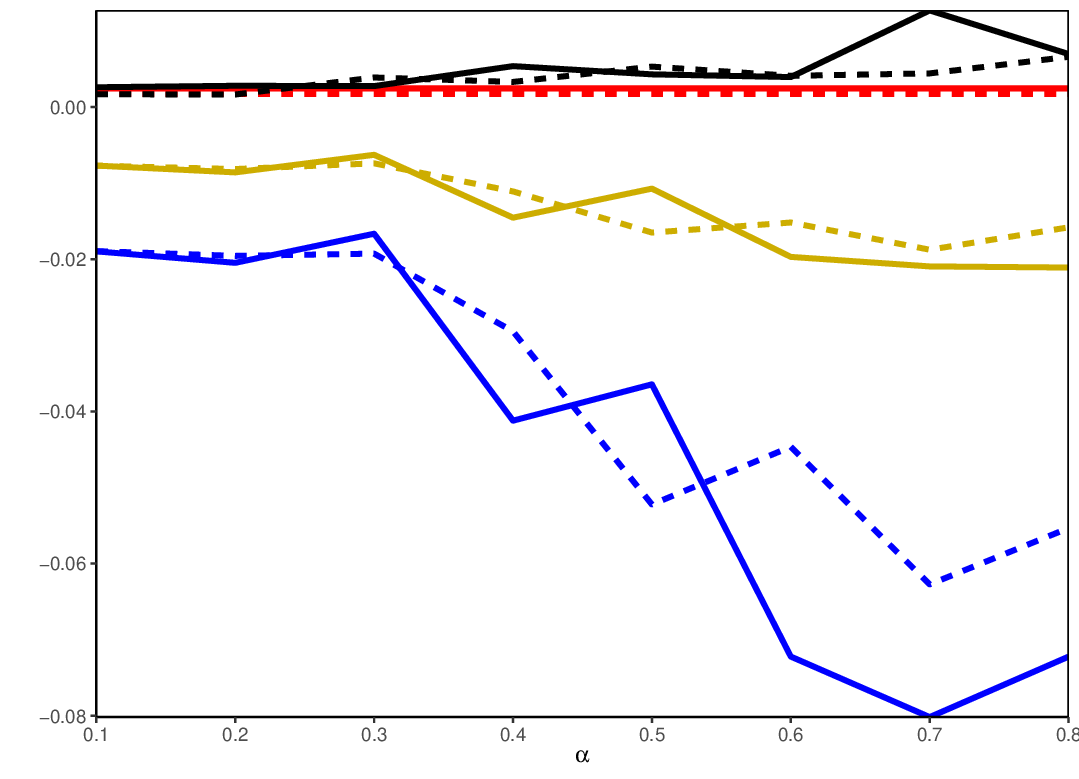}
    \caption{$T=20$}
	\label{fig:bias_dgp1_20}
    \end{subfigure}
    \begin{subfigure}{0.7\columnwidth}
        \includegraphics[width=\columnwidth]{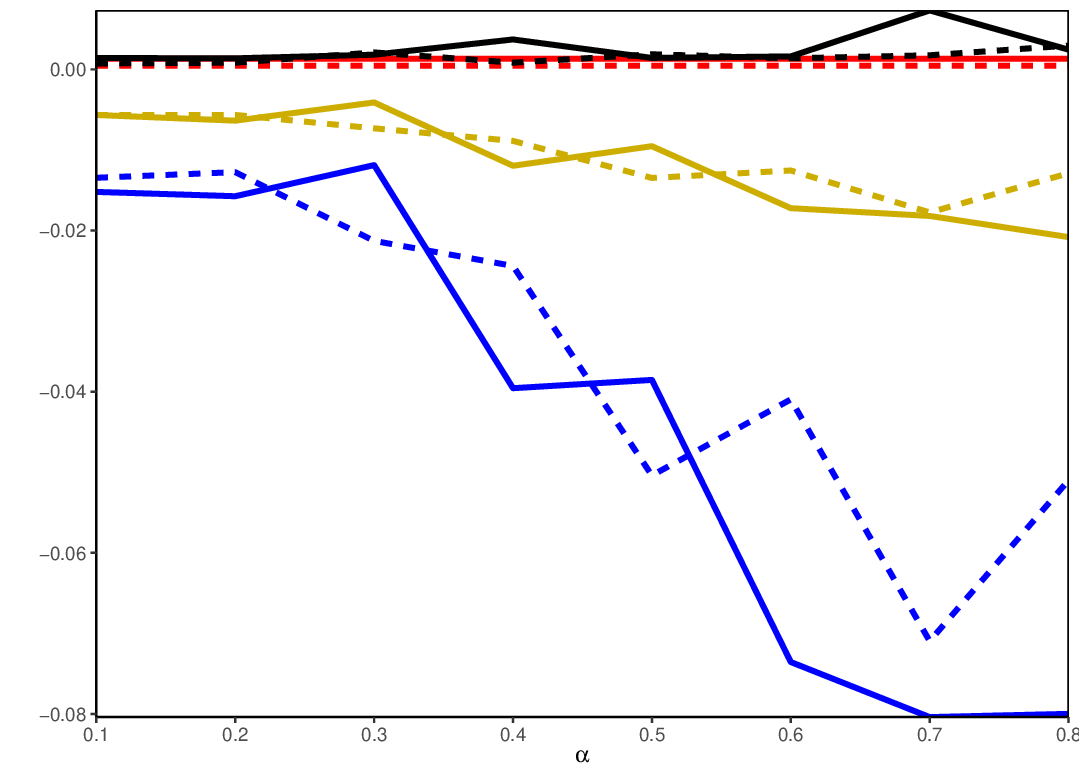}
    \caption{$T=40$}
	\label{fig:bias_dgp1_40}
    \end{subfigure}
    \caption{Mean bias, $K=3$}
    \caption*{\color{red}\full\color{black}: Individual, \quad \color{black}\full\color{black}: K-means, \quad \color{blue}\full\color{black}: Weighted ave., \quad \color{gold(metallic)}\full\color{black}: Weighted ave. (updated), \\ \centering \color{black}\full\color{black}: $N=90$, \color{black}\dashed\color{black}: $N=180$}
    \label{fig:bias_dgp1}
\end{figure}

We first give the results for $K=3$. Figure \ref{fig:bias_dgp1} shows mean bias. The individual time-series estimate, $\widetilde{\beta}_i$, is unbiased regardless of $\alpha$, as expected. The K-means estimator is biased upward for moderate to large $\alpha$, and achieves the same level of unbiasedness as the individual estimate only for small $\alpha$. This is partly because the K-means estimator, $\widehat{\btheta}$, estimates $\btheta_N^0$, which is inherently biased in finite samples as shown in Lemma \ref{lem:pseudo_true_consistency}. The weighted-average estimator, $\widehat{\beta}$, suffers from severe bias for all $\alpha$. This bias is more severe for a larger $\alpha$. Although the bias is somewhat mitigated when $N$ increases, $\widehat{\beta}_i$ is still biased. This bias substantially decreases (by 60--70\%) after the one-step update, and the bias of $\widehat{\beta}_i^{(1)}$ is stable across $\alpha$.

\begin{figure}
    \centering
    \begin{subfigure}{0.7\columnwidth}
        \includegraphics[width=\columnwidth]{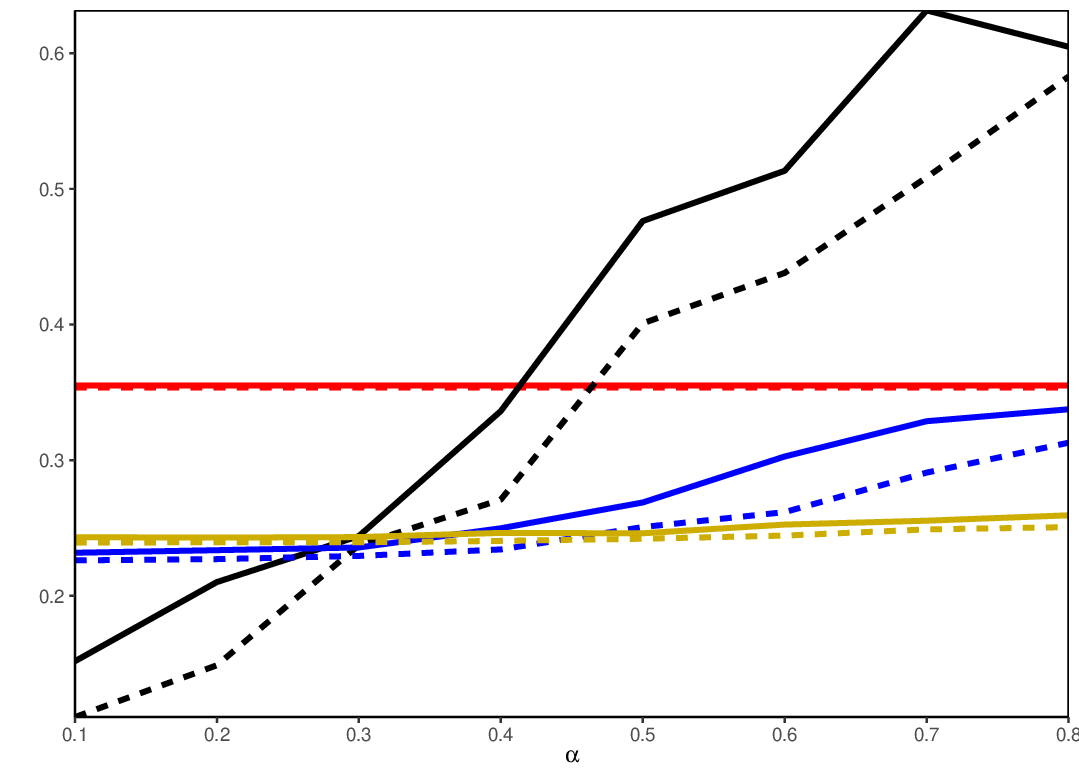}
    \caption{$T=20$}
	\label{fig:rmse_dgp1_20}
    \end{subfigure}
    \begin{subfigure}{0.7\columnwidth}
        \includegraphics[width=\columnwidth]{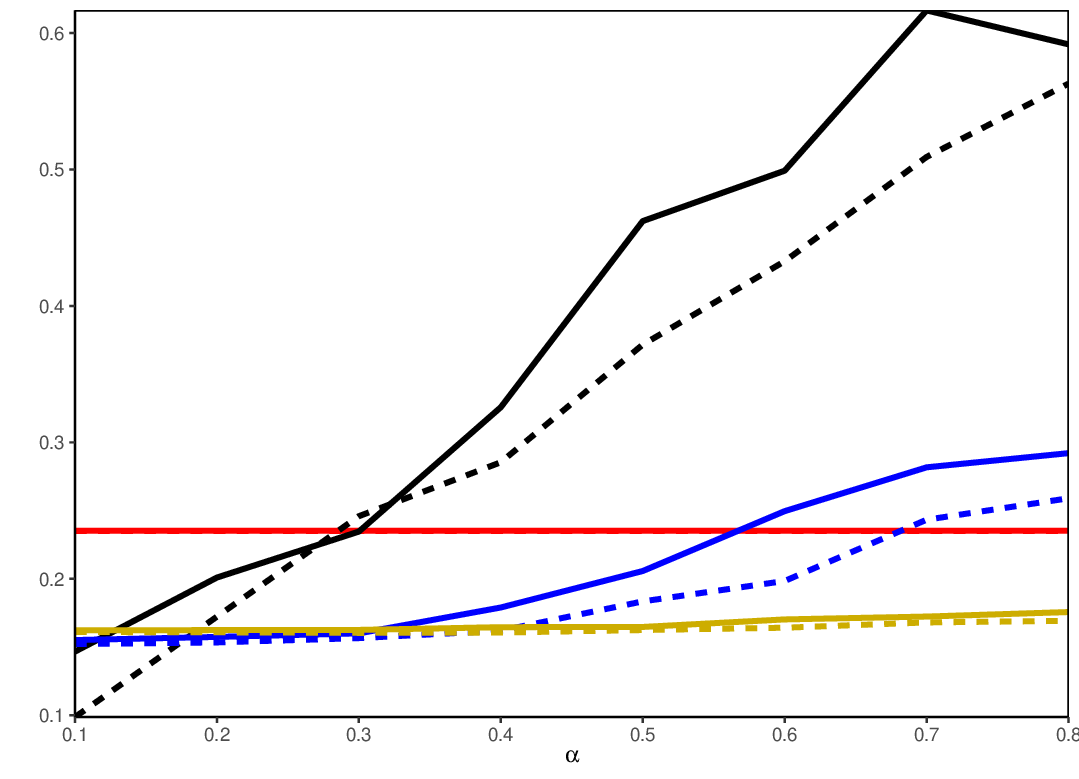}
    \caption{$T=40$}
	\label{fig:rmse_dgp1_40}
    \end{subfigure}
    \caption{Mean RMSE, $K=3$}
    \caption*{\color{red}\full\color{black}: Individual, \quad \color{black}\full\color{black}: K-means, \quad \color{blue}\full\color{black}: Weighted ave., \quad \color{gold(metallic)}\full\color{black}: Weighted ave. (updated), \\ \centering \color{black}\full\color{black}: $N=90$, \color{black}\dashed\color{black}: $N=180$}
    \label{fig:rmse_dgp1}
\end{figure}

Mean RMSE is given in Figure \ref{fig:rmse_dgp1}. First, let us look at the result for $T=20$; see Figure \ref{fig:rmse_dgp1_20}. The individual estimate, $\widetilde{\beta}_i$, has a constant RMSE across $\alpha$ and $N$. The K-means estimator performs well for a small $\alpha$, but its performance rapidly worsens as $\alpha$ increases. The weighted-average estimator, $\widehat{\beta}$, has a smaller RMSE than that of the individual estimate. The updated weighted-average estimator, $\widehat{\beta}^{(1)}$, performs reasonably well for all $\alpha$, with a stable RMSE across $\alpha$. In particular, it has the smallest RMSE when $\alpha\geq0.6$. Next consider the result for $T=40$ (Figure \ref{fig:rmse_dgp1_40}). In general, the same pattern is observed as in Figure \ref{fig:rmse_dgp1_20}, but two points should be noted. First, the RMSE of the K-means estimator does not improve much as $T$ increases from 20 to 40, whereas the individual estimator becomes more efficient as $T$ increases. Second, the proposed estimator (without update) can have a larger RMSE than the individual estimator for a large $\alpha$. Still, the updated estimator performs well for all $\alpha$, generally having the second smallest RMSE for a small $\alpha$ and the smallest RMSE for a moderate to large $\alpha$ among the four estimates. In both cases of $T=20$ and $T=40$, the RMSE of the updated estimator is about 30\% smaller than that of the individual estimator for all $\alpha$.

\begin{figure}
    \centering
    \begin{subfigure}{0.7\columnwidth}
        \includegraphics[width=\columnwidth]{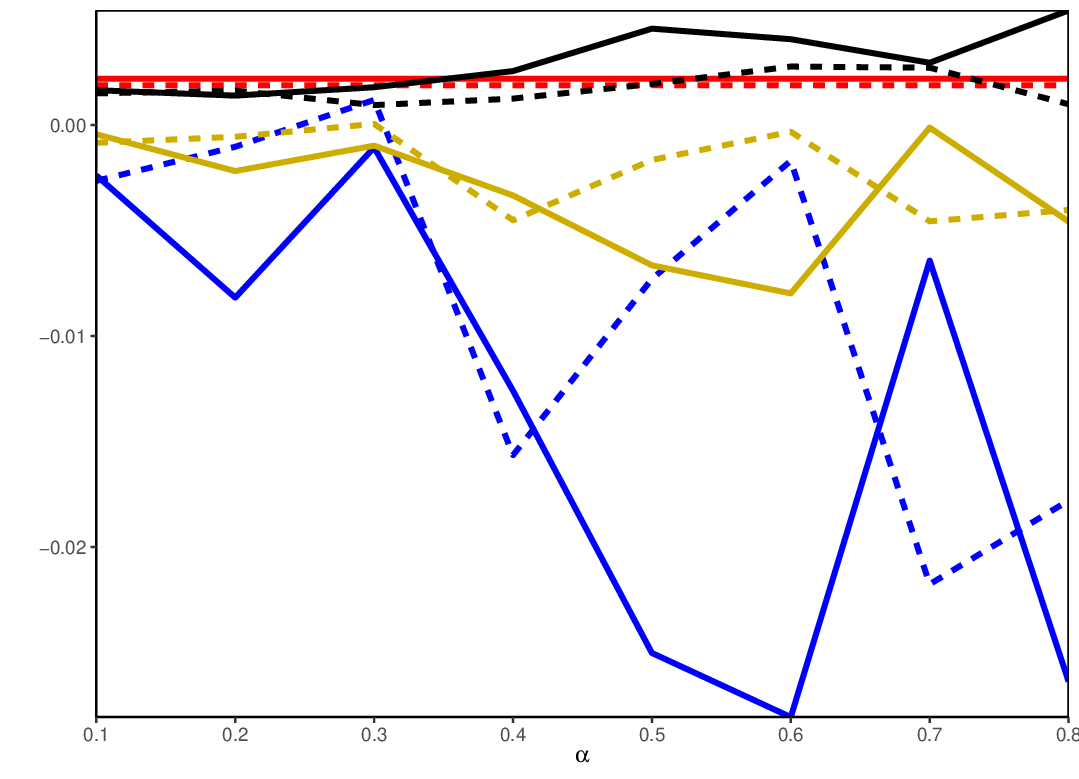}
    \caption{$T=20$}
	\label{fig:bias_dgp2_20}
    \end{subfigure}
    \begin{subfigure}{0.7\columnwidth}
        \includegraphics[width=\columnwidth]{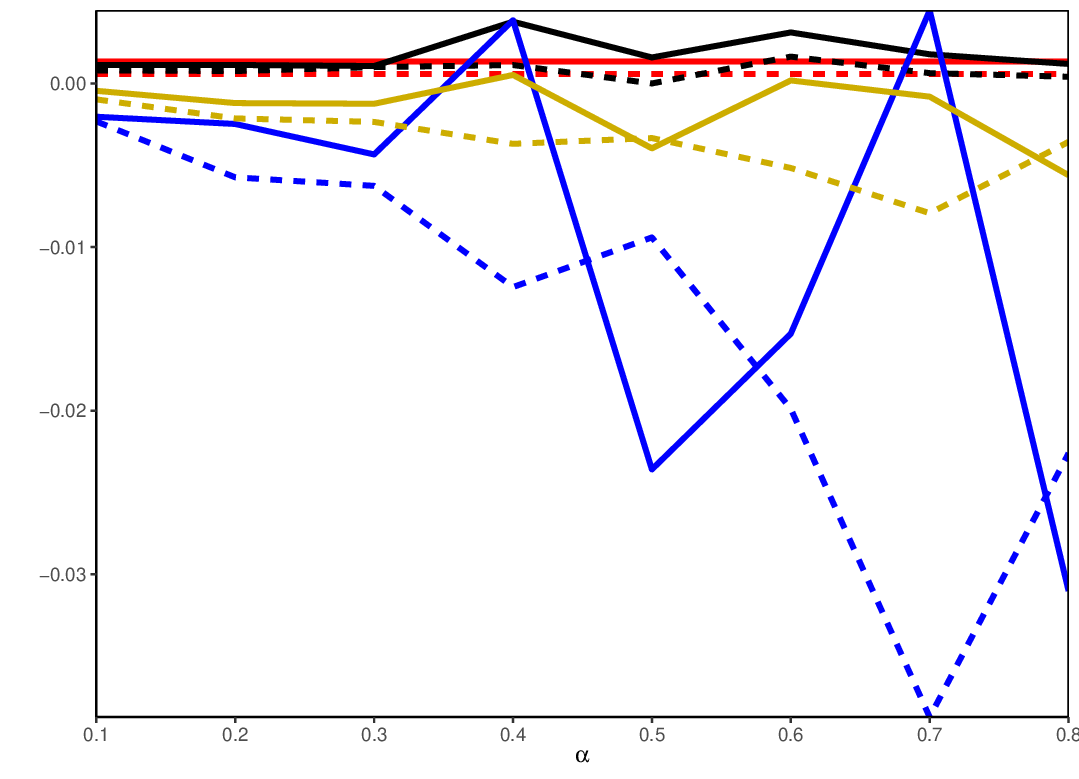}
    \caption{$T=40$}
	\label{fig:bias_dgp2_40}
    \end{subfigure}
    \caption{Mean bias, $K=4$}
    \caption*{\color{red}\full\color{black}: Individual, \quad \color{black}\full\color{black}: K-means, \quad \color{blue}\full\color{black}: Weighted ave., \quad \color{gold(metallic)}\full\color{black}: Weighted ave. (updated), \\ \centering \color{black}\full\color{black}: $N=120$, \color{black}\dashed\color{black}: $N=240$}
    \label{fig:bias_dgp2}
\end{figure}

\begin{figure}
    \centering
    \begin{subfigure}{0.7\columnwidth}
        \includegraphics[width=\columnwidth]{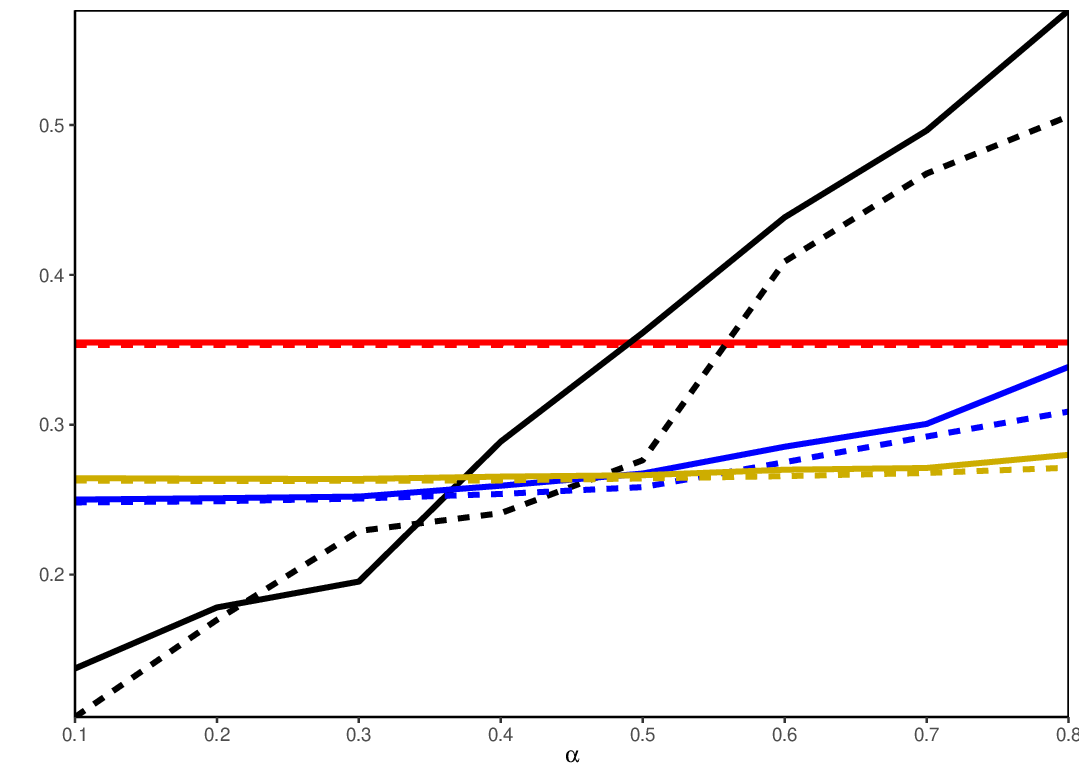}
    \caption{$T=20$}
	\label{fig:rmse_dgp2_20}
    \end{subfigure}
    \begin{subfigure}{0.7\columnwidth}
        \includegraphics[width=\columnwidth]{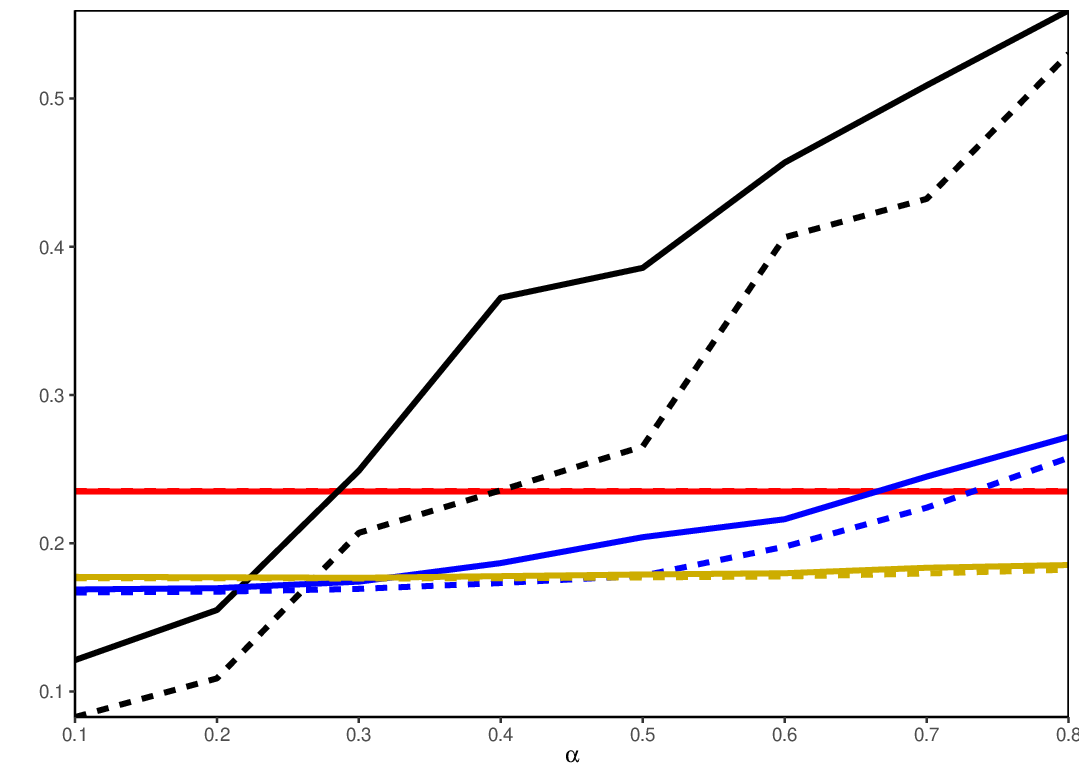}
    \caption{$T=40$}
	\label{fig:rmse_dgp2_40}
    \end{subfigure}
    \caption{Mean RMSE, $K=4$}
    \caption*{\color{red}\full\color{black}: Individual, \quad \color{black}\full\color{black}: K-means, \quad \color{blue}\full\color{black}: Weighted ave., \quad \color{gold(metallic)}\full\color{black}: Weighted ave. (updated), \\ \centering \color{black}\full\color{black}: $N=120$, \color{black}\dashed\color{black}: $N=240$}
    \label{fig:rmse_dgp2}
\end{figure}

Next, we provide the results for the case $K=4$. See Figures \ref{fig:bias_dgp2} and \ref{fig:rmse_dgp2} for mean bias and mean RMSE, respectively. The performance of the four estimators is comparable to that in the case of $K=3$: The individual estimator is stably unbiased regardless of the latent structure but tends to be inefficient, the K-means estimator is biased and volatile for moderate to large $\alpha$, and the proposed estimator suffers from large bias but enjoys a small RMSE. In particular, updating stabilizes the bias and RMSE of the weighted-average estimator across $\alpha$.

\section{Empirical Application}\label{sec:empirical}

In this section, we apply the proposed estimator to a cross-country panel to investigate heterogeneous effects of geopolitical risks (GPR) on economic growth. \citet{caldaraMeasuringGeopoliticalRisk2022} introduce global and country-specific GPR indices and document substantial heterogeneity in the effect of GPR on GDP growth. In their cross-country quantile regressions, the estimated country-specific GPR slope is negative at the median, it is more negative at the 0.1 quantile, and the point estimate at the 0.9 quantile is positive. These estimates describe how the relationship between GPR and growth differs across the conditional growth distribution.

Motivated by this result, we postulate three common regimes across countries. Each regime is characterized by slopes on country-specific and global GPR, and each country is assumed to be exposed to one of the regimes in each period. Taking conditional expectation, each country's slopes are expressed as weighted averages of the regime-specific slopes with weights given by the mixing proportions. A country's exposure may be concentrated on one regime or spread across several regimes. Estimating the country-specific weights allows us to distinguish these cases and, together with the regime-specific slopes, assess how much each regime contributes to the country's mean response. This also allows us to examine whether a small mean coefficient reflects small contributions or cancellation between positive and negative contributions.

\subsection{Model and estimation}\label{subsec:empirical_model}

We use a panel of $N=17$ countries over 1963--2015. Following Example~\ref{exm:ags}, consider the latent-regime linear model
\begin{align*}
    \Delta \mathrm{GDP}_{i,t+1}
    =\mu_i+\theta_{1,S_{it}}\mathrm{C\_GPR}_{it}
    +\theta_{2,S_{it}}\mathrm{G\_GPR}_{t}+x_{it}'\zeta+v_{it},
\end{align*}
where $\Delta\mathrm{GDP}_{i,t+1}$ is GDP growth in country $i$ in year $t+1$, $\mathrm{C\_GPR}_{it}$ is the country-specific GPR index, and $\mathrm{G\_GPR}_{t}$ is the global GPR index, common across countries. The controls $x_{it}$ include investment, inflation, the fertility rate, and years of schooling, with common coefficients $\zeta$, while $\mu_i$ is a country fixed effect. The latent variable $S_{it}\in\{1,2,3\}$ determines the pair of GPR slopes in country $i$ in year $t$.

We assume time-invariant country-specific mixing probabilities,
\begin{align*}
    P\left(S_{it}=k\mid\{\mathrm{C\_GPR}_{it},\mathrm{G\_GPR}_{t},x_{it}\}_t,\mu_i\right)
    =w_{i,k},\qquad k=1,2,3.
\end{align*}
Under strict exogeneity, averaging over the latent regime conditionally on $(\{\mathrm{C\_GPR}_{it},\mathrm{G\_GPR}_{t},x_{it}\}_t,\mu_i)$ gives the regression model
\begin{align}
    \Delta \mathrm{GDP}_{i,t+1}
    =\mu_i+\beta_{i,1}\mathrm{C\_GPR}_{it}
    +\beta_{i,2}\mathrm{G\_GPR}_{t}+x_{it}'\zeta+\varepsilon_{it},
    \label{eqn:model_empirics}
\end{align}
where $\beta_{i,1}=\sum_{k=1}^3w_{i,k}\theta_{1,k}$ and $\beta_{i,2}=\sum_{k=1}^3w_{i,k}\theta_{2,k}$, and $\varepsilon_{it}$ has conditional mean zero. We refer to $(\theta_{1,k},\theta_{2,k})$ as the regime-specific slopes and to $(\beta_{i,1},\beta_{i,2})$ as the country-specific mean slopes. As explained in Section~\ref{subsec:interpret_weights}, the weights have the interpretation of regime exposure probabilities in this model.

We apply the estimation procedure in Section~\ref{sec:est} with $K=3$ and one update of the regime-specific slopes and individual weights.\footnote{The K-means regression includes both GPR indices with group-specific slopes and the controls with common slopes. For individual weight estimation, we use GDP growth net of the fitted control component, $\Delta\mathrm{GDP}_{i,t+1}-x_{it}'\widehat\zeta$, together with the two GPR indices in the objective function of Section~\ref{subsec:est_weight}. Within-transformed variables are used at every stage.} All slope and weight estimates reported below are obtained after this update. Because there is no projection error ($\delta_i=0$) for all units, the estimators for the projected slopes are interpreted as estimating $(\beta_{i,1},\beta_{i,2})$ itself.

\subsection{Common regimes and country-specific weights}\label{subsec:empirical_weights}

\begin{figure}
    \centering
    \includegraphics[width=\linewidth]{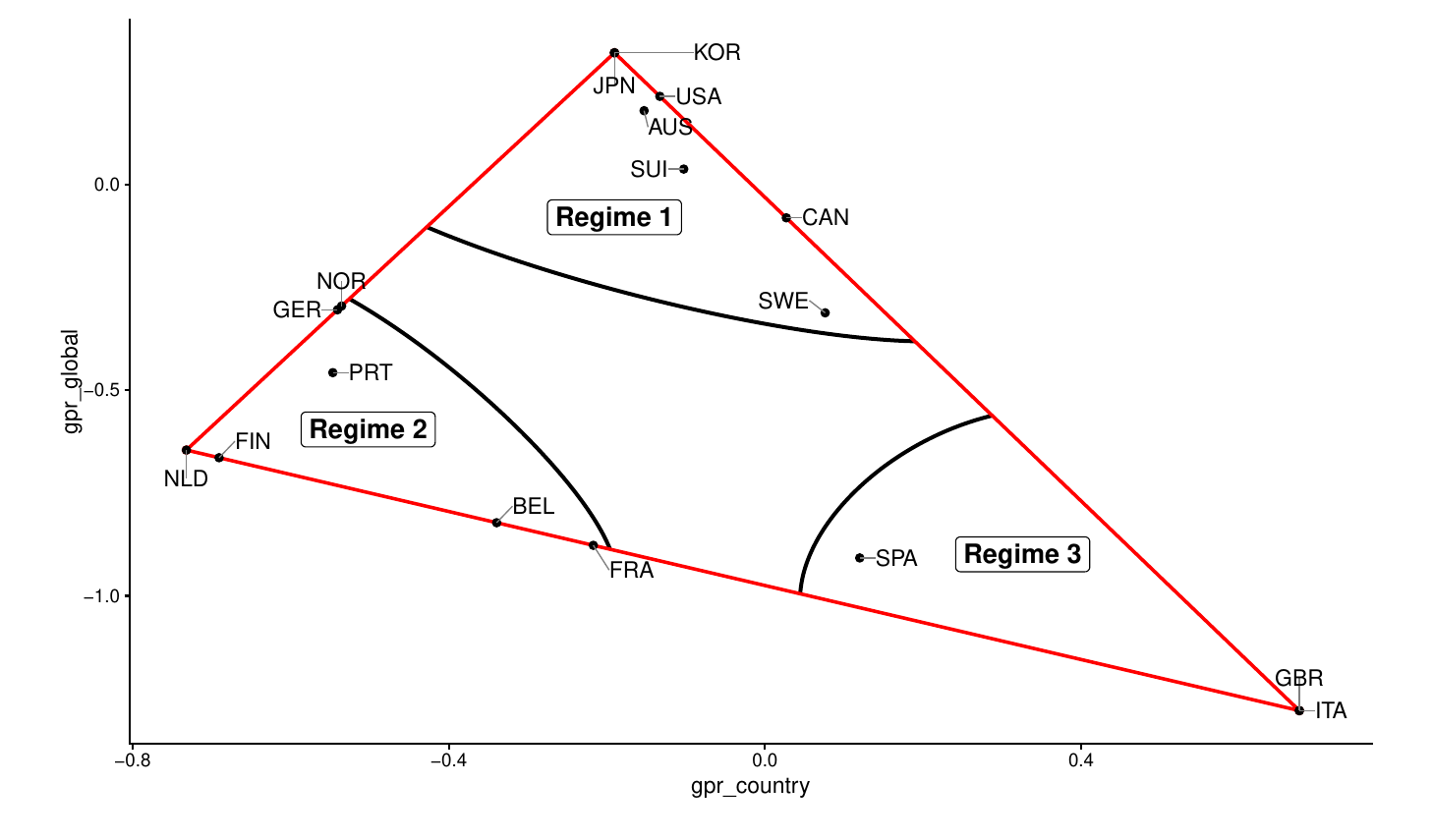}
    \caption{Plot of the estimated effects of C\_GPR and G\_GPR along with one-step updated vertices}
    \vspace{.5\baselineskip}
    \begin{minipage}{12cm}
			\footnotesize
			\centering
			{(Regimes 1, 2, and 3, schematically visualized by curves, correspond to the groups obtained in the first-step K-means.) \par}
		\end{minipage}
    \label{fig:plot_empirics}
\end{figure}

Table~\ref{tab:empirics_vertices} reports the estimates for regime-specific slopes. Regime~1 has a negative slope on country-specific GPR and a positive slope on global GPR. Regime~2 has negative slopes on both indices, with the most negative country-specific GPR slope among the three regimes. Regime~3 has a positive country-specific GPR slope and the most negative global GPR slope. Thus, the regimes differ in both the signs and the relative magnitudes of the two slopes. Figure~\ref{fig:plot_empirics} plots the estimated country-specific mean slopes together with these regime-specific slopes.

Table~\ref{tab:empirics_est} reports each country's weights and mean slopes, together with its K-means group assignment. For each country, we call the regime with the largest weight the country's dominant regime. For all 17 countries, this regime coincides with the assigned group. Regime~1 is dominant for the Asia--Oceania and North American countries in the sample, as well as for Sweden and Switzerland. The remaining European countries have Regime~2 or Regime~3 as their dominant regime.

The weights also reveal substantial heterogeneity within these groups. Japan and Korea place all their estimated weight on Regime~1, the Netherlands on Regime~2, and Italy and the United Kingdom on Regime~3. Other countries have appreciable weights on more than one regime, but for 14 of the 17 countries, one or two regimes together account for more than 95\% of the estimated weight. The following comparisons examine how these additional exposures affect the country-specific mean responses.

\subsection{Dominant regimes and offsetting contributions}\label{subsec:empirical_cancellation}

Canada and Sweden illustrate why the dominant regime alone does not determine the signs of a country's mean slopes. Both belong to Group~1 and have their largest weight on Regime~1, whose country-specific and global GPR slopes are $-0.190$ and $0.321$, respectively. Nevertheless, Canada's estimated mean slopes are $(0.027,-0.081)$ and Sweden's are $(0.076,-0.312)$, so both signs are opposite to those of their dominant regime. Canada places 74.9\% of its weight on Regime~1 and 25.1\% on Regime~3. The smaller weight on Regime~3 is sufficient to reverse both signs because its positive country-specific GPR slope and negative global GPR slope are larger in absolute value. Sweden has weights of 57.6\%, 7.1\%, and 35.2\% on Regimes~1, 2, and 3, respectively, with the same sign pattern in its mean slopes.

To examine these differences, we use the decomposition into positive and negative contributions described in Section~\ref{subsec:interpret_weights}. Table~\ref{tab:empirics_contributions} reports the contribution of each regime, calculated by multiplying its slope by the country's weight. For Canada's country-specific GPR slope, the positive contribution of $0.170$ from Regime~3 is largely offset by the negative contribution of $-0.143$ from Regime~1, leaving a net slope of $0.027$. For global GPR, the positive contribution of $0.240$ from Regime~1 is outweighed by the negative contribution of $-0.321$ from Regime~3, giving a net slope of $-0.081$. Sweden's country-specific GPR slope similarly reflects a positive contribution of $0.238$ from Regime~3 and negative contributions totaling $-0.162$ from the other regimes.

Switzerland provides another example of a small net slope arising from offsetting contributions. Its weight on Regime~1 is 79.9\%, which contributes $0.256$ to its global GPR slope. Regimes~2 and~3 contribute $-0.218$ in total, leaving a net slope of $0.038$. The small mean slopes in these examples therefore reflect substantially larger positive and negative contributions from different regimes. The weights and regime-specific slopes reveal that this cancellation is behind small mean coefficients for these countries.

\subsection{Different exposures within the same group}\label{subsec:empirical_within_group}

France and Germany have negative mean slopes on both GPR indices and similar exposures to Regime~2: 63.4\% and 64.7\%, respectively. Their mean slopes therefore have the same sign pattern, and their dominant-regime exposures are close. The contributions from Regime~2 are also similar, at $(-0.464,-0.409)$ for France and $(-0.474,-0.418)$ for Germany. Yet their remaining weights are on regimes with opposite signs: France places 36.6\% on Regime~3, whereas Germany places 35.3\% on Regime~1.

For France, Regime~3 contributes $0.247$ to the country-specific GPR slope, partly offsetting the negative contribution from Regime~2, and contributes $-0.468$ to the global GPR slope, adding to the negative contribution from Regime~2. For Germany, Regime~1 instead contributes $-0.067$ to the country-specific GPR slope and $0.113$ to the global GPR slope. Consequently, cancellation occurs in France's country-specific GPR coefficient but in Germany's global GPR coefficient. Their estimated mean slopes, $(-0.217,-0.877)$ and $(-0.541,-0.304)$, share the same signs while reflecting markedly different positive and negative contributions. The weights distinguish these differences despite the countries' common group assignment and similar exposure to Regime~2.

Spain illustrates heterogeneity within Group~3. Italy and the United Kingdom place all their estimated weight on Regime~3 and consequently have mean slopes equal to its common slopes, $(0.676,-1.279)$. Spain also has Regime~3 as its dominant regime, but its weight is 56.7\%, with 33.3\% on Regime~2 and 10.0\% on Regime~1. For country-specific GPR, the positive contribution of $0.383$ from Regime~3 is offset by negative contributions totaling $-0.263$ from Regimes~1 and~2, leaving a mean slope of $0.120$. Spain's global GPR slope is $-0.908$. Hence, although the three countries share a group assignment and the signs of their mean slopes, Spain's exposure to the other regimes substantially moderates its positive country-specific GPR coefficient.

These findings relate to recent evidence on the heterogeneity of the macroeconomic effects of GPR. \citet{alonsoalvarezRethinkingGPRSources2025} construct bilateral GPR indices that distinguish the geographical sources of risk and find that the effects on GDP can differ in both magnitude and sign across sources. For the United States, for example, their estimates show a negative effect of a GPR shock originating in Russia and a positive effect of one originating in the Middle East. Such evidence motivates looking beyond a single average coefficient when assessing the relationship between GPR and growth. By combining regime-specific slopes estimated across countries with country-specific weights, our approach reveals how small individual slopes can reflect substantial positive and negative contributions that offset one another.

\section{Conclusion}\label{sec:conclu}

To study the minimizer of the K-means objective function in a more general setting than the exact group structure, we have introduced the WGS, which can be motivated by econometric models with classes or regimes. We show that the population K-means objective function is minimized at the weighted centroids of cross-sectionally heterogeneous slopes that share the same closest latent baseline slopes. While the K-means centroids are different from the latent baselines in finite samples, they asymptotically coincide under the conditions stated in this work. This underpins our approach to approximate unit-specific slopes by projecting them onto the convex hull of the latent baseline slopes recovered by K-means. The proposed two-step weighted-average estimation, where first K-means is used to estimate the baselines and then the convex weights are estimated using a unit-wise objective function, yields consistent estimators for projected slopes. A numerical experiment documents the finite-sample performance of the proposed estimator. The proposed method is applied to a country-year panel to study the heterogeneous effects of geopolitical risks on economic growth, documenting heterogeneous, nonexclusive relationships between cross-sections and common regimes.

\bibliographystyle{standard}
\bibliography{clustering_approximate}

\clearpage

\begin{table}[!htbp]
\centering
\begin{threeparttable}
\caption{Updated regime-specific slopes}
\label{tab:empirics_vertices}
\renewcommand{\arraystretch}{1.15}
\begin{tabular}{c @{\hskip 22pt} r @ {\hskip 22pt} r}
\hline
Regime & Country-specific GPR & Global GPR \\
\hline
1 & $-0.190$ & $0.321$ \\
2 & $-0.732$ & $-0.645$ \\
3 & $0.676$ & $-1.279$ \\
\hline
\end{tabular}
\end{threeparttable}
\end{table}

\clearpage

\begin{table}[!htbp]
\centering
\begin{threeparttable}
\caption{Country-specific weights and mean slopes after the one-step update}
\label{tab:empirics_est}
\small
\setlength{\tabcolsep}{5pt}
\renewcommand{\arraystretch}{1.3}
\begin{tabular}{l c r r r r r}
\hline
 & & \multicolumn{3}{c}{Weights (\%)} & \multicolumn{2}{c}{Mean slopes} \\
Country & Group & $\widehat w_{i,1}^{(1)}$ & $\widehat w_{i,2}^{(1)}$ & $\widehat w_{i,3}^{(1)}$ & $\widehat\beta_{i,1}^{(1)}$ & $\widehat\beta_{i,2}^{(1)}$ \\
\hline
Australia & 1 & 89.8 & 3.6 & 6.6 & $-0.153$ & $0.180$ \\
Canada & 1 & 74.9 & 0.0 & 25.1 & $0.027$ & $-0.081$ \\
Japan & 1 & 100.0 & 0.0 & 0.0 & $-0.190$ & $0.321$ \\
Korea & 1 & 100.0 & 0.0 & 0.0 & $-0.190$ & $0.321$ \\
Sweden & 1 & 57.6 & 7.1 & 35.2 & $0.076$ & $-0.312$ \\
Switzerland & 1 & 79.9 & 6.2 & 14.0 & $-0.103$ & $0.038$ \\
United States & 1 & 93.4 & 0.0 & 6.6 & $-0.133$ & $0.215$ \\
Belgium & 2 & 0.0 & 72.1 & 27.9 & $-0.340$ & $-0.822$ \\
Finland & 2 & 0.0 & 97.1 & 2.9 & $-0.691$ & $-0.664$ \\
France & 2 & 0.0 & 63.4 & 36.6 & $-0.217$ & $-0.877$ \\
Germany & 2 & 35.3 & 64.7 & 0.0 & $-0.541$ & $-0.304$ \\
Netherlands & 2 & 0.0 & 100.0 & 0.0 & $-0.732$ & $-0.645$ \\
Norway & 2 & 36.3 & 63.7 & 0.0 & $-0.536$ & $-0.295$ \\
Portugal & 2 & 22.5 & 73.0 & 4.5 & $-0.547$ & $-0.457$ \\
Italy & 3 & 0.0 & 0.0 & 100.0 & $0.676$ & $-1.279$ \\
Spain & 3 & 10.0 & 33.3 & 56.7 & $0.120$ & $-0.908$ \\
United Kingdom & 3 & 0.0 & 0.0 & 100.0 & $0.676$ & $-1.279$ \\
\hline
\end{tabular}
\begin{tablenotes}[flushleft]
\footnotesize
\item Notes: Group denotes the K-means assignment $\widehat k_i$. All weights and slopes are obtained after the one-step update. The mean slopes on country-specific and global GPR are $\widehat\beta_{i,1}^{(1)}$ and $\widehat\beta_{i,2}^{(1)}$, respectively. Weights are reported as percentages.
\end{tablenotes}
\end{threeparttable}
\end{table}

\clearpage

\begin{table}[!htbp]
\centering
\begin{threeparttable}
\caption{Regime-specific contributions to individual slopes}
\label{tab:empirics_contributions}
\renewcommand{\arraystretch}{1.15}
\begin{tabular}{l @ {\hskip 15pt} r @ {\hskip 15pt} r @ {\hskip 15pt} r @ {\hskip 15pt} r}
\hline
Country & Regime 1 & Regime 2 & Regime 3 & Net slope \\
\hline
\multicolumn{5}{l}{\textit{Country-specific GPR ($j=1$)}} \\
Canada & $-0.143$ & $0.000$ & $0.170$ & $0.027$ \\
Sweden & $-0.110$ & $-0.052$ & $0.238$ & $0.076$ \\
Switzerland & $-0.152$ & $-0.045$ & $0.094$ & $-0.103$ \\
France & $0.000$ & $-0.464$ & $0.247$ & $-0.217$ \\
Germany & $-0.067$ & $-0.474$ & $0.000$ & $-0.541$ \\
Spain & $-0.019$ & $-0.244$ & $0.383$ & $0.120$ \\
\hline
\multicolumn{5}{l}{\textit{Global GPR ($j=2$)}} \\
Canada & $0.240$ & $0.000$ & $-0.321$ & $-0.081$ \\
Sweden & $0.185$ & $-0.046$ & $-0.451$ & $-0.312$ \\
Switzerland & $0.256$ & $-0.040$ & $-0.179$ & $0.038$ \\
France & $0.000$ & $-0.409$ & $-0.468$ & $-0.877$ \\
Germany & $0.113$ & $-0.418$ & $0.000$ & $-0.304$ \\
Spain & $0.032$ & $-0.215$ & $-0.725$ & $-0.908$ \\
\hline
\end{tabular}
\begin{tablenotes}[flushleft]
\footnotesize
\item Notes: The entry for regime $k$ is $\widehat w_{i,k}^{(1)}\widehat\theta_{j,k}^{(1)}$. Net slope is the sum of the three regime-specific contributions, equal to $\widehat\beta_{i,j}^{(1)}$.
\end{tablenotes}
\end{threeparttable}
\end{table}

\clearpage

\clearpage

\clearpage

\clearpage

\clearpage

\clearpage

\clearpage
\appendix
\renewcommand{\thesection}{Appendix \Alph{section}}

\section{Proofs of Main Results}\label{app:proof}

\setcounter{equation}{0}
\renewcommand{\theequation}{A.\arabic{equation}}

\setcounter{lem}{0}
\renewcommand{\thelem}{A.\arabic{lem}}

\setcounter{prop}{0}
\renewcommand{\theprop}{A.\arabic{prop}}

Throughout the Appendix, $c, C>0$ denote generic constants that may vary across lines.

To prove Lemma \ref{lem:equal_weight}, we introduce some notation. We write for any hard partition $\gamma_{N}=\left(k_{1}, \ldots, k_{N}\right) \in[K]^{N}, N_{k j}=\#\left\{i \in[N]: \beta_{i}^{0}=\theta_k^*, k_{i}=j\right\},(k, j) \in[K]^{2}$. Define $n_{k}=N_{k} / N$ and $n_{k j}=N_{k j} / N$. 

Lemma \ref{lem:partila_concavity} below follows from a standard result in optimization theory \citep[see, e.g., Exercise 3.9 of][]{boydConvexOptimization2004}.

\begin{lem}\label{lem:partila_concavity}
Take $M=\{x\in\mathbb{R}^n\mid Ax=b\}$. Suppose $f:M\to \mathbb{R}$ has a constant Hessian matrix $Hf$. Then, $f$ is concave on $M$ if and only if $v'(Hf)v\leq 0$ for all $v\in\mathrm{Ker}(A)$.
\end{lem}

\begin{lem}\label{lem:boundary_solution}
    Consider the same model and assumptions as in Lemma \ref{lem:equal_weight}. Then, a global minimizer of $\overline{Q}\left(\btheta, \gamma_{N}\right)$ satisfies $\left(n_{11}, n_{21}\right) \in\left\{\left(n_{1}, 0\right),\left(0, n_{2}\right),\left(n_{1}, n_{2}\right)\right\}$.
\end{lem}

\noindent\begin{proof}

Define $d_{12}=\left|\theta_1^*-\theta_2^*\right|$. Without loss of generality, we set $k_{N}=1$.
We show that under the restriction $n_{11}+n_{21}<n_{1}+n_{2}=(N-1) / N$, a minimizer of $\overline{Q}\left(\btheta, \gamma_N\right)$ satisfies $\left(n_{11}, n_{21}\right) \in\left\{\left(n_{1}, 0\right),\left(0,n_2\right)\right\}$. To do this, we decompose $\overline{Q}\left(\btheta, \gamma_{N}\right)$ as

\begin{align}
\overline{Q}\left(\btheta, \gamma_{N}\right)
&= \frac{1}{N} \sum_{i\in G_1}\left(\theta_1^*-\theta_{k_{i}}\right)^{2}+\frac{1}{N} \sum_{i\in G_2}\left(\theta_2^*-\theta_{k_{i}}\right)^{2}+\frac{1}{N}\left(\beta_{N}^{0}-\theta_{k_{N}}\right)^{2} \\
&=  n_{11}\left\{\theta_{1}^{2}-2 \theta_1^* \theta_{1}+\left(\theta_1^*\right)^{2}\right\}+n_{12}\left\{\theta_{2}^{2}-2 \theta_1^* \theta_{2}+\left(\theta_1^*\right)^{2}\right\}+n_{21}\left\{\theta_{1}^{2}-2 \theta_2^* \theta_{1}+\left(\theta_2^*\right)^{2}\right\} \\
&\qquad +n_{22}\left\{\theta_{2}^{2}-2 \theta_2^* \theta_{2}+\left(\theta_2^*\right)^{2}\right\}+\frac{1}{N}\left\{\theta_{1}^{2}-2\beta_N^0\theta_1 + (\beta_N^0)^2\right\} \\
&=  \left(n_{11}+n_{21}+N^{-1}\right) \theta_{1}^{2}-2\left\{n_{11}\theta_1^*+n_{21}\theta_2^* + N^{-1}\beta_N^0\right\} \theta_{1} +n_{11}\left(\theta_1^*\right)^{2}+n_{21}\left(\theta_2^*\right)^{2}+N^{-1}(\beta_N^0)^2 \\
&\qquad +\left(n_{12}+n_{22}\right) \theta_{2}^{2}-2\left(n_{12} \theta_1^*+n_{22} \theta_2^*\right) \theta_{2}+n_{12}\left(\theta_1^*\right)^{2}+n_{22}\left(\theta_2^*\right)^{2} \\
&=  \left(n_{11}+n_{21}+N^{-1}\right)\left(\theta_{1}-\frac{n_{11}\theta_1^*+n_{21}\theta_2^* + N^{-1}\beta_N^0}{n_{11}+n_{21}+N^{-1}}\right)^{2} -\frac{(n_{11}\theta_1^*+n_{21} \theta_2^*+N^{-1}\beta_N^0)^{2}}{n_{11}+n_{21}+N^{-1}} \\
&\qquad +n_{11}\left(\theta_1^*\right)^{2}+n_{21}\left(\theta_2^*\right)^{2} + N^{-1}(\beta_N^0)^2 \\
&\qquad +\left(n_{12}+n_{22}\right)\left(\theta_{2}-\frac{n_{12} \theta_1^*+n_{22} \theta_2^*}{n_{12}+n_{22}}\right)^{2}-\frac{\left(n_{12} \theta_1^*+n_{22} \theta_2^*\right)^{2}}{n_{12}+n_{22}} +n_{12}\left(\theta_1^*\right)^{2}+n_{22}\left(\theta_2^*\right)^{2} \\
& =\left(n_{11}+n_{21}+N^{-1}\right)\left(\theta_{1}-\frac{n_{11}\theta_1^*+n_{21}\theta_2^* + N^{-1}\beta_N^0}{n_{11}+n_{21}+N^{-1}}\right)^{2} \\
&\qquad +\frac{n_{11}n_{21}d_{12}^2 + n_{11}N^{-1}(\theta_1^*-\beta_N^0)^2 + n_{21}N^{-1}(\theta_2^*-\beta_N^0)^2}{n_{11}+n_{21}+N^{-1}} \\
&\qquad +\left(n_{12}+n_{22}\right)\left(\theta_{2}-\frac{n_{12} \theta_1^*+n_{22} \theta_2^*}{n_{12}+n_{22}}\right)^{2} +\frac{n_{12}n_{22}}{n_{12}+n_{22}}d_{12}^2 \\
&=  \left(n_{11}+n_{21}+N^{-1}\right)\left(\theta_{1}-\frac{n_{11}\theta_1^* + n_{21}\theta_2^* + N^{-1}\beta_N^0}{n_{11}+n_{21}+N^{-1}}\right)^{2} \\\
& \qquad +\left(n_{12}+n_{22}\right)\left(\theta_{2}-\frac{n_{12} \theta_1^*+n_{22} \theta_2^*}{n_{12}+n_{22}}\right)^{2} +\left(\frac{n_{11}n_{21}}{n_{11}+n_{21}+N^{-1}} + \frac{n_{12}n_{22}}{n_{12}+n_{22}}\right)d_{12}^2 \\
& \qquad +\frac{n_{11}N^{-1}(\theta_1^*-\beta_N^0)^2 + n_{21}N^{-1}(\theta_2^*-\beta_N^0)^2}{n_{11} + n_{21} + N^{-1}}.
\end{align}

Conditional on $\gamma_N, \theta_{1}=\overline{\theta}_1\left(\gamma_N\right)=\left\{n_{11}\theta_1^* + n_{21}\theta_2^* + N^{-1}\beta_N^0\right\}/\left(n_{11}+n_{21}+N^{-1}\right)$ and $\theta_{2}=\overline{\theta}_{2}\left(\gamma_N\right)=\left(n_{12} \theta_1^*+n_{22} \theta_2^*\right)/\left(n_{12}+n_{22}\right)$ optimize $\overline{Q}$, and the optimized value is
\begin{align}
    f_{N}\left(n_{11}, n_{21}\right)
    \coloneqq&\left\{\frac{n_{11} n_{21}}{n_{11}+n_{21}+N^{-1}}+\frac{\left(n_{1}-n_{11}\right)\left(n_{2}-n_{21}\right)}{1-\left(n_{11}+n_{21}+N^{-1}\right)}\right\} d_{12}^{2} \\
    &\qquad + \frac{n_{11}N^{-1}(\theta_1^*-\beta_N^0)^2 + n_{21}N^{-1}(\theta_2^*-\beta_N^0)^2}{n_{11} + n_{21} + N^{-1}}.
\end{align}
We minimize $f_{N}\left(n_{11}, n_{21}\right)$ over $n_{11} \in\left\{0,1 / N, 2 / N, \ldots, N_{1} / N\right\}$ and $n_{21} \in\{0,1 / N, 2 / N, \ldots N_{2} / N\}$. To do this, we extend the domain of $f_{N}$ to a continuous set and define
\begin{align}
    g_{N}(x, y) \coloneqq \left\{\frac{xy}{x+y+N^{-1}} + \frac{(n_1-x)(n_2-y)}{1-(x+y+N^{-1})}\right\}d_{12}^2+\frac{x(\theta_1^*-\beta_N^0)^2/N + y(\theta_2^*-\beta_N^0)^2/N}{x + y + N^{-1}},
\end{align}
where $(x,y)\in[0,n_1]\times [0,n_2]$ and $x+y<n_1+n_2$. Because the denominators of $g_N(x,y)$ depend only on $x+y$, $g_N(x,y)$ can be minimized by first fixing $s=x+y$. Specifically, we rewrite $\min g_N(x,y)$ as
\begin{align}
& \min_{x \in\left[0, n_{1}\right] \
y \in\left[0, n_{2}\right]} g_{N}(x, y)=\min_{s\in[0,(N-1)/N)}\left\{\min_{x \in\left[0, n_{1}\right] \ y \in\left[0, n_{2}\right]} g_{N, s}(x, y) \ \text { s.t. } \ x+y=s\right\},
\end{align}
where
\begin{align}
    g_{N, s}(x, y)\coloneqq\left\{\frac{x y}{s+N^{-1}}+\frac{\left(n_{1}-x\right)\left(n_{2}-y\right)}{1-s-N^{-1}}\right\} d_{12}^{2} +\frac{x(\theta_1^*-\beta_N^0)^2/N + y(\theta_2^*-\beta_N^0)^2/N}{s + N^{-1}}.
\end{align}

We show that $g_{N, s}(x, y)$ is minimized at a boundary point for each fixed $s\in[0,(N-1) / N)$. We do this by showing that $g_{N,s}(x,y)$ is concave on the hyperplane $\{(x,y)\in\left[0, n_{1}\right] \times\left[0, n_{2}\right]|x+y=s\}$ for any $s$. Fix $s\in[0,(N-1)/N)$ and define
\begin{align}
L_{s}  \coloneqq H g_{N, s}(x, y) =d_{12}^{2}\left(\frac{1}{s+N^{-1}}+\frac{1}{1-s-N^{-1}}\right)
\begin{pmatrix}
    0 & 1 \\
    1 & 0 \\
\end{pmatrix},
\end{align}
where $H g_{N, s}(x, y)$ is the Hessian matrix of $g_{N, s}(x, y)$. Take any $v=\left(v_{1}, v_{2}\right)^{\prime}$ such that $v^{\prime} \nabla(x+y)=v_{1}+v_{2}=0$, where $\nabla$ denotes the gradient. Then, for any such nonzero $v$, $v^{\prime} L_{s} v=2v_1v_2 d_{12}^{2}\left(\left(s+N^{-1}\right)^{-1}+(1-s-N^{-1})^{-1}\right)<0$ since $v_1v_2<0$. An application of Lemma \ref{lem:partila_concavity} implies that $g_{N,s}(x,y)$ is concave on the hyperplane $\{(x,y)\in\left(0, n_{1}\right) \times\left(0, n_{2}\right)|x+y=s\}$ and hence minimized at a boundary point for any $s \in[0,(N-1)/N)$.

The above argument establishes that $g_{N}(x, y)$ is minimized at $x \in\left\{0, n_{1}\right\}$ or $y\in\left\{0, n_{2}\right\}$. First suppose that $g_{N}(x, y)$ is minimized at $x=0$. This gives the transformed objective function,
\begin{align}
    \overline{g}_{N, 1}(y)\coloneqq g_{N}(0, y)=\frac{n_{1}\left(n_{2}-y\right)}{1-(y+N^{-1})} d_{12}^{2} + \frac{y(\theta_2^*-\beta_N^0)^2}{Ny+1}, \quad y \in\left[0, n_{2}\right],
\end{align}
which is strictly concave. Therefore $\min \overline{g}_{N, 1}(y)=\min \left\{\overline{g}_{N, 1}(0), \overline{g}_{N, 1}\left(n_{2}\right)\right\}$. In fact, a direct calculation shows that $\min \overline{g}_{N, 1}(y)= \overline{g}_{N, 1}\left(n_{2}\right)$ for sufficiently large $N$, because we assume $\liminf_{N \to \infty}\left(N_{j} / N\right)>0, j=1,2$. Hence $\argmin_{y\in[0,n_2]} g_{N}(0, y)=n_2$.

If $g_{N}(x, y)$ is instead minimized at $x=n_{1}$, then the objective function is reduced to
\begin{align}
    \overline{g}_{N, 2}(y)\coloneqq g_{N}\left(n_{1}, y\right)=\frac{n_{1} yd_{12}^2+n_{1}(\theta_1^*-\beta_N^0)^2/N + y(\theta_2^*-\beta_N^0)^2/N}{n_{1}+y+N^{-1}},
\end{align}
which is again strictly concave. In this case, $\min \overline{g}_{N, 2}(y)=\overline{g}_{N, 2}(0)$, giving $\argmin_{y\in[0,n_2)} g_{N}(n_1, y)=0$.

The cases $y=0$ and $y=n_2$ are analogous. For sufficiently large $N$, the resulting one-dimensional objectives are strictly concave, and comparison of their endpoint values shows that they are minimized at $x=n_1$ and $x=0$, respectively.

Because boundary points are feasible solutions to the original problem, $f_{N}\left(n_{11}, n_{21}\right)$ is minimized at $\left(n_{11}, n_{21}\right)=\left(n_{1}, 0\right)$ or $\left(n_{11}, n_{21}\right)=\left(0, n_{2}\right)$ under the restriction $n_{11}+n_{21}<n_{1}+n_{2}$. This completes the proof.
\end{proof}

\begin{proof}[Proof of Lemma \ref{lem:equal_weight}]

As in the proof of Lemma \ref{lem:boundary_solution}, we fix $k_{N}=1$.

In view of Lemma \ref{lem:boundary_solution}, $\min \overline{Q}\left(\btheta, \gamma_{N}\right)$ has three possible solutions, depending on the value of $\left(n_{11}, n_{21}\right)$.

\noindent (i) $n_{11}=n_{1}, n_{21}=n_{2}$.

This solution produces only one cluster, which includes all $N$ units. Letting $\gamma_{N}=(1,1, \ldots, 1)$, $\overline{Q}\left(\btheta, \gamma_{N}\right)$ is evaluated as
\begin{align}
\overline{Q}\left(\btheta, \gamma_{N}\right)
&=n_{1}\left(\theta_1^*-\theta_{1}\right)^{2}+n_{2}\left(\theta_2^*-\theta_{1}\right)^{2}+\frac{\left(\beta_N^0-\theta_{1}\right)^{2}}{N} \\
&= \left(n_{1}+n_{2}+N^{-1}\right) \theta_{1}^{2}-2\left(n_1\theta_1^* + n_2\theta_2^* + \beta_N^0/N\right) \theta_{1} \\
& \qquad +n_{1}\left(\theta_1^*\right)^{2}+n_{2}\left(\theta_2^*\right)^{2}+ \left(\beta_N^0\right)^2/N \\
&= {\left[\theta_{1}-\left(n_1\theta_1^* + n_2\theta_2^* + \beta_N^0/N\right)\right]^{2} } - \left(n_1\theta_1^* + n_2\theta_2^* + \beta_N^0/N\right)^{2} \\
&\qquad +n_{1}\left(\theta_1^*\right)^{2}+n_{2}\left(\theta_2^*\right)^{2} + \left(\beta_N^0\right)^2/N.
\end{align}
The optimized value of $\overline{Q}\left(\btheta, \gamma_{N}\right)$, conditional on $\gamma_{N}=(1,1, \ldots, 1)^{\prime}$, is
\begin{align}
& n_{1}\left(\theta_1^*\right)^{2}+n_{2}\left(\theta_2^*\right)^{2} + \left(\beta_N^0\right)^2/N -\left(n_1\theta_1^* + n_2\theta_2^* + \beta_N^0/N\right)^{2} \\
& = n_{1}\left(\theta_1^*\right)^{2}+n_{2}\left(\theta_2^*\right)^{2}-n_{1}^{2}\left(\theta_1^*\right)^{2}-2 n_{1} n_{2} \theta_1^* \theta_2^*-n_{2}^{2}\left(\theta_2^*\right)^{2} + o(1) \\
& =n_{1} n_{2} d_{12}^{2} +o(1).
\end{align}

\noindent (ii) $n_{11}=n_{1}, n_{21}=0$.

This solution assembles $G_1$ and $i=N$, while it leaves $G_2$ as it is. $\overline{Q}$ is evaluated at this solution as $n_{1} (\theta_1^*-\beta_N^0)^{2} /\left(N_{1}+1\right)$.

\noindent (iii) $n_{11}=0, n_{21}=n_{2}$.

This solution gathers $G_2$ and $i=N$. $\overline{Q}$ takes $n_{2} (\theta_2^*-\beta_N^0)^{2} /\left(N_{2}+1\right)$.

Clearly, $\overline{Q}$ is not minimized at $\left(n_{11}, n_{21}\right)=\left(n_{1}, n_{2}\right)$ for sufficiently large $N$, because we assume $\liminf_{N \to \infty}\left(N_{j} / N\right)>0, \  j=1,2$. If $|\beta_N^0-\theta_1^*|<|\beta_N^0 - \theta_2^*|$, then $\left(n_{11}, n_{21}\right)=\left(n_{1}, 0\right)$ (i.e., $k_{i}=1$ for $i \in G_1$ and $k_{i}=2$ for $i \in G_2$) and
\begin{align}
    \theta_{1}=\frac{n_1\theta_1^* + N^{-1}\beta_N^0}{n_{1}+N^{-1}} = \frac{N_1\theta_1^* + \beta_N^0}{N_1+1}, \qquad \theta_{2}=\theta_2^*
\end{align}
uniquely minimize $\overline{Q}\left(\btheta, \gamma_N\right)$ for sufficiently large $N$. If $|\beta_N^0-\theta_1^*|>|\beta_N^0 - \theta_2^*|$, then $\left(n_{11}, n_{21}\right)=\left(0, n_{2}\right)$ (i.e., $k_{i}=2$ for $i \in G_1$ and $k_{i}=1$ for $i \in G_2$) and
\begin{align}
    \theta_{1}=\frac{N_2\theta_2^* + \beta_N^0}{N_2+1}, \qquad \theta_{2}=\theta_1^*
\end{align}
uniquely minimize $\overline{Q}\left(\btheta, \gamma_N\right)$ for sufficiently large $N$.

If instead $|\beta_N^0-\theta_1^*|=|\beta_N^0 - \theta_2^*|$ and $N_1=N_2$, then $\left(n_{11}, n_{21}\right)= \left(n_{1}, 0\right)$ and $\left(n_{11}, n_{21}\right)=\left(0, n_{2}\right)$ return the same value of $\overline{Q}\left(\btheta, \gamma_{N}\right)$, and hence the two distinct solutions are both minimizers. This completes the proof.
\end{proof}

\noindent\begin{proof}[Proof of \eqref{eqn:add_sparse_hull}]
The inclusion from left to right follows from
$\Delta_0^{K-1}\subseteq\Delta^{K-1}$. To prove the reverse inclusion,
take $b=\btheta w$ with $w\in\Delta^{K-1}$ and let
$I=\{k:w_k>0\}$. If $|I|\leq p+1$, then
$w\in\Delta_0^{K-1}$. If $|I|>p+1$, the $(p+1)\times|I|$ matrix
whose columns are $(\theta_k',1)'$, $k\in I$, has a nontrivial kernel.
Extending a nonzero vector in this kernel by zero outside $I$ gives
$a\in\mathbb R^K$ satisfying
\begin{align}
    a\neq0,\qquad
    \sum_{k=1}^K a_k\theta_k=0,\qquad
    \sum_{k=1}^K a_k=0,\qquad
    a_k=0\quad\left(k\notin I\right).
\end{align}
Define
\begin{align}
    \tau=\min_{k:a_k>0}\frac{w_k}{a_k}>0,
    \qquad w^{\mathrm{new}}=w-\tau a.
\end{align}
If $a_k>0$, then $w_k^{\mathrm{new}}=w_k-\tau a_k\geq0$ by the
definition of $\tau$, with equality for at least one such $k$, and if
$a_k\leq0$, then $w_k^{\mathrm{new}}=w_k-\tau a_k\geq w_k\geq0$;
note that $w_k^{\mathrm{new}}=0$ for $k\notin I$ by the definition
of $a$. Therefore, at least one formerly positive weight is zero in $w^{\mathrm{new}}$, and no new positive component is introduced outside $I$. Because
\begin{align}
    \sum_{k=1}^K w_k^{\mathrm{new}}
       &=\sum_{k=1}^K w_k-\tau\sum_{k=1}^K a_k=1,\\
    \intertext{and}
    \btheta w^{\mathrm{new}}
       &=\btheta w-\tau\sum_{k=1}^K a_k\theta_k=b,
\end{align}
$w^{\mathrm{new}}$ is a simplex representation of $b$ with at least
one fewer positive component. Repeating this reduction yields a
representation of $b$ with at most $p+1$ positive weights, which belongs to $\Delta_0^{K-1}$. This proves \eqref{eqn:add_sparse_hull}.
\end{proof}

\begin{proof}[Proof of Lemma \ref{lem:minimizer_consistency}]
Decompose the objective function as
\begin{align}
\overline Q(\btheta,\gamma_N)
&=\frac1N\sum_{k=1}^K\sum_{i\in G_k}
E\!\left[\left\{x_{i1}^{\prime}(\theta_k^*-\theta_{k_i})\right\}^2\right]
+\frac1N\sum_{i\in\cP}
E\!\left[\left\{x_{i1}^{\prime}(\beta_i^0-\theta_{k_i})\right\}^2\right].
\end{align}
Consider $\gamma_N$ such that $k_i=k$ for $i\in G_k$ and $k_i$ is arbitrary for $i\in\cP$. Then,
\begin{align}
\overline Q(\btheta_N^0,\gamma_N^0)
&\leq \overline Q(\btheta^*,\gamma_N)\notag\\
&=\frac1N\sum_{i\in\cP}
(\beta_i^0-\theta_{k_i}^*)^{\prime}
E[x_{i1}x_{i1}^{\prime}]
(\beta_i^0-\theta_{k_i}^*)\notag\\
&\leq \frac{c_1\overline\delta_N^2|\cP|}{N},
\label{bound:Qbar_true_upper}
\end{align}
where the last inequality follows from condition (c). Let $K_N\leq K$ denote the number of nonempty groups under $\gamma_N^0$. We also have
\begin{align}
\overline Q(\btheta_N^0,\gamma_N^0)
&\geq \frac1N\sum_{k=1}^K\sum_{i\in G_k}
E\!\left[\left\{x_{i1}^{\prime}(\theta_k^*-\theta_{N,k_i^0}^0)\right\}^2\right]\notag\\
&\geq \frac{c_0}{N}\sum_{k=1}^K\sum_{i\in G_k}
\|\theta_k^*-\theta_{N,k_i^0}^0\|^2\notag\\
&\geq \frac{c_0}{N}\sum_{k=1}^K N_k
\min_{j\in[K_N]}\|\theta_k^*-\theta_{N,j}^0\|^2\notag\\
&\geq c_0\frac{\min_{k\in[K]}N_k}{N}
\max_{k\in[K]}\min_{j\in[K_N]}
\|\theta_k^*-\theta_{N,j}^0\|^2,
\label{bound:Qbar_true_lower}
\end{align}
where the second inequality follows from condition (c). Combining \eqref{bound:Qbar_true_upper} and \eqref{bound:Qbar_true_lower} yields
\begin{align}
\max_{k\in[K]}\min_{j\in[K_N]}
\|\theta_k^*-\theta_{N,j}^0\|^2
\leq C\frac{\overline\delta_N^2|\cP|}{\min_{k\in[K]}N_k}
\to0,
\label{convergence:theta_zero_max_min}
\end{align}
where the last convergence follows from condition (d).

Suppose that $K_N<K$. Then there exist some $k\neq\ell$ and $j\in[K_N]$ such that $\theta_{N,j}^0$ is a closest slope to both $\theta_k^*$ and $\theta_\ell^*$. Using this, \eqref{convergence:theta_zero_max_min}, and condition (b), we obtain
\[
\|\theta_k^*-\theta_{N,j}^0\|
\geq \|\theta_k^*-\theta_\ell^*\|
     -\|\theta_\ell^*-\theta_{N,j}^0\|
\geq d^*-C\left(
\frac{\overline\delta_N^2|\cP|}{\min_{k\in[K]}N_k}
\right)^{1/2}
>\frac{c'}2
\]
eventually, which contradicts \eqref{convergence:theta_zero_max_min}. Therefore $K_N\geq K$, and hence $K_N=K$. This discussion also implies that there exists a permutation $\sigma_N:[K]\to[K]$ such that
\[
\max_{k\in[K]}\|\theta_k^*-\theta_{N,\sigma_N(k)}^0\|^2\to0.
\]
The conclusion of this lemma is an immediate consequence of this convergence.
\end{proof}

\noindent\begin{proof}[Proof of Lemma \ref{lem:minimizer_characterize}]
Take any global minimizer $(\theta_N^0,\gamma_N^0)$. Without loss of generality, take $\sigma_N(k)=k$, where $\sigma_N$ is the permutation satisfying $\max_{k\in[K]}\|\theta_k^*-\theta_{N,\sigma_N(k)}^0\|\to0$ in the proof of Lemma \ref{lem:minimizer_consistency}. By the optimality of $\gamma_N^0$,
\[
 k_i^0\in\argmin_{j\in[K]}\overline Q_i(j),
 \qquad
 \overline Q_i(j)\coloneqq (\beta_i^0-\theta_{N,j}^0)^{\prime}E[x_{i1}x_{i1}^{\prime}]
 (\beta_i^0-\theta_{N,j}^0).
\]
For $i\in G_k$, condition (c) and \eqref{convergence:theta_zero_max_min} imply
\[
 \overline Q_i(k)
 = (\theta_k^*-\theta_{N,k}^0)^{\prime}E[x_{i1}x_{i1}^{\prime}]
   (\theta_k^*-\theta_{N,k}^0)
 \to0,
\]
whereas, for $\ell\neq k$,
\[
\overline Q_i(\ell)
\geq c_0\{\|\theta_k^*-\theta_\ell^*\|
          -\|\theta_\ell^*-\theta_{N,\ell}^0\|\}^2
>c
\]
for some $c>0$ and all sufficiently large $N$. Therefore $k_i^0=k$ for all $i\in G_k$ eventually.

Let $F_k\coloneqq \{i\in\cP:k_i^0=k\}$. Conditional on $\gamma_N^0$, completing the square gives
\[
\overline Q(\theta,\gamma_N^0)
=
\frac1N\sum_{k=1}^K
(\theta_k-\widetilde\theta_{N,k})^{\prime}
\left(\sum_{i\in G_k\cup F_k}E[x_{i1}x_{i1}^{\prime}]\right)
(\theta_k-\widetilde\theta_{N,k})+C_N,
\]
where $C_N$ does not depend on $\theta$ and
\[
\widetilde\theta_{N,k}
\coloneqq 
\left(\sum_{i\in G_k\cup F_k}E[x_{i1}x_{i1}^{\prime}]\right)^{-1}
\left\{
\left(\sum_{i\in G_k}E[x_{i1}x_{i1}^{\prime}]\right)\theta_k^*
+\sum_{i\in F_k}E[x_{i1}x_{i1}^{\prime}]\beta_i^0
\right\}.
\]
By condition (c),
\[
\|\widetilde\theta_{N,k}-\theta_k^*\|
\leq C\overline\delta_N\frac{|F_k|}{N_k}
\leq C\overline\delta_Na_N^2\to0,
\]
where the last convergence follows from condition (d) and the fact that $\overline{\delta}_N\geq d^*/2>0$ by condition (b). Hence condition (e) implies that $\widetilde\theta_{N,k}\in\Theta$ for all $k$ and all sufficiently large $N$. It follows that
\begin{align}
\theta_{N,k}^0
=\widetilde\theta_{N,k}
=
\left(\sum_{i\in G_k\cup F_k}E[x_{i1}x_{i1}^{\prime}]\right)^{-1}
\left\{
\left(\sum_{i\in G_k}E[x_{i1}x_{i1}^{\prime}]\right)\theta_k^*
+\sum_{i\in F_k}E[x_{i1}x_{i1}^{\prime}]\beta_i^0
\right\},
\label{eqn:minimizer_solution}
\end{align}
and
\begin{align}
\max_{k\in[K]}\|\theta_{N,k}^0-\theta_k^*\|
=O(\overline\delta_Na_N^2).
\label{eqn:order_minimizer_latent_convergence}
\end{align}

Next, take $i\in\cP_k$. For any $j\in[K]$,
\begin{align}
\overline Q_i(j)
&=Q_i(\theta_j^*)
+2(\beta_i^0-\theta_j^*)^{\prime}E[x_{i1}x_{i1}^{\prime}]
  (\theta_j^*-\theta_{N,j}^0)\\
&\quad
+(\theta_j^*-\theta_{N,j}^0)^{\prime}E[x_{i1}x_{i1}^{\prime}]
 (\theta_j^*-\theta_{N,j}^0).
\end{align}
Noting that for any $k\neq\ell$ and $i$,
\begin{align}
    0<c'< \|\theta_k^*-\theta_\ell^*\|\leq \|\theta_k^*-\beta_i^0\| + \|\beta_i^0-\theta_{\ell}^*\| \leq 2\overline{\delta}_N,
\end{align}
by condition (b) and that hence $a_N\to0$ by condition (d), we obtain, in view of condition (c) and \eqref{eqn:order_minimizer_latent_convergence},
\[
\left|\overline Q_i(j)-Q_i(\theta_j^*)\right|
=O\!\left(\overline\delta_N^2a_N^2\right),
\]
uniformly over $i\in\cP$ and $j\in[K]$. Therefore, for $\ell\neq k$,
\[
\overline Q_i(\ell)-\overline Q_i(k)
\geq Q_i(\theta_\ell^*)-Q_i(\theta_k^*)
-O\!\left(\overline\delta_N^2a_N^2\right)
\geq m_N-O\!\left(\overline\delta_N^2a_N^2\right)>0
\]
for all sufficiently large $N$ by condition (g). Hence $k_i^0=k$ for all $i\in\cP_k$ eventually.

Thus $F_k=\cP_k$ for every $k$, and \eqref{eqn:minimizer_solution} gives
\[
\theta_{N,k}^0
=
\left(\sum_{i\in G_k\cup \cP_k}E[x_{i1}x_{i1}^{\prime}]\right)^{-1}
\left\{
\left(\sum_{i\in G_k}E[x_{i1}x_{i1}^{\prime}]\right)\theta_k^*
+\sum_{i\in\cP_k}E[x_{i1}x_{i1}^{\prime}]\beta_i^0
\right\},
\]
while \eqref{eqn:order_minimizer_latent_convergence} and condition (d) imply $\theta_{N,k}^0\to\theta_k^*$. Since the global minimizer was arbitrary, it is unique up to group relabeling for sufficiently large $N$.
\end{proof}

\noindent\begin{proof}[Proof of Lemma \ref{lem:pseudo_true_consistency}]
    First, we decompose $\overline{Q}(\btheta,\gamma_N^0)$ as
    \begin{align}
        \overline{Q}(\btheta,\gamma_N^0)
        &= \sum_{k=1}^K\frac{1}{N}\sum_{i:k_i^0=k}\left(\beta_i^0-\theta_k\right)'E\left[x_{i1}x_{i1}'\right]\left(\beta_i^0-\theta_k\right) \\
        &=\sum_{k=1}^K\frac{1}{N}\left\{\theta_k'\sum_{i:k_i^0=k}E\left[x_{i1}x_{i1}'\right]\theta_k - 2\sum_{i:k_i^0=k}\beta_i^{0'}E\left[x_{i1}x_{i1}'\right]\theta_k\right\} +\frac{1}{N}\sum_{i=1}^N\beta_i^{0'}E\left[x_{i1}x_{i1}'\right]\beta_i^0.
    \end{align}
    We would like to derive the closed-form expression of $\btheta_N^0=\argmin_{\btheta\in\Theta^K}\overline{Q}(\btheta,\gamma_N^0)=\argmin_{\btheta\in\Theta^K}R(\btheta)$, where
    \begin{align}
        R(\btheta) 
        &\coloneqq \sum_{k=1}^K\frac{1}{N}\left\{\theta_k'\sum_{i:k_i^0=k}E\left[x_{i1}x_{i1}'\right]\theta_k - 2\sum_{i:k_i^0=k}\beta_i^{0'}E\left[x_{i1}x_{i1}'\right]\theta_k\right\} \\
        &= \sum_{k=1}^K\left\{\theta_k'\left(\frac{1}{N}\sum_{i:k_i^0=k}E\left[x_{i1}x_{i1}'\right]\right)\theta_k \right.\\
        &\left. \hspace{2cm} - 2\left(\theta_k^{0'}\frac{1}{N}\sum_{i\in G_k(0)}E\left[x_{i1}x_{i1}'\right] + \frac{1}{N}\sum_{i\in G_k(1)}\beta_i^{0'}E\left[x_{i1}x_{i1}'\right]\right)\theta_k\right\} \\
        &=\sum_{k=1}^K\left\{\theta_k- A_k^{-1}\left(\frac{1}{N}\sum_{i\in G_k(0)}E\left[x_{i1}x_{i1}'\right]\theta_k^0 + \frac{1}{N}\sum_{i\in G_k(1)}E\left[x_{i1}x_{i1}'\right]\beta_i^0\right)\right\}'A_k \\
        & \hspace{2cm} \times \left\{\theta_k- A_k^{-1}\left(\frac{1}{N}\sum_{i\in G_k(0)}E\left[x_{i1}x_{i1}'\right]\theta_k^0 + \frac{1}{N}\sum_{i\in G_k(1)}E\left[x_{i1}x_{i1}'\right]\beta_i^0\right)\right\} \\
        &\qquad + \sum_{k=1}^K B_k,
    \end{align}
    where $B_k$ are independent of $\theta_k$. Because
    \begin{align}
        &\theta_k^0 - A_k^{-1}\left(\frac{1}{N}\sum_{i\in G_k(0)}E\left[x_{i1}x_{i1}'\right]\theta_k^0 + \frac{1}{N}\sum_{i\in G_k(1)}E\left[x_{i1}x_{i1}'\right]\beta_i^0\right) \\
        &=A_k^{-1}\frac{1}{N}\sum_{i\in G_k(1)}E\left[x_{i1}x_{i1}'\right]\left(\theta_k^0-\beta_i^0\right) \\
        &=O\left(\frac{|G(1)|}{N}\right) \\
        &=o(1)
    \end{align}
    by Assumptions \ref{asm:groupsize} and \ref{asm:asym}(a), (b), (f), (g), $A_k^{-1}(N^{-1}\sum_{i\in G_k(0)}E[x_{i1}x_{i1}']\theta_k^0 + N^{-1}\sum_{i\in G_k(1)}E[x_{i1}x_{i1}']\beta_i^0)\in \Theta$ eventually by Assumption \ref{asm:asym}(a). Because $A_k$ is positive definite by Assumptions \ref{asm:asym}(f) and (g), $\btheta_N^0=\argmin_{\btheta\in\Theta^K}R(\btheta)$ satisfies $\theta_{N,k}^0=A_k^{-1}(N^{-1}\sum_{i\in G_k(0)}E[x_{i1}x_{i1}']\theta_k^0 + N^{-1}\sum_{i\in G_k(1)}E[x_{i1}x_{i1}']\beta_i^0)$ for all $k\in[K]$ after relabeling. In view of Assumptions \ref{asm:groupsize} and \ref{asm:asym}(a)--(b), a straightforward calculation shows $\theta_k^0-\theta_{N,k}^0= O((|G(1)|)/N)\to0$. This completes the proof.
\end{proof}

For $(\btheta,\gamma_N)\in\Theta^{K}\times[K]^N$, where $\gamma_N = (k_1,\ldots,k_N)$, define 
\begin{align}
    \underline{Q}\left(\btheta,\gamma_N\right) \coloneqq \frac{1}{NT}\sum_{i=1}^N\sum_{t=1}^T\left\{x_{it}'\left(\beta_i^0 - \theta_{k_i}\right)\right\}^2,
\end{align}
and
\begin{align}
    \widetilde{Q}(\btheta,\gamma_N)&\coloneqq \underline{Q}(\btheta,\gamma_N) + \frac{1}{NT}\sum_{i=1}^N\sum_{t=1}^T\varepsilon_{it}^2.
\end{align}

\begin{lem}
    Suppose that Assumptions \ref{asm:linear_projection}, \ref{asm:unique_min}, \ref{asm:asym}(a), and \ref{asm:asym}(e) hold. Then, $\widetilde{Q}(\btheta_N^0,\gamma_N^0)\leq \widetilde{Q}(\widehat{\btheta}, \widehat{\gamma}_N) + o_p(1)$.
    \label{lem:qundebar_inf}
\end{lem}

\noindent\begin{proof}
    Note that
    \begin{align}
        \underline{Q}(\btheta,\gamma_N) 
        &= \overline{Q}(\btheta,\gamma_N) + N^{-1}\sum_{i=1}^N(\beta_i^0-\theta_{k_i})'T^{-1}\sum_{t=1}^T(x_{it}x_{it}' - E[x_{it}x_{it}'])(\beta_i^0-\theta_{k_i}) \\
        &= \overline{Q}(\btheta,\gamma_N) + o_p(1)
        \label{decompose:Qbars}
    \end{align}
    by Assumptions \ref{asm:asym}(a) and (e), where the $o_p(1)$ term is uniform in $(\btheta,\gamma_N)\in\Theta^K \times [K]^N$. Let $\Delta_{NT}\coloneqq \sup_{\btheta,\gamma_N}|\underline{Q}(\btheta,\gamma_N) - \overline{Q}(\btheta,\gamma_N)|=o_p(1)$. Noting that $(\btheta,\gamma_N)=(\btheta_N^0,\gamma_N^0)$ minimizes $\overline{Q}$ by Assumption \ref{asm:unique_min}, we obtain
    \begin{align}
        \underline{Q}\left(\btheta_N^0,\gamma_N^0\right) 
        &\leq \overline{Q}\left(\btheta_N^0,\gamma_N^0\right) + \Delta_{NT} \\
        &\leq \overline{Q}\left(\widehat{\btheta},\widehat{\gamma}_N\right) + \Delta_{NT} \\
        &\leq \underline{Q}\left(\widehat{\btheta},\widehat{\gamma}_N\right) + 2\Delta_{NT}.
    \end{align}
    This implies $\widetilde{Q}(\btheta_N^0,\gamma_N^0) \leq \widetilde{Q}(\widehat{\btheta},\widehat{\gamma}_N) + o_p(1)$, completing the proof.
\end{proof}

\begin{lem}
    Suppose that Assumptions \ref{asm:linear_projection}, \ref{asm:asym}(a) and \ref{asm:asym}(c) hold. Then we have
    \begin{align}
        \sup_{(\btheta,\gamma_N)}\left|\widehat{Q}(\btheta,\gamma_N) - \widetilde{Q}(\btheta,\gamma_N)\right| = o_p(1).
    \end{align}
    \label{lem:Qhat_Qtilde}
\end{lem}

\noindent\begin{proof}
    Since $\widehat{Q}(\btheta,\gamma_N) - \widetilde{Q}(\btheta,\gamma_N)= 2(NT)^{-1}\sum_{i=1}^N\sum_{t=1}^T\varepsilon_{it}x_{it}'(\beta_i^0-\theta_{k_i})$, applying the Cauchy-Schwarz inequality and Assumption \ref{asm:asym}(a), we have
    \begin{align}
        \sup_{(\btheta,\gamma_N)\in\Theta^{K}\times[K]^N}\left|\widehat{Q}(\btheta,\gamma_N) - \widetilde{Q}(\btheta,\gamma_N)\right|
        &\leq \sup_{(\btheta,\gamma_N)\in\Theta^{K}\times[K]^N} \frac{2}{N}\sum_{i=1}^N\left\|\beta_i^0-\theta_{k_i}\right\|\left\|\frac{1}{T}\sum_{t=1}^Tx_{it}\varepsilon_{it}\right\| \\
        & \leq C\left(\frac{1}{NT^2}\sum_{i=1}^N\sum_{t=1}^T\sum_{s=1}^Tx_{it}'x_{is}\varepsilon_{it}\varepsilon_{is}\right)^{1/2} = o_p(1),
    \end{align}
    where the last order in probability follows from Assumption \ref{asm:asym}(c) and the Markov inequality. This completes the proof.
\end{proof}

\noindent\begin{proof}[Proof of Theorem \ref{thm:consistency_vertices}]
Using $\beta_i^0-\theta_{k_i}=(\theta_{N,k_i^0}^0-\theta_{k_i})+(\beta_i^0-\theta_{N,k_i^0}^0)$ and $(a+b)^2\geq a^2/2-b^2$, we have
\begin{align*}
    \left\{x_{it}'\left(\beta_i^0-\theta_{k_i}\right)\right\}^2
    &\geq \frac12
        \left\{x_{it}'\left(\theta_{N,k_i^0}^0-\theta_{k_i}\right)\right\}^2
        -\left\{x_{it}'\left(\beta_i^0-\theta_{N,k_i^0}^0\right)\right\}^2.
\end{align*}
Hence
\begin{align}
    &\widetilde{Q}\left(\btheta,\gamma_N\right)
        -\widetilde{Q}\left(\btheta_N^0,\gamma_N^0\right)
        +2\underline{Q}\left(\btheta_N^0,\gamma_N^0\right)\notag\\
    &\geq \frac1{2NT}\sum_{i=1}^N\sum_{t=1}^T
        \left\{x_{it}'\left(\theta_{N,k_i^0}^0-\theta_{k_i}\right)\right\}^2\notag\\
    &\geq \frac12\sum_{k=1}^K\frac{N_k\left(0\right)}N
        \sum_{\widetilde{k}=1}^K
        \left(\theta_{N,k}^0-\theta_{\widetilde{k}}\right)'
        \left\{\frac1{N_k\left(0\right)}
            \sum_{i\in G_k\left(0\right)}
            1\left\{k_i=\widetilde{k}\right\}
            \frac1T\sum_{t=1}^T x_{it}x_{it}'\right\}
        \left(\theta_{N,k}^0-\theta_{\widetilde{k}}\right)\notag\\
    &\geq \frac12\sum_{k=1}^K\frac{N_k\left(0\right)}N
        \sum_{\widetilde{k}=1}^K
        \rho_{NT}\left(\gamma_N,k,\widetilde{k}\right)
        \left\|\theta_{N,k}^0-\theta_{\widetilde{k}}\right\|^2\notag\\
    &\geq \frac{\widehat{\rho}_{NT}}2
        \sum_{k=1}^K\frac{N_k\left(0\right)}N
        \min_{\widetilde{k}\in\left[K\right]}
        \left\|\theta_{N,k}^0-\theta_{\widetilde{k}}\right\|^2.
    \label{bound:Qtilde_diff_lower}
\end{align}

We note that $\underline{Q}(\btheta_N^0,\gamma_N^0)=o_p(1)$.
To see this, by Assumptions \ref{asm:linear_projection}(b),
\ref{asm:unique_min}(a), and \ref{asm:partition_units}, we have
\begin{align*}
    E\left[\underline{Q}\left(\btheta_N^0,\gamma_N^0\right)\right]
    &=\overline{Q}\left(\btheta_N^0,\gamma_N^0\right)\\
    &\leq\overline{Q}\left(\btheta^0,\gamma_N^0\right)\\
    &=\frac1N\sum_{i\in G\left(1\right)}
        E\left[\left\{x_{i1}'
            \left(\beta_i^0-\theta_{k_i^0}^0\right)\right\}^2\right]\\
    &\leq C\frac{\left|G\left(1\right)\right|}{N}
        \longrightarrow0,
\end{align*}
where the last inequality follows from
Assumptions \ref{asm:asym}(a) and (b), and the convergence follows from
Assumption \ref{asm:groupsize}.
Since $\underline{Q}(\btheta_N^0,\gamma_N^0)\geq0$, the Markov inequality
then yields $\underline{Q}(\btheta_N^0,\gamma_N^0)=o_p(1)$.

Furthermore, by Lemmas \ref{lem:qundebar_inf} and \ref{lem:Qhat_Qtilde}
and the definitions of $(\widehat{\btheta},\widehat{\gamma}_N)$ and
$\widetilde{Q}(\btheta,\gamma_N)$, we have
\begin{align*}
    0\leq\widetilde{Q}\left(\widehat{\btheta},\widehat{\gamma}_N\right)
    &=\widehat{Q}\left(\widehat{\btheta},\widehat{\gamma}_N\right)
        +o_p\left(1\right)\\
    &\leq\widehat{Q}\left(\btheta_N^0,\gamma_N^0\right)
        +o_p\left(1\right)\\
    &=\widetilde{Q}\left(\btheta_N^0,\gamma_N^0\right)
        +o_p\left(1\right)\\
    &\leq\widetilde{Q}\left(\widehat{\btheta},\widehat{\gamma}_N\right)
        +o_p\left(1\right),
\end{align*}
which implies
\begin{align}
    \widetilde{Q}\left(\widehat{\btheta},\widehat{\gamma}_N\right)
        -\widetilde{Q}\left(\btheta_N^0,\gamma_N^0\right)
        =o_p\left(1\right).
    \label{order:Qtilde_true_ols_diff}
\end{align}

Combining \eqref{bound:Qtilde_diff_lower} evaluated at
$(\btheta,\gamma_N)=(\widehat{\btheta},\widehat{\gamma}_N)$,
\eqref{order:Qtilde_true_ols_diff},
$\underline{Q}(\btheta_N^0,\gamma_N^0)=o_p(1)$, and the fact that
$\widehat{\rho}_{NT}\stackrel{p}{\to}\rho>0$ by
Assumption \ref{asm:asym}(d), we have w.p.a.1
\begin{align*}
    o_p\left(1\right)
    \geq \frac{\rho}{4}\frac{\min_kN_k\left(0\right)}{N}
        \max_{k\in\left[K\right]}
        \min_{\widetilde{k}\in\left[K\right]}
        \left\|\theta_{N,k}^0-\widehat{\theta}_{\widetilde{k}}\right\|^2,
\end{align*}
which yields
\begin{align}
    \max_{k\in\left[K\right]}\min_{\widetilde{k}\in\left[K\right]}
        \left\|\theta_{N,k}^0-\widehat{\theta}_{\widetilde{k}}\right\|^2
        &=o_p\left(1\right)
    \label{order:hausdorff}
\end{align}
by Assumption \ref{asm:asym}(g).

Define $\sigma(k)\coloneqq\argmin_{\widetilde{k}\in[K]}
\|\theta_{N,k}^0-\widehat{\theta}_{\widetilde{k}}\|^2$.
Using the triangle inequality,
we have, for all $k\neq\widetilde{k}$,
\begin{align*}
    \left\|\widehat{\theta}_{\sigma(k)}
        -\widehat{\theta}_{\sigma(\widetilde{k})}\right\|
    \geq\left\|\theta_{N,k}^0-\theta_{N,\widetilde{k}}^0\right\|
        -\left\|\widehat{\theta}_{\sigma(k)}-\theta_{N,k}^0\right\|
        -\left\|\widehat{\theta}_{\sigma(\widetilde{k})}
            -\theta_{N,\widetilde{k}}^0\right\|\geq c/2,
\end{align*}
where the last inequality holds w.p.a.1 in view of
\eqref{order:hausdorff} and the fact that
$\min_{k\neq\ell}\|\theta_{N,k}^0-\theta_{N,\ell}^0\|\geq c>0$
for sufficiently large $N$ by Assumptions \ref{asm:unique_min}(b) and (c).
This implies that $\sigma(k)\neq\sigma(\widetilde{k})$ for
$k\neq\widetilde{k}$ w.p.a.1; that is, $\sigma$ is a permutation of
$[K]$ and bijective w.p.a.1. Therefore, we can take a well-defined
inverse $\sigma^{-1}$, and for all $\widetilde{k}\in[K]$,
\begin{align*}
    \min_{k\in\left[K\right]}
        \left\|\theta_{N,k}^0-\widehat{\theta}_{\widetilde{k}}\right\|
    \leq\left\|\theta_{N,\sigma^{-1}(\widetilde{k})}^0
                    -\widehat{\theta}_{\widetilde{k}}\right\|=\min_{h\in\left[K\right]}
        \left\|\theta_{N,\sigma^{-1}(\widetilde{k})}^0
                    -\widehat{\theta}_h\right\|=o_p\left(1\right)
\end{align*}
by \eqref{order:hausdorff}. This, together with
\eqref{order:hausdorff}, implies
$d_H(\widehat{\btheta},\btheta_N^0)\stackrel{p}{\to}0$.
Finally, by Lemma \ref{lem:pseudo_true_consistency} and the triangle
inequality, we have
\begin{align*}
    d_H\left(\widehat{\btheta},\btheta^0\right)
    \leq d_H\left(\widehat{\btheta},\btheta_N^0\right)
        +d_H\left(\btheta_N^0,\btheta^0\right)=o_p\left(1\right).
\end{align*}
This completes the proof.
\end{proof}

In what follows, we take $\sigma(k)=k$ by relabeling the groups, which yields $\|\widehat{\theta}_k-\theta_k^0\|\stackrel{p}{\to}0$ for all $k\in[K]$.

Define
\begin{align}
    \mathcal E_{NT}
    &\coloneqq\left\{\max_{1\leq i\leq N}
       \left\|\widehat M_{iT}-E[x_{i1}x_{i1}^{\prime}]\right\|\leq\min\left\{c_0/2,1\right\}\right\},
       \label{eqn:add_gram_event}\\
       \intertext{and}
    \psi_{iT}&\coloneqq\frac1T\sum_{t=1}^T x_{it}\varepsilon_{it},
\end{align}
where $c_0$ is the constant in Assumption~\ref{asm:asym}(f).

\begin{lem}\label{lem:add_sample_bounds}
Suppose that Assumptions~\ref{asm:linear_projection}(b) and
\ref{asm:asym}(b), (e), (f) hold. 
Then $P(\mathcal E_{NT})\to1$, and on $\mathcal E_{NT}$,
\begin{align}
    \frac{c_0}{2}\left\|v\right\|^2
       \leq v'\widehat M_{iT}v\leq C\left\|v\right\|^2
       \qquad \left(v\in\mathbb R^p,\ i\in\left[N\right]\right),
       \label{ineq:add_uniform_gram_bounds}
\end{align}
and
\begin{align}
    \left\|\widetilde\beta_i-\beta_i^0\right\|_{\widehat M_{iT}}^2
       &\leq\frac2{c_0}\left\|\psi_{iT}\right\|^2.
       \label{ineq:add_ols_score_bound}
\end{align}
\end{lem}

\noindent\begin{proof}[Proof of Lemma~\ref{lem:add_sample_bounds}]
Assumption~\ref{asm:asym}(e) gives $P(\mathcal E_{NT})\to1$.
By Assumption~\ref{asm:asym}(b) and stationarity,
\begin{align}
    \left\|E[x_{i1}x_{i1}^{\prime}]\right\|
    &\leq E\left[\left\|x_{i1}\right\|^2\right]
     \leq\left\{E\left[\left\|x_{i1}\right\|^4\right]\right\}^{1/2}\leq C.
\end{align}
On $\mathcal E_{NT}$, for every $v\in\mathbb R^p$ and every $i$,
\begin{align}
    v'\widehat M_{iT}v
    &\geq v'E[x_{i1}x_{i1}^{\prime}]v-\left\|\widehat M_{iT}-E[x_{i1}x_{i1}^{\prime}]\right\|\left\|v\right\|^2
       \geq\frac{c_0}{2}\left\|v\right\|^2,\\
    v'\widehat M_{iT}v
    &\leq\left\{\left\|E[x_{i1}x_{i1}^{\prime}]\right\|+\left\|\widehat M_{iT}-E[x_{i1}x_{i1}^{\prime}]\right\|\right\}\left\|v\right\|^2
       \leq C\left\|v\right\|^2.
\end{align}
This proves \eqref{ineq:add_uniform_gram_bounds}.
Since $\widetilde\beta_i-\beta_i^0=\widehat M_{iT}^{-1}\psi_{iT}$, we have
\begin{align}
    \left\|\widetilde\beta_i-\beta_i^0\right\|_{\widehat M_{iT}}^2
    &=\psi_{iT}'\widehat M_{iT}^{-1}\psi_{iT}
      \leq\frac2{c_0}\left\|\psi_{iT}\right\|^2
\end{align}
on $\mathcal E_{NT}$, which proves \eqref{ineq:add_ols_score_bound}.
\end{proof}

\noindent\begin{proof}[Proof of Theorem \ref{thm:consitency_weight}]
    \noindent(i) By Assumptions \ref{asm:linear_projection}, \ref{asm:asym}(e), and $\widehat{\theta}_k\stackrel{p}{\to}\theta_k^0$ for all $k\in[K]$ (by Theorem \ref{thm:consistency_vertices}), $\widehat{L}_i(w)$ has the following probability limit:
    \begin{align}
        \widehat{L}_i(w)
        &=\frac{1}{T}\sum_{t=1}^T\left\{\sum_{k=1}^Kw_{k}\left(y_{it}-x_{it}'\widehat{\theta}_k\right)\right\}^2 \\
        &=\frac{1}{T}\sum_{t=1}^T\left\{y_{it}-x_{it}'\sum_{k=1}^Kw_k\theta_k^0 - x_{it}'\sum_{k=1}^Kw_k\left(\widehat{\theta}_k - \theta_k^0\right)\right\}^2 \\
        &=\frac{1}{T}\sum_{t=1}^T\left\{x_{it}'\left(\beta_i^0-\btheta^0w\right) + \varepsilon_{it} - x_{it}'\left(\widehat{\btheta}-\btheta^0\right)w\right\}^2 \\
        &=\left(\beta_i^0-\btheta^0w\right)' \frac{1}{T}\sum_{t=1}^Tx_{it}x_{it}'\left(\beta_i^0-\btheta^0w\right) + \frac{1}{T}\sum_{t=1}^T\varepsilon_{it}^2 \\
        &\qquad + w'\left(\widehat{\btheta}-\btheta^0\right)'\frac{1}{T}\sum_{t=1}^Tx_{it}x_{it}'\left(\widehat{\btheta}-\btheta^0\right)w \\
        &\qquad +2\left(\beta_i^0-\btheta^0w\right)' \frac{1}{T}\sum_{t=1}^Tx_{it}\varepsilon_{it} - 2\left(\beta_i^0-\btheta^0w\right)' \frac{1}{T}\sum_{t=1}^Tx_{it}x_{it}'\left(\widehat{\btheta}-\btheta^0\right)w \\
        &\qquad -2w'\left(\widehat{\btheta}-\btheta^0\right)'\frac{1}{T}\sum_{t=1}^Tx_{it}\varepsilon_{it} \\
        &\stackrel{p}{\to}\overline{L}_i(w) + \sigma_i^2.
        \label{def:L_i}
    \end{align}
     The probability limit is uniquely minimized at $w=w_i^0$ by its definition and Assumption \ref{asm:linear_eqn_solution}(a). Let us argue that this convergence is uniform over $\Delta^{K-1}$. To do this, we check the conditions of Corollary 2.2 of \citet{neweyUniformConvergenceProbability1991}. The first condition holds since $\Delta^{K-1}$ is compact. The second condition is verified in \eqref{def:L_i}. To establish the third condition, we apply the mean value theorem. Recall from Section \ref{subsec:est_weight} that $\widehat{L}_i(w) =w'\widehat{\Sigma}_iw$. For any $w,\widetilde{w}\in \Delta^{K-1}$, there is a $\overline{w}\in\Delta^{K-1}$ such that
    \begin{align}
        \left|\widehat{L}_i(w) - \widehat{L}_i(\widetilde{w})\right| 
        &= \left|2\widehat{\Sigma}_i'\overline{w}\cdot\left(w-\widetilde{w}\right)\right| \\
        &\leq B_{NT}\left\|w-\widetilde{w}\right\|,
    \end{align}
    where the term $B_{NT}\coloneqq C\|\widehat{\Sigma}_i\|$ is independent of $(w,\widetilde{w})$ and $O_p(1)$. Finally, $\overline{L}_i(w) + \sigma_i^2$ is independent of $(N,T)$ and uniformly continuous on $\Delta^{K-1}$, rendering itself equicontinuous. Now that the conditions of Corollary 2.2 of \citet{neweyUniformConvergenceProbability1991} are verified, we deduce $\widehat{L}_i(w)\stackrel{p}{\to}\overline{L}_i(w) + \sigma_i^2$ uniformly over $\Delta^{K-1}$. Because $\overline{L}_i(w) + \sigma_i^2$ is uniquely minimized at $w=w_i^0$, $\Delta^{K-1}$ is compact, and $\overline{L}_i(w) + \sigma_i^2$ is continuous, we can apply Theorem 2.1 of \citet{neweyChapter36Large1994} to obtain $\widehat{w}_i\stackrel{p}{\to}w_i^0$.

    \noindent(ii) By Assumption~\ref{asm:asym}(a),
$\|\delta_i\|\leq\|\beta_i^0\|+\max_k\|\theta_k^0\|\leq C$.
Thus Assumption~\ref{asm:groupsize} gives
\begin{align}
    \frac{\left|G\left(1\right)\right|}{N}\longrightarrow0,
    \qquad
    \frac1N\sum_{i\in G\left(1\right)}\left\|\delta_i\right\|
    \leq C\frac{\left|G\left(1\right)\right|}{N}\longrightarrow0.
    \label{order:add_deviation_negligibility}
\end{align}
For the score $\psi_{iT}$, we have
\begin{align}
    E\left[\frac1N\sum_{i=1}^N\left\|\psi_{iT}\right\|^2\right]
    =\frac1{NT^2}\sum_{i=1}^N
        \sum_{t=1}^T\sum_{s=1}^T
        E\left[x_{it}'x_{is}\varepsilon_{it}\varepsilon_{is}\right]\leq\frac CT
\end{align}
by Assumption~\ref{asm:asym}(c). Then, the Markov inequality and the
Cauchy--Schwarz inequality yield
\begin{align}
    \frac1N\sum_{i=1}^N\left\|\psi_{iT}\right\|^2=O_p\left(T^{-1}\right), \qquad \frac1N\sum_{i=1}^N\left\|\psi_{iT}\right\|
       =O_p\left(T^{-1/2}\right).
       \label{order:score_sum}
\end{align}
For $i\in G(0)$, on $\mathcal E_{NT}$,
\eqref{eqn:add_slope_projection} and \eqref{ineq:add_uniform_gram_bounds}
give
\begin{align}
    \sqrt{\frac{c_0}{2}}\left\|\widehat{\beta}_i-\beta_i^0\right\|\leq\left\|\widehat\beta_i-\beta_i^0\right\|_{\widehat M_{iT}}
    &\leq\left\|\widehat\beta_i-\widetilde\beta_i\right\|_{\widehat M_{iT}}
          +\left\|\widetilde\beta_i-\beta_i^0\right\|_{\widehat M_{iT}}\\
    &\leq\left\|\widehat{\btheta}w_i^0-\widetilde\beta_i\right\|_{\widehat M_{iT}}
          +\left\|\widetilde\beta_i-\beta_i^0\right\|_{\widehat M_{iT}}\\
    &\leq\left\|\left(\widehat{\btheta}-\btheta^0\right)w_i^0\right\|_{\widehat M_{iT}}
          +2\left\|\widetilde\beta_i-\beta_i^0\right\|_{\widehat M_{iT}} \\
    &\leq C\left\|\widehat{\btheta}-\btheta^0\right\|
          +2\left\|\widetilde\beta_i-\beta_i^0\right\|_{\widehat M_{iT}}
\end{align}
where the last inequality follows from $\|w_i^0\|\leq1$ and
\eqref{ineq:add_uniform_gram_bounds}. This and
\eqref{ineq:add_ols_score_bound} imply, uniformly over
$i\in G(0)$,
\begin{align}
    \left\|\widehat\beta_i-\beta_i^0\right\|
    \leq C\left\{\left\|\widehat{\btheta}-\btheta^0\right\|+\left\|\psi_{iT}\right\|\right\}
    \quad\text{on }\mathcal E_{NT}.
    \label{ineq:add_uniform_slope_bound}
\end{align}

Since $p\geq K-1$, Assumption~\ref{asm:linear_eqn_solution}(a) implies
that $A_K(\btheta^0)'A_K(\btheta^0)$ is positive definite. For any
$v\in\mathbb R^K$ with $\sum_{k=1}^Kv_k=0$, write $v_{-K}$ to denote the $(K-1)\times1$ vector obtained by deleting the $K$-th element of $v$. Because $v_K=-\sum_{k=1}^{K-1}v_k$, we obtain
\begin{align}
    \left\|v\right\|^2
       &=\left\|v_{-K}\right\|^2+\left(\sum_{k=1}^{K-1}v_k\right)^2
         \leq K\left\|v_{-K}\right\|^2,\\
    \intertext{which, jointly with $\btheta^0v=\sum_{k=1}^{K-1}\left(\theta_k^0-\theta_K^0\right)v_k=A_K\left(\btheta^0\right)v_{-K}$, yields}
    \left\|\btheta^0v\right\|^2
       &=v_{-K}'A_K\left(\btheta^0\right)'A_K\left(\btheta^0\right)v_{-K}\\
       &\geq\frac{\lambda_{\min}
          \left\{A_K\left(\btheta^0\right)'A_K\left(\btheta^0\right)\right\}}{K}\left\|v\right\|^2.
    \label{ineq:add_affine_lower_bound}
\end{align}
For $i\in G(0)$, using this inequality with
$v=\widehat w_i-w_i^0$ and
$\btheta^0(\widehat w_i-w_i^0)=\widehat\beta_i-\beta_i^0-(\widehat{\btheta}-\btheta^0)\widehat w_i$,
we get
\begin{align}
    \left\|\widehat w_i-w_i^0\right\|
       &\leq C\left\|\btheta^0\left(\widehat w_i-w_i^0\right)\right\|\\
       &\leq C\left\{\left\|\widehat\beta_i-\beta_i^0\right\|
                    +\left\|\widehat{\btheta}-\btheta^0\right\|\right\},
\end{align}
where the last inequality follows from $\|\widehat w_i\|\leq1$.
Combining this with \eqref{ineq:add_uniform_slope_bound} also gives the
uniform deterministic estimate
\begin{align}
    \left\|\widehat w_i-w_i^0\right\|
       \leq C\left\{\left\|\widehat{\btheta}-\btheta^0\right\|+\left\|\psi_{iT}\right\|\right\}
       \quad\text{on }\mathcal E_{NT}.
    \label{ineq:add_uniform_weight_bound}
\end{align}

For $i\in G(1)$, the simplex restriction gives
$\|\widehat w_i-w_i^0\|^2\leq2$. Using this together with
\eqref{ineq:add_uniform_weight_bound}, on $\mathcal E_{NT}$ we obtain
\begin{align}
    \frac1N\sum_{i=1}^N\left\|\widehat w_i-w_i^0\right\|^2
    &\leq C\left\{\left\|\widehat{\btheta}-\btheta^0\right\|^2
                   +\frac1N\sum_{i=1}^N\left\|\psi_{iT}\right\|^2
                   +\frac{\left|G\left(1\right)\right|}{N}\right\}
       =o_p\left(1\right),
    \label{order:add_average_weight_consistency}\\
    \intertext{by Theorem \ref{thm:consistency_vertices}, \eqref{order:add_deviation_negligibility}, and \eqref{order:score_sum}, and hence}
    \frac1N\sum_{i=1}^N\left\|\widehat w_i-w_i^0\right\|
    &\leq\left(\frac1N\sum_{i=1}^N\left\|\widehat w_i-w_i^0\right\|^2\right)^{1/2}
       =o_p\left(1\right).
       \label{order:average_error_what}
\end{align}
\end{proof}

\noindent\begin{proof}[Proof of Theorem \ref{thm:consitency_weight_2}]
    \noindent(i) We analyze the behavior of $\widehat{L}_i(\widehat{w}_h)$ for each $h\in[H]$, where $\widehat{w}_h$ and $H$ are defined in Section \ref{subsec:est_weight}. Note that $\Delta_{0,i}^{K-1}$ is nonempty for each $i$ by \eqref{eqn:add_sparse_hull}.

    First consider the minimization problem $\min_{w\in\Delta_{0,h}^{K-1}}\widehat{L}_i(w)$ for $h\in[H]$ such that $\Delta_{0,h}^{K-1}\cap \Delta_{0,i}^{K-1}=\varnothing$. As in the proof of Theorem \ref{thm:consitency_weight}, we have
    \begin{align}
        \widehat{L}_i(w) = \overline L_i(w) + \sigma_i^2 + o_p(1),
        \label{eqn:Lhat_convergence}
    \end{align}
    where the $o_p(1)$ term, uniform in $w$, follows from Theorem \ref{thm:consistency_vertices} and the assumed condition. For any $w_i\in\Delta_{0,i}^{K-1}$, compactness of $\Delta_{0,h}^{K-1}$ and continuity of $\overline L_i(w)$ imply that there exists some $\epsilon_h>0$ such that
    \begin{align}
        \inf_{w\in\Delta_{0,h}^{K-1}}\overline L_i(w) \geq
        \overline L_i(w_i) + \epsilon_h = \delta_i'E\left[x_{i1}x_{i1}'\right]\delta_i+\epsilon_h.
    \end{align}
    Then uniform approximation \eqref{eqn:Lhat_convergence} gives, for some $\epsilon_h'>0$, $\widehat{L}_i(\widehat{w}_h) \geq \delta_i'E[x_{i1}x_{i1}']\delta_i+\epsilon_h'+\sigma_i^2$ w.p.a.1.

    Next consider $\min_{w\in\Delta_{0,h}^{K-1}}\widehat{L}_i(w)$ for $h\in[H]$ such that some $w_i\in\Delta_{0,i}^{K-1}$ satisfies $w_i\in\Delta_{0,h}^{K-1}$. Such a $w_i$ is unique on $\Delta_{0,h}^{K-1}$ by Assumption \ref{asm:linear_eqn_solution}(b). Then, the same argument as used in the proof of Theorem \ref{thm:consitency_weight} shows that $\widehat{w}_h\stackrel{p}{\to}w_i$ and hence $\widehat{L}_i(\widehat{w}_h) \stackrel{p}{\to} \delta_i'E[x_{i1}x_{i1}']\delta_i+\sigma_i^2$.

    Put together, the above arguments and the fact that $H$ is finite show that w.p.a.1, $\widehat{L}_i(\widehat{w}_h)$ is minimized at some $h$ considered in the latter case. That is, $\mathrm{dist}(\widehat{w}_i,\Delta_{0,i}^{K-1})\stackrel{p}{\to}0$.

    \noindent(ii) 
First, we bound the distance between an arbitrary weight in $\Delta_0^{K-1}$ and the set of weights representing an
exact member's slope.
For $i\in G_k(0)$,
$\Delta_{0,i}^{K-1}
=\{v\in\Delta_0^{K-1}:\btheta^0v=\theta_k^0\}$,
so this set is the same for all exact members of group $k$.
Recall that $\Delta_0^{K-1}=\bigcup_{h=1}^H\Delta_{0,h}^{K-1}$, and fix $k$ and $h$. If
$\Delta_{0,h}^{K-1}\cap\Delta_{0,i}^{K-1}$ is nonempty,
it contains a unique weight $v$ by
Assumption~\ref{asm:linear_eqn_solution}(b).
The same affine independence gives, for every
$w\in\Delta_{0,h}^{K-1}$,
\begin{align*}
    \mathrm{dist}(w,\Delta_{0,i}^{K-1})
       \leq\|w-v\|
       \leq C_h\|\btheta^0(w-v)\|
       =C_h\|\btheta^0w-\theta_k^0\|,
\end{align*}
where the second inequality follows by the same argument as used in the proof of Theorem \ref{thm:consitency_weight}(ii). If the intersection is empty, compactness implies
$\min_{w\in\Delta_{0,h}^{K-1}} \|\btheta^0w-\theta_k^0\|>0$. Together with the bound $\mathrm{dist}(w,\Delta_{0,i}^{K-1})\leq\sqrt2$, this yields the same inequality with a constant depending on $(k,h)$. Since $K$ and $H$ are finite, there is a common constant $C$ such that for all $w\in\Delta_0^{K-1}$ and $\ i\in G(0)$,
\begin{align}
    \mathrm{dist}(w,\Delta_{0,i}^{K-1})
       \leq C\|\btheta^0w-\beta_i^0\|.
    \label{ineq:add_sparse_set_weight_bound}
\end{align}

Next, we apply this bound to the estimated weights.
The slope bound \eqref{ineq:add_uniform_slope_bound} holds for
$i\in G(0)$ also when $p<K-1$, because
\eqref{eqn:add_sparse_hull} implies the projection representation
\eqref{eqn:add_slope_projection}.
Using \eqref{ineq:add_sparse_set_weight_bound},
$\btheta^0\widehat w_i-\beta_i^0
=\widehat\beta_i-\beta_i^0
-(\widehat{\btheta}-\btheta^0)\widehat w_i$,
and $\|\widehat w_i\|\leq1$, we obtain on $\mathcal E_{NT}$,
\begin{align}
    \mathrm{dist}(\widehat w_i,\Delta_{0,i}^{K-1})
       &\leq C\left\{
          \|\widehat\beta_i-\beta_i^0\|
          +\|\widehat{\btheta}-\btheta^0\|\right\}\notag\\
       &\leq C\left\{
          \|\widehat{\btheta}-\btheta^0\|
          +\|\psi_{iT}\|\right\},
       \qquad i\in G(0).
    \label{ineq:add_sparse_set_weight_error}
\end{align}

Finally, we average over individuals.
For $i\in G(1)$, nonemptiness of $\Delta_{0,i}^{K-1}$ and
the simplex restriction give
$\mathrm{dist}(\widehat w_i,\Delta_{0,i}^{K-1})^2\leq2$.
Therefore, on $\mathcal E_{NT}$,
\begin{align}
    \frac1N\sum_{i=1}^N
       \mathrm{dist}(\widehat w_i,\Delta_{0,i}^{K-1})^2
       &\leq C\left\{
          \|\widehat{\btheta}-\btheta^0\|^2
          +\frac1N\sum_{i=1}^N\|\psi_{iT}\|^2
          +\frac{|G(1)|}{N}\right\}
        =o_p(1),
    \label{order:add_sparse_average_weight_distance}
\end{align}
by Theorem~\ref{thm:consistency_vertices},
Assumption~\ref{asm:groupsize}, and \eqref{order:score_sum}.
The Cauchy--Schwarz inequality also gives
\begin{align}
    \frac1N\sum_{i=1}^N
       \mathrm{dist}(\widehat w_i,\Delta_{0,i}^{K-1})
       \leq\left\{\frac1N\sum_{i=1}^N
          \mathrm{dist}(\widehat w_i,\Delta_{0,i}^{K-1})^2
          \right\}^{1/2}
       =o_p(1).
    \label{order:add_sparse_average_weight_lone}
\end{align}
Since $P(\mathcal E_{NT})\to1$, the result follows.
\end{proof}

\noindent\begin{proof}[Proof of Theorem~\ref{thm:add_update_consistency}]
For a collection $\boldsymbol w=(w_1,\ldots,w_N)$ of simplex weights, define
\begin{align}
    \mathcal J_{NT}\left(\boldsymbol w\right)
    \coloneqq\frac1{NT}\sum_{i=1}^N\sum_{t=1}^T
             z_{it}\left(w_i\right)z_{it}\left(w_i\right)'
    =\frac1N\sum_{i=1}^N
             \left(w_iw_i'\right)\otimes\widehat M_{iT}.
\end{align}
We first show that $\mathcal J_{NT}(\widehat{\boldsymbol{w}})$ is positive definite. 
For $v=(v_1',\ldots,v_K')'\in\mathbb R^{pK}$ with
$v_k\in\mathbb R^p$,
\begin{align}
    v'\mathcal J_{NT}\left(\boldsymbol w^0\right)v
    &=\frac1N\sum_{i=1}^N
       \left(\sum_{k=1}^K w_{i,k}^0v_k\right)'
       \widehat M_{iT}
       \left(\sum_{\ell=1}^K w_{i,\ell}^0v_\ell\right)\\
    &\geq\frac1N\sum_{k=1}^K\sum_{i\in G_k\left(0\right)}
             v_k'\widehat M_{iT}v_k\\
    &\geq\frac{c_0}{2}\sum_{k=1}^K\frac{N_k\left(0\right)}{N}\left\|v_k\right\|^2\\
    &\geq\frac{c_0}{2}\min_k\frac{N_k\left(0\right)}{N}\left\|v\right\|^2
       \geq c\left\|v\right\|^2
\end{align}
on $\mathcal E_{NT}$ and for all sufficiently large $N$, by \eqref{ineq:add_uniform_gram_bounds} and
Assumption~\ref{asm:asym}(g).

Using $\|A\otimes B\|=\|A\|\|B\|$, we obtain on $\mathcal E_{NT}$,
\begin{align}
    \left\|\mathcal J_{NT}\left(\widehat{\boldsymbol w}\right)
            -\mathcal J_{NT}\left(\boldsymbol w^0\right)\right\|
    &\leq\frac1N\sum_{i=1}^N
       \left\|\widehat w_i\widehat w_i'-w_i^0w_i^{0'}\right\|
       \left\|\widehat M_{iT}\right\|\\
    &\leq \frac{1}{N}\sum_{i=1}^N\left\|\widehat{w}_i-w_i^0\right\|\left(\left\|\widehat{w}_i\right\| + \left\|w_i^0\right\|\right)\left\|\widehat{M}_{iT}\right\| \\
    &\leq C\frac1N\sum_{i=1}^N\left\|\widehat w_i-w_i^0\right\|=o_p\left(1\right),
\end{align}
where the last order follows from Theorem~\ref{thm:consitency_weight}(ii).
Combining the above two inequalities, we deduce for any unit vector $v$,
\begin{align}
    v'\mathcal J_{NT}\left(\widehat{\boldsymbol w}\right)v
    \geq v'\mathcal J_{NT}\left(\boldsymbol w^0\right)v
       -\left\|\mathcal J_{NT}\left(\widehat{\boldsymbol w}\right)
                       -\mathcal J_{NT}\left(\boldsymbol w^0\right)\right\|
    \geq c-o_p\left(1\right).
\end{align}
Consequently $\mathcal J_{NT}(\widehat{\boldsymbol{w}})$ is positive definite
w.p.a.1, and
\begin{align}
    \left\|\mathcal J_{NT}\left(\widehat{\boldsymbol w}\right)^{-1}\right\|=O_p\left(1\right).
    \label{order:add_update_inverse}
\end{align}

Next, we show the consistency results. By the definition of
$\widehat{\btheta}^{(1)}$, on the event where
$\mathcal J_{NT}(\widehat{\boldsymbol w})^{-1}$ exists,
\begin{align}
    \mathrm{vec}\left(\widehat{\btheta}^{\left(1\right)}\right)
       &=\mathcal J_{NT}\left(\widehat{\boldsymbol w}\right)^{-1}
          \frac1{NT}\sum_{i=1}^N\sum_{t=1}^Tz_{it}\left(\widehat w_i\right)y_{it},\\
    \intertext{which gives}
    \mathcal J_{NT}\left(\widehat{\boldsymbol w}\right)
       \mathrm{vec}\left(\widehat{\btheta}^{\left(1\right)}\right)
       &=\frac1{NT}\sum_{i=1}^N\sum_{t=1}^Tz_{it}\left(\widehat w_i\right)y_{it}=\frac1N\sum_{i=1}^N\widehat w_i\otimes
          \left(\widehat M_{iT}\beta_i^0+\psi_{iT}\right).
\end{align}
Using this, $\beta_i^0=\btheta^0w_i^0+\delta_i$, and
$\mathcal J_{NT}(\widehat{\boldsymbol w})\mathrm{vec}(\btheta^0)
=N^{-1}\sum_{i=1}^N\widehat w_i\otimes
(\widehat M_{iT}\btheta^0\widehat w_i)$, we obtain
\begin{align}
    \mathrm{vec}\left(\widehat{\btheta}^{\left(1\right)}-\btheta^0\right)
    &=\mathcal J_{NT}\left(\widehat{\boldsymbol w}\right)^{-1}
      \left\{\frac1N\sum_{i=1}^N\widehat w_i\otimes\psi_{iT}+\frac1N\sum_{i=1}^N\widehat w_i\otimes
       \widehat M_{iT}\btheta^0\left(w_i^0-\widehat w_i\right) \right. \\
    &\hspace{4cm}\left.+\frac1N\sum_{i\in G\left(1\right)}\widehat w_i\otimes
       \widehat M_{iT}\delta_i\right\}.
\end{align}
The three vectors in braces satisfy
\begin{align}
    &\left\|\frac1N\sum_{i=1}^N\widehat w_i\otimes\psi_{iT}\right\|
       \leq\frac1N\sum_{i=1}^N\left\|\widehat w_i\right\|\left\|\psi_{iT}\right\|\leq\frac1N\sum_{i=1}^N\left\|\psi_{iT}\right\|=O_p\left(T^{-1/2}\right),\\
    &\left\|\frac1N\sum_{i=1}^N\widehat w_i\otimes
       \widehat M_{iT}\btheta^0\left(w_i^0-\widehat w_i\right)\right\|
       \leq\frac1N\sum_{i=1}^N\left\|\widehat w_i\right\|
          \left\|\widehat M_{iT}\right\|\left\|\btheta^0\right\|\left\|w_i^0-\widehat w_i\right\|\\
       &\hspace{5.3cm}\leq C\frac1N\sum_{i=1}^N\left\|w_i^0-\widehat w_i\right\|=o_p\left(1\right),\\
    &\left\|\frac1N\sum_{i\in G\left(1\right)}\widehat w_i\otimes
       \widehat M_{iT}\delta_i\right\|
       \leq C\frac1N\sum_{i\in G\left(1\right)}\left\|\delta_i\right\|=o\left(1\right)
\end{align}
on $\mathcal E_{NT}$, by \eqref{order:score_sum},
Theorem~\ref{thm:consitency_weight}(ii), and
\eqref{order:add_deviation_negligibility}, respectively.
Since $P(\mathcal E_{NT})\to1$, these bounds and
\eqref{order:add_update_inverse} prove
$\widehat{\btheta}^{(1)}\stackrel{p}{\to}\btheta^0$.

Finally, the proof of Theorem~\ref{thm:consitency_weight}(i) applies with
$\widehat{\btheta}^{(1)}$ in place of $\widehat{\btheta}$.
Thus $\widehat w_i^{(1)}\stackrel{p}{\to}w_i^0$ for each $i$, and
$\widehat\beta_i^{(1)}\stackrel{p}{\to}\btheta^0w_i^0$ follows. This completes the proof.
\end{proof}

\medskip
\noindent\begin{proof}[Proof of Theorem~\ref{thm:add_sparse_update_consistency}]
We use the same notation as in the proofs of Theorems \ref{thm:consitency_weight_2}(ii) and \ref{thm:add_update_consistency}, bearing in mind that now we assume $p<K-1$.

We first show that $\mathcal J_{NT}(\widehat{\boldsymbol w})$
is positive definite w.p.a.1.
Condition~\eqref{cond:add_sparse_extreme_vertices}, compactness, and
finiteness of $K$ imply that, for some $c>0$,
\begin{align}
    \min_{k\in\left[K\right]}
    \min_{\substack{w\in\Delta^{K-1}\\w_k=0}}
        \left\|\btheta^0w-\theta_k^0\right\|\geq c.
\end{align}
This implies that, for $w\in\Delta^{K-1}$ with $w_k<1$,
\begin{align}
    \left\|\btheta^0w-\theta_k^0\right\|
    &=\left(1-w_k\right)
        \left\|\sum_{\ell\neq k}
                  \frac{w_\ell}{1-w_k}\theta_\ell^0-\theta_k^0
        \right\|\\
    &\geq c\left(1-w_k\right).
\end{align}
Because this bound also holds when $w=e_k$, and
$\left\|w-e_k\right\|^2
 =\left(1-w_k\right)^2+\sum_{\ell\neq k}w_\ell^2
 \leq2\left(1-w_k\right)^2$, we get
\begin{align}
    \left\|w-e_k\right\|
        \leq C\left\|\btheta^0w-\theta_k^0\right\|
        \qquad\left(w\in\Delta^{K-1},\ k\in\left[K\right]\right).
\end{align}
This ensures $\Delta_{0,i}^{K-1}=\{e_k\}$ for $i\in G_k(0)$.

For each $i$, choose
\begin{align}
    w_i\in\argmin_{w\in\Delta_{0,i}^{K-1}}
                       \left\|\widehat w_i-w\right\|.
    \label{def:sparse_update_reference_weights}
\end{align}
For this choice,
$\btheta^0w_i=\beta_i^0-\delta_i$ for every $i$ and
$w_i=e_k$ for $i\in G_k(0)$. Let $\boldsymbol w=(w_1,\ldots,w_N)$, where $w_i$ are defined in \eqref{def:sparse_update_reference_weights}.
For $v=(v_1',\ldots,v_K')'\in\mathbb R^{pK}$, with
$v_k\in\mathbb R^p$, we have on $\mathcal E_{NT}$
\begin{align}
    v'\mathcal J_{NT}\left(\boldsymbol w\right)v
    &=\frac1N\sum_{i=1}^N
       \left(\sum_{k=1}^K w_{i,k}v_k\right)'
       \widehat M_{iT}
       \left(\sum_{\ell=1}^K w_{i,\ell}v_\ell\right)\\
    &\geq\frac1N\sum_{k=1}^K\sum_{i\in G_k\left(0\right)}
                  v_k'\widehat M_{iT}v_k\\
    &\geq\frac{c_0}{2}\sum_{k=1}^K
                      \frac{N_k\left(0\right)}{N}\left\|v_k\right\|^2\\
    &\geq\frac{c_0}{2}\min_{k\in\left[K\right]}
                 \frac{N_k\left(0\right)}{N}\left\|v\right\|^2
      \geq c\left\|v\right\|^2
    \label{ineq:add_sparse_reference_gram_lower}
\end{align}
for all sufficiently large $N$, by
\eqref{ineq:add_uniform_gram_bounds} and Assumption~\ref{asm:asym}(g).

Using $\|A\otimes B\|=\|A\|\|B\|$,
on $\mathcal E_{NT}$ we obtain
\begin{align}
    \left\|\mathcal J_{NT}\left(\widehat{\boldsymbol w}\right)
            -\mathcal J_{NT}\left(\boldsymbol w\right)\right\|
    &\leq\frac1N\sum_{i=1}^N
       \left\|\widehat w_i\widehat w_i'-w_iw_i'\right\|
       \left\|\widehat M_{iT}\right\|\\
    &\leq C\frac1N\sum_{i=1}^N\left\|\widehat w_i-w_i\right\|
      =o_p\left(1\right),
    \label{order:add_sparse_gram_difference}
\end{align}
where the last order follows from Theorem~\ref{thm:consitency_weight_2}(ii).
Combining \eqref{ineq:add_sparse_reference_gram_lower} and
\eqref{order:add_sparse_gram_difference}, for any unit vector $v$,
\begin{align}
    v'\mathcal J_{NT}\left(\widehat{\boldsymbol w}\right)v
    &\geq v'\mathcal J_{NT}\left(\boldsymbol w\right)v
       -\left\|\mathcal J_{NT}\left(\widehat{\boldsymbol w}\right)
                -\mathcal J_{NT}\left(\boldsymbol w\right)\right\|\\
    &\geq c-o_p\left(1\right).
\end{align}
Consequently $(NT)^{-1}\sum_{i=1}^N\sum_{t=1}^Tz_{it}\left(\widehat w_i\right)z_{it}\left(\widehat w_i\right)'$ is positive definite
w.p.a.1, and
\begin{align}
    \left\|\mathcal J_{NT}\left(\widehat{\boldsymbol w}\right)^{-1}\right\|
        =O_p\left(1\right).
    \label{order:add_sparse_update_inverse}
\end{align}

The consistency of $\widehat{\btheta}^{\left(1\right)}$ can be established following the same argument as used after \eqref{order:add_update_inverse} with $w_i$ in place of $w_i^0$, using $\beta_i^0=\btheta^0w_i+\delta_i$, Theorem~\ref{thm:consitency_weight_2}(ii), and \eqref{order:add_deviation_negligibility}.

Finally, the proof of Theorem~\ref{thm:consitency_weight_2}(i) applies with
$\widehat{\btheta}^{(1)}$ in place of $\widehat{\btheta}$. Consequently, $\mathrm{dist}(\widehat w_i^{(1)},\Delta_{0,i}^{K-1})\stackrel{p}{\to}0$ and $\widehat{\beta}_i^{(1)}\stackrel{p}{\to}\beta_i^0-\delta_i$ for each $i$. This completes the proof.
\end{proof}

\medskip
\noindent\begin{proof}[Proof of Proposition~\ref{prop:add_oracle_error}]
For any $b\in\mathcal C(\btheta^0)$ and $\tau\in[0,1]$, convexity
implies that $\widehat\beta_i^{\mathrm{or}}+
\tau(b-\widehat\beta_i^{\mathrm{or}})$ belongs to
$\mathcal C(\btheta^0)$. Optimality of the oracle estimator therefore gives
\begin{align}
    0
    &\leq
    \left\|\widetilde\beta_i-\widehat\beta_i^{\mathrm{or}}
       -\tau\left(b-\widehat\beta_i^{\mathrm{or}}\right)\right\|_{\widehat M_{iT}}^2
       -\left\|\widetilde\beta_i-\widehat\beta_i^{\mathrm{or}}\right\|_{\widehat M_{iT}}^2\\
    &=-2\tau\left(\widetilde\beta_i-\widehat\beta_i^{\mathrm{or}}\right)'
         \widehat M_{iT}\left(b-\widehat\beta_i^{\mathrm{or}}\right)
       +\tau^2\left\|b-\widehat\beta_i^{\mathrm{or}}\right\|_{\widehat M_{iT}}^2.
\end{align}
Dividing by $2\tau$ for $\tau>0$ and taking $\tau\downarrow0$ yields
\begin{align}
    \left(\widetilde\beta_i-\widehat\beta_i^{\mathrm{or}}\right)'
       \widehat M_{iT}\left(b-\widehat\beta_i^{\mathrm{or}}\right)\leq0
       \qquad\text{for every }b\in\mathcal C\left(\btheta^0\right).
    \label{ineq:add_oracle_variational}
\end{align}
Since $\beta_i^0\in\mathcal C(\btheta^0)$ by $\delta_i=0$, using $b=\beta_i^0$ in \eqref{ineq:add_oracle_variational} yields
\begin{align}
    \left\|\widetilde\beta_i-\beta_i^0\right\|_{\widehat M_{iT}}^2
    &=\left\|\widetilde\beta_i-\widehat\beta_i^{\mathrm{or}}\right\|_{\widehat M_{iT}}^2
      +\left\|\widehat\beta_i^{\mathrm{or}}-\beta_i^0\right\|_{\widehat M_{iT}}^2+2\left(\widetilde\beta_i-\widehat\beta_i^{\mathrm{or}}\right)'
             \widehat M_{iT}\left(\widehat\beta_i^{\mathrm{or}}-\beta_i^0\right)\\
    &\geq\left\|\widetilde\beta_i-\widehat\beta_i^{\mathrm{or}}\right\|_{\widehat M_{iT}}^2
      +\left\|\widehat\beta_i^{\mathrm{or}}-\beta_i^0\right\|_{\widehat M_{iT}}^2.
\end{align}
This proves \eqref{ineq:add_oracle_error}. If
$\widetilde\beta_i\notin\mathcal C(\btheta^0)$, then
$\widetilde\beta_i\neq\widehat\beta_i^{\mathrm{or}}$, and positive
definiteness gives
$\|\widetilde\beta_i-\widehat\beta_i^{\mathrm{or}}\|_{\widehat M_{iT}}^2>0$.
Subtracting this positive term proves the second bound.
\end{proof}

\medskip
\begin{lem}\label{lem:add_projection_perturbation}
Suppose that $\widehat M_{iT}$ is positive definite. Define
\begin{align}
    h_{i,NT}\coloneqq
    \max_{k\in\left[K\right]}\left\|\widehat\theta_k-\theta_k^0\right\|_{\widehat M_{iT}}.
\end{align}
Then
\begin{align}
    \left\|\widehat\beta_i-\widehat\beta_i^{\mathrm{or}}\right\|_{\widehat M_{iT}}^2
    \leq
    2h_{i,NT}\left\|\widetilde\beta_i-\widehat\beta_i^{\mathrm{or}}\right\|_{\widehat M_{iT}}
    +h_{i,NT}^2.
    \label{ineq:add_projection_perturbation}
\end{align}
\end{lem}

\noindent\begin{proof}[Proof of Lemma~\ref{lem:add_projection_perturbation}]
Choose any $\widehat w_i^{\mathrm{or}}\in\Delta^{K-1}$ such that
$\btheta^0\widehat w_i^{\mathrm{or}}=\widehat\beta_i^{\mathrm{or}}$.
For every $w\in\Delta^{K-1}$,
\begin{align}
    \left\|\left(\widehat{\btheta}-\btheta^0\right)w\right\|_{\widehat M_{iT}}
    &=\left\|\sum_{k=1}^K
         w_k\left(\widehat\theta_k-\theta_k^0\right)\right\|_{\widehat M_{iT}} \\
    &\leq\sum_{k=1}^K w_k\left\|\widehat\theta_k-\theta_k^0\right\|_{\widehat M_{iT}}\\
    &\leq h_{i,NT}\sum_{k=1}^K w_k=h_{i,NT}.
    \label{ineq:add_hull_correspondence}
\end{align}
As in the proof of Proposition~\ref{prop:add_oracle_error}, for $b\in\mathcal C(\widehat{\btheta})$ and $0<\tau\leq1$, we have
\begin{align}
    0
    &\leq
    \left\|\widetilde\beta_i-\widehat\beta_i-\tau\left(b-\widehat\beta_i\right)\right\|_{\widehat M_{iT}}^2
       -\left\|\widetilde\beta_i-\widehat\beta_i\right\|_{\widehat M_{iT}}^2\\
    &=-2\tau\left(\widetilde{\beta}_i-\widehat{\beta}_i\right)'
       \widehat{M}_{iT}\left(b-\widehat{\beta}_i\right)
       +\tau^2\left\|b-\widehat{\beta}_i\right\|_{\widehat{M}_{iT}}^2.
\end{align}
Dividing by $2\tau$ and taking $\tau\to0$ gives
\begin{align}
    \left(\widetilde\beta_i-\widehat\beta_i\right)'
        \widehat M_{iT}\left(b-\widehat\beta_i\right)\leq0.
    \label{ineq:add_feasible_variational}
\end{align}
Applying \eqref{ineq:add_oracle_variational} with
$b=\btheta^0\widehat w_i$ and
\eqref{ineq:add_feasible_variational} with
$b=\widehat{\btheta}\widehat w_i^{\mathrm{or}}$, we obtain
\begin{align}
    \left(\widetilde\beta_i-\widehat\beta_i^{\mathrm{or}}\right)'
       \widehat M_{iT}\left(\widehat\beta_i-\widehat\beta_i^{\mathrm{or}}\right)
    &=\left(\widetilde\beta_i-\widehat\beta_i^{\mathrm{or}}\right)'
       \widehat M_{iT}\left(\btheta^0\widehat w_i-\widehat\beta_i^{\mathrm{or}}\right)
       +\left(\widetilde\beta_i-\widehat\beta_i^{\mathrm{or}}\right)'
       \widehat M_{iT}\left(\widehat{\btheta}-\btheta^0\right)\widehat w_i\\
    &\leq h_{i,NT}
       \left\|\widetilde\beta_i-\widehat\beta_i^{\mathrm{or}}\right\|_{\widehat M_{iT}},
       \label{ineq:add_projection_comparison_one}\\
       \intertext{and}
    \left(\widetilde\beta_i-\widehat\beta_i\right)'
       \widehat M_{iT}\left(\widehat\beta_i^{\mathrm{or}}-\widehat\beta_i\right)
    &=\left(\widetilde\beta_i-\widehat\beta_i\right)'
       \widehat M_{iT}\left(\widehat{\btheta}\widehat w_i^{\mathrm{or}}-\widehat\beta_i\right)
       +\left(\widetilde\beta_i-\widehat\beta_i\right)'
       \widehat M_{iT}\left(\btheta^0-\widehat{\btheta}\right)\widehat w_i^{\mathrm{or}}\\
    &\leq h_{i,NT}
       \left\|\widetilde\beta_i-\widehat\beta_i\right\|_{\widehat M_{iT}},
       \label{ineq:add_projection_comparison_two}
\end{align}
respectively, where the last bounds follow from \eqref{ineq:add_hull_correspondence} and the
Cauchy--Schwarz inequality.
Summing both sides of these two inequalities then gives
\begin{align}
    \left\|\widehat\beta_i-\widehat\beta_i^{\mathrm{or}}\right\|_{\widehat M_{iT}}^2
    &\leq h_{i,NT}
       \left\{\left\|\widetilde\beta_i-\widehat\beta_i^{\mathrm{or}}\right\|_{\widehat M_{iT}}
             +\left\|\widetilde\beta_i-\widehat\beta_i\right\|_{\widehat M_{iT}}\right\}\\
    &\leq 2h_{i,NT}
       \left\|\widetilde\beta_i-\widehat\beta_i^{\mathrm{or}}\right\|_{\widehat M_{iT}}
       +h_{i,NT}^2,
\end{align}
where the last inequality follows from optimality of $\widehat\beta_i$ and
\eqref{ineq:add_hull_correspondence}, because
\begin{align}
    \left\|\widetilde\beta_i-\widehat\beta_i\right\|_{\widehat M_{iT}}
    &\leq\left\|\widetilde\beta_i-\widehat{\btheta}\widehat w_i^{\mathrm{or}}\right\|_{\widehat M_{iT}}\\
    &\leq\left\|\widetilde\beta_i-\widehat\beta_i^{\mathrm{or}}\right\|_{\widehat M_{iT}}
       +\left\|\left(\btheta^0-\widehat{\btheta}\right)\widehat w_i^{\mathrm{or}}\right\|_{\widehat M_{iT}}\\
    &\leq\left\|\widetilde\beta_i-\widehat\beta_i^{\mathrm{or}}\right\|_{\widehat M_{iT}}
       +h_{i,NT}.
\end{align}
This proves the claimed result.
\end{proof}

\medskip
\noindent\begin{proof}[Proof of Proposition~\ref{prop:add_oracle_equivalence}]
Note that the first condition in
\eqref{cond:add_oracle_equivalence} implies
$\psi_{iT}=O_p(T^{-1/2})$. On $\mathcal E_{NT}$,
\eqref{ineq:add_uniform_gram_bounds} also gives
$h_{i,NT}\leq C\|\widehat{\btheta}-\btheta^0\|$.
Since $P(\mathcal E_{NT})\to1$, combining these results with
\eqref{ineq:add_ols_score_bound} and the second condition in
\eqref{cond:add_oracle_equivalence} yields
\begin{align}
    \left\|\widetilde\beta_i-\beta_i^0\right\|_{\widehat M_{iT}}
      =O_p\left(T^{-1/2}\right),
    \qquad h_{i,NT}=o_p\left(T^{-1/2}\right).
\end{align}
By Proposition~\ref{prop:add_oracle_error}, we also have
\begin{align}
    \left\|\widetilde\beta_i-\widehat\beta_i^{\mathrm{or}}\right\|_{\widehat M_{iT}}
        &\leq\left\|\widetilde\beta_i-\beta_i^0\right\|_{\widehat M_{iT}}
          =O_p\left(T^{-1/2}\right),\\
    \left\|\widehat\beta_i^{\mathrm{or}}-\beta_i^0\right\|_{\widehat M_{iT}}
        &\leq\left\|\widetilde\beta_i-\beta_i^0\right\|_{\widehat M_{iT}}
          =O_p\left(T^{-1/2}\right).
\end{align}
Thus Lemma~\ref{lem:add_projection_perturbation} implies
\begin{align}
    \left\|\widehat\beta_i-\widehat\beta_i^{\mathrm{or}}\right\|_{\widehat M_{iT}}^2
       &\leq 2h_{i,NT}
        \left\|\widetilde\beta_i-\widehat\beta_i^{\mathrm{or}}\right\|_{\widehat M_{iT}}
          +h_{i,NT}^2\\
       &=o_p\left(T^{-1/2}\right)O_p\left(T^{-1/2}\right)+o_p\left(T^{-1}\right)
        =o_p\left(T^{-1}\right).
\end{align}
This and norm equivalence in \eqref{ineq:add_uniform_gram_bounds} prove
$\sqrt T(\widehat\beta_i-\widehat\beta_i^{\mathrm{or}})\stackrel{p}{\to}0$. Finally, we have
\begin{align}
    &\left\|\widehat\beta_i-\beta_i^0\right\|_{\widehat M_{iT}}^2
      -\left\|\widehat\beta_i^{\mathrm{or}}-\beta_i^0\right\|_{\widehat M_{iT}}^2\\
    &\quad =2\left(\widehat\beta_i^{\mathrm{or}}-\beta_i^0\right)'
       \widehat M_{iT}\left(\widehat\beta_i-\widehat\beta_i^{\mathrm{or}}\right)
        +\left\|\widehat\beta_i-\widehat\beta_i^{\mathrm{or}}\right\|_{\widehat M_{iT}}^2.
\end{align}
Its absolute value is at most
\begin{align}
    &2\left\|\widehat\beta_i^{\mathrm{or}}-\beta_i^0\right\|_{\widehat M_{iT}}
       \left\|\widehat\beta_i-\widehat\beta_i^{\mathrm{or}}\right\|_{\widehat M_{iT}}
        +\left\|\widehat\beta_i-\widehat\beta_i^{\mathrm{or}}\right\|_{\widehat M_{iT}}^2\\
    &\quad=O_p\left(T^{-1/2}\right)o_p\left(T^{-1/2}\right)+o_p\left(T^{-1}\right)
      =o_p\left(T^{-1}\right).
\end{align}
Combining this with
\eqref{ineq:add_oracle_error} proves
\eqref{ineq:add_first_order_improvement}.
\end{proof}

\begin{lem}\label{lem:add_objective_bounds}
Suppose that Assumptions~\ref{asm:linear_projection}(b) and
\ref{asm:asym}(e), (f) hold. Generalize the definitions of
$\widehat Q$ in \eqref{def:objective} and $\underline Q$ by allowing their domain to be
$\Theta^J\times[J]^N$ for any integer $J\geq1$. 

On $\mathcal E_{NT}$,
\begin{align}
    \left|\frac2N\sum_{i=1}^N
       (\beta_i^0-\theta_{k_i})'\psi_{iT}\right|
       &\leq2\left\{\frac2{c_0}\underline Q(\btheta,\gamma_N)
          \frac1N\sum_{i=1}^N\|\psi_{iT}\|^2\right\}^{1/2},
    \label{ineq:ic_cross}\\
    \left|\widehat Q(\btheta,\gamma_N)
       -\frac1{NT}\sum_{i=1}^N\sum_{t=1}^T\varepsilon_{it}^2
       -\underline Q(\btheta,\gamma_N)\right|
       &\leq\frac12\underline Q(\btheta,\gamma_N)
             +\frac{C}{N}\sum_{i=1}^N\|\psi_{iT}\|^2.
    \label{ineq:add_vertex_basic_bound}
\end{align}
These bounds hold uniformly over
$(\btheta,\gamma_N)\in\Theta^J\times[J]^N$ for every $J\geq1$,
with constants independent of $J$.
\end{lem}

\noindent\begin{proof}[Proof of Lemma~\ref{lem:add_objective_bounds}]
Note that, for every
$(\btheta,\gamma_N)\in\Theta^J\times[J]^N$,
\begin{align}
    \widehat Q(\btheta,\gamma_N)
       &=\underline Q(\btheta,\gamma_N)
          +\frac1{NT}\sum_{i=1}^N\sum_{t=1}^T\varepsilon_{it}^2
          +\frac2N\sum_{i=1}^N(\beta_i^0-\theta_{k_i})'\psi_{iT}.
    \label{eqn:ic_decomposition}
\end{align}
Also note that the proof of
Lemma~\ref{lem:add_sample_bounds} establishes
$P(\mathcal E_{NT})\to1$ and the lower bound in
\eqref{ineq:add_uniform_gram_bounds} using only
Assumptions~\ref{asm:linear_projection}(b) and
\ref{asm:asym}(e), (f).
On $\mathcal E_{NT}$, the Cauchy--Schwarz inequality
and this lower bound give
\begin{align*}
    \left|\frac2N\sum_{i=1}^N
       (\beta_i^0-\theta_{k_i})'\psi_{iT}\right|
       &=\left|\frac2N\sum_{i=1}^N
       (\beta_i^0-\theta_{k_i})'\widehat M_{iT}^{1/2}
          \widehat M_{iT}^{-1/2}\psi_{iT}\right|\\
    &\leq2\left\{\underline Q(\btheta,\gamma_N)
          \frac1N\sum_{i=1}^N\psi_{iT}'
             \widehat M_{iT}^{-1}\psi_{iT}\right\}^{1/2}\\
    &\leq2\left\{\frac2{c_0}\underline Q(\btheta,\gamma_N)
          \frac1N\sum_{i=1}^N\|\psi_{iT}\|^2\right\}^{1/2}.
\end{align*}
This proves \eqref{ineq:ic_cross}. Applying the inequality
$2\sqrt{uv}\leq u/2+2v$ with
$u=\underline Q(\btheta,\gamma_N)$ and
$v=(2/c_0)N^{-1}\sum_i\|\psi_{iT}\|^2$, and using
\eqref{eqn:ic_decomposition} and \eqref{ineq:ic_cross}, proves
\eqref{ineq:add_vertex_basic_bound} with $C=4/c_0$.
The constants do not depend on the centers, assignments, or $J$.
\end{proof}

\noindent\begin{proof}[Proof of Proposition~\ref{prop:add_vertex_rate}]
First, we bound the averages of $\psi_{iT}$ within exact
groups. Recall that
$\psi_{iT}=T^{-1}\sum_{t=1}^T x_{it}\varepsilon_{it}$.
Assumption~\ref{asm:linear_projection}(a) and
\eqref{cond:add_score_covariance} imply
\begin{align}
    E\left[\left\|\frac1N\sum_{i\in G_k(0)}\psi_{iT}\right\|^2\right]
    &\leq \frac{C}{N^2T^2}
       \sum_{i\in G_k(0)}\sum_{j\in G_k(0)}
       \sum_{t=1}^T\sum_{s=1}^T
       \left\|E\left[x_{it}x_{js}'\varepsilon_{it}\varepsilon_{js}\right]\right\|
       \leq\frac{C}{NT}.
    \label{bound:add_group_score_moment}
\end{align}
The Markov inequality therefore gives
\begin{align}
    \max_{k\in[K]}\left\|\frac1N\sum_{i\in G_k(0)}\psi_{iT}\right\|
       &=O_p((NT)^{-1/2}).
    \label{order:add_group_score_average}
\end{align}
Note that condition~\eqref{cond:add_score_covariance} implies
Assumption~\ref{asm:asym}(c), so \eqref{order:score_sum} also holds.

Next, we establish consistency of $\widehat\btheta$.
On $\mathcal E_{NT}$, compactness in Assumption~\ref{asm:asym}(a)
and the uniform Gram upper bound in
\eqref{ineq:add_uniform_gram_bounds} give
\begin{align}
    \underline Q(\btheta^0,\gamma_N^0)
       &\leq C\frac{|G(1)|}{N}.
    \label{ineq:add_vertex_candidate_loss}
\end{align}
Applying \eqref{ineq:add_vertex_basic_bound} with $J=K$ and using the definition of $(\widehat\btheta,\widehat\gamma_N)$, we get
\begin{align}
    \frac12\underline Q(\widehat{\btheta},\widehat\gamma_N)
       -\frac{C}{N}\sum_{i=1}^N\|\psi_{iT}\|^2
    &\leq\widehat Q(\widehat{\btheta},\widehat\gamma_N)
       -\frac1{NT}\sum_{i=1}^N\sum_{t=1}^T\varepsilon_{it}^2\notag\\
    &\leq\widehat Q(\btheta^0,\gamma_N^0)
       -\frac1{NT}\sum_{i=1}^N\sum_{t=1}^T\varepsilon_{it}^2\notag\\
    &\leq\frac32\underline Q(\btheta^0,\gamma_N^0)
       +\frac{C}{N}\sum_{i=1}^N\|\psi_{iT}\|^2,
    \label{ineq:add_vertex_candidate_comparison}
\end{align}
where the last inequality follows from
Lemma~\ref{lem:add_objective_bounds} with $J=K$.
Rearranging terms yields
\begin{align}
    \underline Q(\widehat{\btheta},\widehat\gamma_N)
       &\leq 3\underline Q(\btheta^0,\gamma_N^0)
                +\frac{4C}{N}\sum_{i=1}^N\|\psi_{iT}\|^2\notag\\
       &=O_p\left(\frac{|G(1)|}{N}+T^{-1}\right)=o_p(1),
    \label{order:add_preliminary_vertex_loss}
\end{align}
where the orders follow from \eqref{ineq:add_vertex_candidate_loss},
\eqref{order:score_sum}, and $|G(1)|/N\to0$.
Restricting the sum defining $\underline Q$ to the exact members
and using the lower Gram bound in \eqref{ineq:add_uniform_gram_bounds} gives
\begin{align}
    \underline Q(\widehat{\btheta},\widehat\gamma_N)
       &\geq\frac{c_0}{2N}\sum_{k=1}^K\sum_{i\in G_k(0)}
                  \|\theta_k^0-\widehat\theta_{\widehat k_i}\|^2\notag\\
       &\geq\frac{c_0}{2}\sum_{k=1}^K\frac{N_k(0)}N
                  \min_{\ell\in[K]}\|\theta_k^0-\widehat\theta_\ell\|^2.
    \label{ineq:add_vertex_exact_member_loss}
\end{align}
Applying the preceding two bounds and
Assumption~\ref{asm:asym}(g) then implies
$\max_k\min_\ell\|\theta_k^0-\widehat\theta_\ell\|=o_p(1)$.
The relabeling argument in the proof of
Theorem~\ref{thm:consistency_vertices}, applied to the fixed,
distinct baseline slopes $\theta_k^0$, then gives, after relabeling,
$\max_k\|\widehat\theta_k-\theta_k^0\|=o_p(1)$.

We next bound the contribution of misclassified exact members.
Let
$\mathcal D_{NT}=\bigcup_{k=1}^K\{i\in G_k(0):\widehat k_i\neq k\}$.
By the consistency just established, the fixed separation of the
baseline slopes, and
\eqref{ineq:add_uniform_gram_bounds}, on an event with probability
tending to one, we have for $\ell\neq k$
\begin{align}
    \left\|\theta_k^0-\widehat\theta_\ell\right\|_{\widehat M_{iT}}^2
    -\left\|\theta_k^0-\widehat\theta_k\right\|_{\widehat M_{iT}}^2
    \geq c>0,
    \label{ineq:add_exact_member_gap}
\end{align}
for a constant $c$ independent of $i,k,\ell,N,T$. For $K\geq2$, optimality of the group assignment
in \eqref{def:objective} and the decomposition in
Lemma~\ref{lem:add_objective_bounds} imply that, for
$i\in G_k(0)$ with $\widehat k_i=\ell\neq k$,
\begin{align}
    \left\|\theta_k^0-\widehat\theta_\ell\right\|_{\widehat M_{iT}}^2
    -\left\|\theta_k^0-\widehat\theta_k\right\|_{\widehat M_{iT}}^2
    \leq 2(\widehat\theta_\ell-\widehat\theta_k)'\psi_{iT}.
\end{align}
Using the preceding two bounds and the Cauchy--Schwarz inequality, we deduce $\|\psi_{iT}\|\geq c_1>0$ for every
$i\in\mathcal D_{NT}$ on this event. Using this and
\eqref{order:score_sum}, we obtain
\begin{align}
    \max\left\{\frac1N\sum_{i\in\mathcal D_{NT}}\|\psi_{iT}\|, \quad \frac{|\mathcal D_{NT}|}{N}\right\}
       &\leq\frac{C}{N}\sum_{i=1}^N\|\psi_{iT}\|^2
        =O_p(T^{-1}).
    \label{order:add_exact_misclassification}
\end{align}
For $K=1$, $\mathcal D_{NT}$ is empty and the above bounds trivially hold.

Finally, we apply the first-order conditions for the estimated vertices.
Write $\widehat G_k=\{i:\widehat k_i=k\}$.
By \eqref{order:add_exact_misclassification},
Assumption~\ref{asm:asym}(g), and
\eqref{ineq:add_uniform_gram_bounds},
\begin{align}
    \lambda_{\min}\left(\frac1N
          \sum_{i\in\widehat G_k}\widehat M_{iT}\right)
       \geq \frac{c_0}{2N}
          \left\{N_k(0)-|\mathcal D_{NT}|\right\}
       \geq c_2>0
    \label{ineq:add_estimated_group_gram}
\end{align}
w.p.a.1, uniformly over $k\in[K]$.
Consistency and Assumption~\ref{asm:asym}(a) also put every
$\widehat\theta_k$ in the interior of $\Theta$ w.p.a.1.
Thus the first-order conditions for \eqref{def:objective} give
\begin{align}
    \left(\frac1N\sum_{i\in\widehat G_k}\widehat M_{iT}\right)
         (\widehat\theta_k-\theta_k^0)
       =\frac1N\sum_{i\in\widehat G_k}\psi_{iT}
        +\frac1N\sum_{i\in\widehat G_k}
            \widehat M_{iT}(\beta_i^0-\theta_k^0).
    \label{eqn:add_vertex_normal_equation}
\end{align}
The difference between the first sum on the right-hand side and the score sum
over $G_k(0)$ involves only misclassified exact members and units
in $G(1)$. Therefore, 
\begin{align}
    \left\|\frac1N\sum_{i\in\widehat G_k}\psi_{iT}
           -\frac1N\sum_{i\in G_k(0)}\psi_{iT}\right\|
       &\leq\frac1N\sum_{i\in\mathcal D_{NT}}\|\psi_{iT}\|
           +\frac1N\sum_{i\in G(1)}\|\psi_{iT}\|\notag\\
       &\leq O_p(T^{-1})+
           \left(\frac{|G(1)|}{N}\right)^{1/2}
           \left(\frac1N\sum_{i=1}^N\|\psi_{iT}\|^2\right)^{1/2}
        \notag\\
       &=O_p\left(T^{-1}+\sqrt{\frac{|G(1)|}{NT}}\right),
    \label{order:add_assigned_group_score}
\end{align}
where the second inequality follows from \eqref{order:add_exact_misclassification} and the Cauchy--Schwarz inequality, and the last order from \eqref{order:score_sum}.
For the second sum in \eqref{eqn:add_vertex_normal_equation},
$\beta_i^0-\theta_k^0=0$ for correctly classified exact members.
Compactness in Assumption~\ref{asm:asym}(a),
\eqref{ineq:add_uniform_gram_bounds}, and
\eqref{order:add_exact_misclassification} consequently yield
\begin{align}
    \left\|\frac1N\sum_{i\in\widehat G_k}
          \widehat M_{iT}(\beta_i^0-\theta_k^0)\right\|
       &\leq C\left(\frac{|\mathcal D_{NT}|}{N}
                       +\frac{|G(1)|}{N}\right)
        =O_p\left(T^{-1}+\frac{|G(1)|}{N}\right).
    \label{order:add_assigned_slope_deviation}
\end{align}
Substituting \eqref{order:add_group_score_average},
\eqref{order:add_assigned_group_score}, and
\eqref{order:add_assigned_slope_deviation} into
\eqref{eqn:add_vertex_normal_equation}, and applying
\eqref{ineq:add_estimated_group_gram} to its left-hand side together with
$\sqrt{|G(1)|/(NT)}\leq\{|G(1)|/N+T^{-1}\}/2$,
proves \eqref{order:add_vertex_rate}.
If $\sqrt T\,|G(1)|/N\to0$, multiplying that rate by
$\sqrt T$ gives $\sqrt T\|\widehat{\btheta}-\btheta^0\|=o_p(1)$.
The first condition in
\eqref{cond:add_oracle_equivalence} follows from Assumption~\ref{asm:linear_projection}(a) and \eqref{cond:add_score_covariance} because they imply $\max_{i\in[N]}E[\|\sqrt T\,\psi_{iT}\|^2]\leq C$. This completes the proof.
\end{proof}

\noindent\begin{proof}[Proof of Theorem~\ref{thm:group_ic}]
We first obtain objective bounds that hold uniformly over
the candidate centers and group assignments.
On $\mathcal E_{NT}$, Lemma~\ref{lem:add_objective_bounds}
and \eqref{order:score_sum} give
\begin{align}
    \widehat Q(\btheta,\gamma_N)\geq\frac{1}{NT}\sum_{i=1}^N\sum_{t=1}^T\varepsilon_{it}^2
       +\frac12\underline Q(\btheta,\gamma_N)-O_p(T^{-1})\geq \frac{1}{NT}\sum_{i=1}^N\sum_{t=1}^T\varepsilon_{it}^2-O_p(T^{-1}).\\
    \label{ineq:ic_uniform_lower}
\end{align}
In both inequalities, the remainder is bounded by a fixed multiple of
$N^{-1}\sum_i\|\psi_{iT}\|^2$ and is therefore uniform over all
$J\in[K_{\max}]$, centers, and assignments.

Next, we obtain an upper bound for the fitted loss with $K$ groups.
Assumptions~\ref{asm:asym}(e)--(f) imply that for any minimizer $(\btheta_N^0,\gamma_N^0)$ of $\overline{Q}$,
\begin{align}
    \left|\underline Q(\btheta_N^0,\gamma_N^0)-q_N\right|
    &\leq \max_{i\in[N]}\|\widehat M_{iT}-E[x_{i1}x_{i1}']\|
        \frac1N\sum_{i=1}^N\|\beta_i^0-\theta_{N,k_i^0}^0\|^2\\
    &\leq\frac{q_N}{c_0}
       \max_{i\in[N]}\|\widehat M_{iT}-E[x_{i1}x_{i1}']\|
       =q_No_p(1).
    \label{eqn:ic_oracle_relative}
\end{align}
Evaluating the right-hand side of \eqref{eqn:ic_decomposition} at this minimizer, and applying \eqref{ineq:ic_cross} and \eqref{order:score_sum},
we obtain
\begin{align}
    \widehat Q_K\leq \frac{1}{NT}\sum_{i=1}^N\sum_{t=1}^T\varepsilon_{it}^2+q_N\{1+o_p(1)\}
       +O_p\bigl(\sqrt{q_N/T}\bigr).
    \label{ineq:ic_k_upper}
\end{align}

\noindent(i)
We first show that omitting a baseline group
causes a positive loss.
For $K\geq2$, let
$d\coloneqq\min_{k\neq\ell}\|\theta_k^0-\theta_\ell^0\|>0$.
If a candidate center $\theta_\ell$ satisfies $\|\theta_k^0-\theta_\ell\|<d/3$ and
$\|\theta_{k'}^0-\theta_\ell\|<d/3$ for $k\neq k'$, the triangle
inequality would give
\begin{align*}
    d\leq\|\theta_k^0-\theta_{k'}^0\|
    \leq\|\theta_k^0-\theta_\ell\|+\|\theta_\ell-\theta_{k'}^0\|
    <\frac{2d}{3}<d,
\end{align*}
a contradiction. Each candidate center can therefore be at distance less than
$d/3$ from at most one baseline. Consequently, for any $J<K$ and
any $\btheta\in\Theta^J$, there exists $k\in[K]$ such that
\begin{align*}
    \min_{\ell\in[J]}\|\theta_k^0-\theta_\ell\|\geq d/3.
\end{align*} By Assumption~\ref{asm:asym}(g), the exact
members of that baseline have a nonvanishing share. Hence
Lemma~\ref{lem:add_sample_bounds} implies, on $\mathcal E_{NT}$, that
\begin{align}
    \min_{J<K}\inf_{\btheta\in\Theta^J,\,\gamma_N\in[J]^N}
       \underline Q(\btheta,\gamma_N)\geq a
\end{align}
for some fixed $a>0$ and all sufficiently large $N$.
Using \eqref{ineq:ic_uniform_lower}, \eqref{ineq:ic_k_upper}, and
$q_N=o(1)$ from \eqref{ineq:ic_approximation}, we conclude that
\begin{align}
    P\left\{\min_{J<K}(\widehat Q_J-\widehat Q_K)\geq a/4\right\}
    \longrightarrow1.
    \label{ineq:ic_positive_gap}
\end{align}
For $J<K$, this and $\lambda_{NT}\stackrel{p}{\to}0$
give
\begin{align}
    \widehat Q_J+pJ\lambda_{NT}
       -(\widehat Q_K+pK\lambda_{NT})
    \geq a/4-p(K-1)\lambda_{NT}>0
\end{align}
with probability approaching one, simultaneously for all $J<K$.
This proves (i).

\noindent(ii)
Next, we bound the improvement in the fitted loss from a larger number of groups.
Combining \eqref{ineq:ic_k_upper} with \eqref{ineq:ic_uniform_lower} and $J> K$ yields
\begin{align}
    0\leq\max_{K< J\leq K_{\max}}(\widehat Q_K-\widehat Q_J)
    &\leq q_N\{1+o_p(1)\}
          +O_p\bigl(\sqrt{q_N/T}+T^{-1}\bigr)\notag\\
    &=O_p(q_N+T^{-1}).
\end{align}
This and $(T^{-1}+q_N)/\lambda_{NT}\stackrel{p}{\to}0$ give
\begin{align}
    \widehat Q_J+pJ\lambda_{NT}
       -(\widehat Q_K+pK\lambda_{NT})
    \geq p\lambda_{NT}-O_p(T^{-1}+q_N)>0
\end{align}
with probability approaching one, simultaneously for all $J>K$.
This proves (ii).
\end{proof}

\end{document}